\documentclass[11pt, a4paper]{article}

\usepackage{jheppub}

\usepackage[english]{babel}
\usepackage{amsmath, amssymb, physics, slashed, multirow,booktabs,bbold,bm}
\allowdisplaybreaks[4]
\usepackage{silence}
\usepackage{comment,placeins,subcaption,makecell,cancel,tabularx}

\usepackage{tikz}
\usetikzlibrary{arrows.meta, positioning}

\usepackage{tikz-feynman}
\usetikzlibrary{positioning,decorations.pathmorphing, decorations.markings,calc}

\tikzset{
coil it/.style={
decorate,
decoration={coil, aspect=1, amplitude=1 mm, segment length=2mm}
}
}
\usepackage[table]{xcolor}

\tikzfeynmanset{compat=1.1.0}

\usepackage{graphicx}
\usepackage[verbose]{wrapfig}
\usepackage{caption}
\usepackage{cleveref}

\def\Am{{\mathcal{A}}}
\def\Bm{{\mathcal{B}}}
\def\Cm{{\mathcal{C}}}
\def\Dm{{\mathcal{D}}}
\def\Em{{\mathcal{E}}}

\def\Gm{{\mathcal{G}}}
\def\Hm{{\mathcal{H}}}
\def\Im{{\mathcal{I}}}
\def\Jm{{\mathcal{J}}}

\def\Mm{{\mathcal{M}}}
\def\Nm{{\mathcal{N}}}
\def\Om{{\mathcal{O}}}

\def\Qm{{\mathcal{Q}}}

\def\Sm{{\mathcal{S}}}
\def\Tm{{\mathcal{T}}}

\def\Vm{{\mathcal{V}}}
\def\Wm{{\mathcal{W}}}
\def\Xm{{\mathcal{X}}}
\def\Ym{{\mathcal{Y}}}
\def\Zm{{\mathcal{Z}}}

\newcommand{\Zb}{\mathbb{Z}}

\title{Conformal manifolds of $\bm{\mathcal{N}=1}$ orbifold theories\\
Part II: Special loci and the swampland}

\author[a,b,c]{Fabio Mantegazza,}
\author[a,b,c]{Elli Pomoni,}
\author[a]{Torben Skrzypek,}
\author[b,c]{Timo Weigand}

\affiliation[a]{Deutsches Elektronen-Synchrotron DESY, Notkestr. 85, 22607 Hamburg, Germany}
\affiliation[b]{II. Institut f\"ur Theoretische Physik, Universit\"at Hamburg, Notkestr. 9, 22607 Hamburg, Germany}
\affiliation[c]{Zentrum f\"ur Mathematische Physik, Universit\"at Hamburg, Bundesstr. 55, 20146 Hamburg, Germany}

\emailAdd{fabio.mantegazza@desy.de}
\emailAdd{elli.pomoni@desy.de}
\emailAdd{torben.skrzypek@desy.de}
\emailAdd{timo.weigand@desy.de}

\abstract{
Motivated by general quantum gravity principles, we investigate the appearance of BPS towers near special loci on the conformal manifold of four-dimensional ${\cal N}=1$  orbifold theories.
 Their conformal manifolds are generated by gauge-coupling and superpotential deformations and feature two classes of special loci, decoupling limits and symmetry-enhancement loci. Decoupling limits sit at infinite geodesic distance on the conformal manifold. They feature infinite towers of BPS operators with exponentially growing degeneracy complementing the higher-spin towers predicted by the CFT Distance Conjecture in the decoupled sector. Symmetry-enhancement points on the other hand sit at finite distance and feature emergent BPS towers with only polynomial growth. Making use of the spectral technology developed in \textbf{Part I}, we explicitly study partial decoupling limits in both the $\mathbb{Z}_4$ and $\mathbb{Z}_2\times\mathbb{Z}_2$ orbifold theories, as well as finite-distance flavour symmetry enhancement in the $\mathbb{Z}_4$ theory, and discuss their implications for the string dual theory. In particular, the two-node decoupling limits suggest an emergent dual description in terms of a string sigma model on a target space of non-critical dimension.}

\begin{document} 
\begin{flushright} \small{DESY-26-189\\ZMP-HH/26-45}\end{flushright}
\maketitle

\section{Introduction}
\label{sec:swampland}

In the ongoing quest to identify universal properties of quantum gravity theories,
a natural starting point is the regime of parametric weak coupling. 
In gravity, weak coupling typically arises in asymptotic regions of the moduli space, whose existence is guaranteed at least in theories with extended supersymmetry.
In flat spacetime, the characteristic behaviour of the gravitational theory near such asymptotic boundaries of moduli space follows clear patterns, as formulated in the Swampland Distance \cite{Ooguri:2006in} and the Emergent String Conjecture \cite{Lee:2019wij}, and has been investigated systematically in recent years. 
 In Anti-de Sitter (AdS) space, holography maps the asymptotic behaviour of the gravitational theory to properties of the dual Conformal Field Theory (CFT) near asymptotic loci of the conformal manifold. The CFT Distance Conjecture \cite{Perlmutter:2020buo} (see also \cite{Baume:2020dqd})
  translates the Swampland Distance Conjecture into statements about conformal manifolds, relating infinite-distance points to weak-coupling regimes characterised by towers of higher-spin currents in $d > 2$; an analogous statement in $d = 2$ involves towers of scalar operators with vanishing dimension. One direction, namely that the appearance of such towers requires an infinite-distance limit, has been proven in \cite{Baume:2023msm} ($d > 2$) and \cite{Ooguri:2024ofs} ($d = 2$).
  The converse, that every infinite-distance limit gives rise to such towers, continues to be conjectural in full generality, with an increasing level of activity devoted to its better understanding \cite{Calderon-Infante:2024oed,Calderon-Infante:2026rkj,Mantegazza:2026spd,Baume:2026svx,Fenati:2026hkn,Calderon-Infante:2026zmd,Grimm:2026tiz}: In all theories studied so far, overall weak-coupling limits are dominated, on the dual AdS side, by the appearance of an exponentially degenerate tower of states associated with a string whose tension sits at the AdS scale, while the states dual to the higher-spin CFT tower only come with polynomial degeneracy, albeit at the massless level. 

 An immediate question is to what extent these phenomena carry over away from strict weak coupling. An interesting hybrid regime is entered when an asymptotically weakly coupled subsector coexists with an interacting subsector. Such more general partial weak-coupling limits have been studied in four-dimensional CFTs with $\mathcal{N}=2$ supersymmetry in \cite{Mantegazza:2026spd}  by relating strings on $AdS_5\times S^5/\Gamma$ orbifold backgrounds to $\mathcal{N}=2$ superconformal quiver gauge theories.
   At infinite distance, \cite{Mantegazza:2026spd} explicitly observed light towers of decoupled free string states as predicted by the CFT Distance Conjecture  and in addition an exponentially degenerate tower of ``extra'' coupled BPS states emerging in the interacting remainder gauge theory. 
 In this way, the stringy nature of the infinite-distance limit becomes immediately apparent in the gauge theory dual even  for the interacting subsector.

\begin{figure}
    \centering
    \includegraphics[]{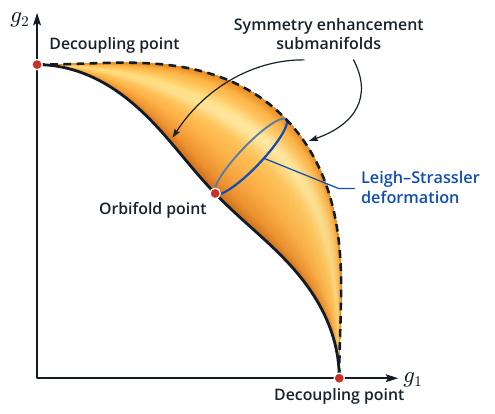}
    \caption{Schematic representation of the perturbative conformal manifold of the $\Zb_4$ orbifold theory. The decoupling points at $g_i=0$ sit at infinite distance while the Leigh--Strassler superpotential deformation generates a compact $S^1$ fibre that furthermore degenerates in the decoupling limits. The third marginal deformation is the overall coupling which locally generates a cone over the depicted base space. Technically, this image is a covering space representation, since the two branches of the Leigh--Strassler deformation can be identified.}
    \label{Fig: Banana}
\end{figure}

In this paper we widen our scope to the in many respects even richer landscape of $\mathcal{N}=1$ orbifold SCFTs, which have become computationally accessible due to the tools developed in \textbf{Part I} \cite{Mantegazza:2026rni}. The reduced amount of supersymmetry allows for a greater variety of marginal deformations, which now include superpotential deformations reminiscent of Leigh--Strassler deformations of $\mathcal{N}=4$ SYM \cite{Leigh:1995ep}, in addition to the gauge-coupling deformations familiar from $\mathcal{N}=2$. On the real slice of the conformal manifolds considered here, superpotential deformations parametrise compact directions and therefore do not give rise to additional infinite-distance limits. This situation is displayed schematically in Figure \ref{Fig: Banana} for the three-dimensional conformal manifold of the $\mathbb{Z}_4$ quiver gauge theory discussed below. Nevertheless, the BPS spectrum may see an enhancement at special loci also along these superpotential deformations, which are then related to an enhancement of global symmetries. Below we will confirm these expectations by exploring the conformal manifolds of two prototypical examples of $\mathcal{N}=1$ SCFTs, the $\mathbb{Z}_4$ and $\mathbb{Z}_2\times \mathbb{Z}_2$ orbifold theories, and identifying the special loci where the gauge theory shows an enhanced BPS spectrum. We will then discuss the implications for the dual quantum gravity theory.

Before we go into these details, however, let us first provide a general picture of infinite-distance limits
on conformal manifolds which will be used throughout the paper. The relevant ingredients are the CFT Distance Conjecture \cite{Perlmutter:2020buo}, partial
decoupling limits, and the reorganisation of superconformal multiplets which occurs when a subsector becomes free. We also contrast these infinite-distance phenomena with the finite-distance symmetry-enhancement loci studied later in the paper (see \eqref{tab:review-special-loci} for a summary).

\paragraph{Infinite distance and higher-spin towers}
The Swampland Distance Conjecture  \cite{Ooguri:2006in} relates infinite-distance limits in moduli space to the appearance of infinite towers of states that become exponentially light in the geodesic distance (see \cite{Palti:2019pca} for a review). The analogue of the moduli-space metric in CFT is the Zamolodchikov metric of the conformal manifold,
\begin{equation}
    ds^2
    =
    g_{i\bar j}\,d\lambda^i d\bar\lambda^{\bar j}\,,
    \qquad
    g_{i\bar j}
    =
    |x|^{2d}
    \left\langle
        \mathcal O_i(x)\bar{\mathcal O}_{\bar j}(0)
    \right\rangle \,,
    \label{Eq:Zamod}
\end{equation}
where $\lambda^i$ denote exactly marginal couplings and $\Om_i$ the corresponding exactly marginal operators. The CFT Distance Conjecture proposes that infinite-distance limits on conformal manifolds of CFTs in $d>2$ are accompanied by an emergent higher-spin symmetry \cite{Perlmutter:2020buo} (see also \cite{Baume:2020dqd}). At this boundary point, an infinite tower of operators approaches the conserved-current bound exponentially fast in the distance,
\begin{equation}
    \Delta_J
    =
    J+d-2+\gamma_J\,,
    \qquad
    \gamma_J
    \sim
    e^{-\alpha\mathcal D}\,,
    \qquad
    \mathcal D\rightarrow\infty \,,
    \label{eq:CFTDC-review}
\end{equation}
where $\Delta_J$ is total and $\gamma_J$ the anomalous conformal dimension, $J$ the total spin, and $\mathcal D$ the Zamolodchikov distance. Conversely, higher-spin points, at which an infinite set of higher-spin currents becomes conserved, have been shown to lie at infinite distance using purely CFT arguments
\cite{Baume:2023msm}. In a holographic theory these currents are dual to higher-spin fields whose masses vanish in AdS units. For a symmetric traceless spin-$J$ field in
$AdS_5$ \cite{Metsaev:2003cu}, 
\begin{equation}
    m_J^2L_{AdS}^2
    =
    (\Delta_J-J-2)(\Delta_J+J-2) = \gamma_J (2J + \gamma_J)\,,
    \label{Eq:hol_dic}
\end{equation}
so that $m_JL_{AdS}\rightarrow0$ as
$\gamma_J\rightarrow0$. In the literature, these towers have been referred to as tensionless string states. Strictly speaking, this interpretation relies on the assumption that tension and a notion of mass as suggested by the left-hand-side of \eqref{Eq:hol_dic} can be meaningfully defined on the gravity side, which is usually not the case in the free limits we are considering. The CFT side is nevertheless well defined and, in the absence of an interpolating worldsheet theory for the dual model, we can rely on the right-hand-side of \eqref{Eq:hol_dic} and simply define tensionless string states as those dual to higher-spin currents. In this sense, the higher-spin tower is the direct CFT counterpart of the tower predicted by the Distance Conjecture.

It is important, however, to distinguish the existence of this tower from the behaviour of the full spectrum. The conserved higher-spin currents constitute only a polynomially degenerate subset of states. A string spectrum, by contrast, is characterised by an exponentially growing, Hagedorn-like density of states. The large-$N$ density of states in weak-coupling limits of four-dimensional SCFTs has accordingly been used to refine the holographic interpretation of infinite-distance limits and to distinguish different tensionless-string universality classes \cite{Calderon-Infante:2024oed, Calderon-Infante:2026rkj, Baume:2026svx, Calderon-Infante:2026zmd}. Moreover, even restricting to the BPS subsector of the full spectrum, the exponential spectral growth contains information which is not captured by the higher-spin tower alone, especially since additional BPS towers may remain sensitive to the interacting sector of the theory \cite{Mantegazza:2026spd}. 

\paragraph{Overall and partial weak-coupling limits}
When only a single combination of gauge couplings is exactly marginal, the weak-coupling boundary is an overall free limit: the entire interacting theory becomes free and the endpoint obeys the corresponding higher-spin symmetry. Conformal manifolds of less supersymmetric quiver gauge theories commonly feature several gauge couplings that can be varied independently, allowing for more refined possibilities: One may send only a subset of the gauge couplings to zero while keeping the others finite. The endpoint theory then factorises schematically as
\begin{equation}
    \mathcal T
    \quad\longrightarrow\quad
    \mathcal T_{\rm free}\times\mathcal T_{\rm int} \, ,
    \label{eq:review-factorisation}
\end{equation}
where $\Tm_{\rm free}$ consists of the decoupled vector multiplets, possibly joined by free matter fields, and $\Tm_{\rm int}$ is an interacting SCFT on which the decoupled gauge groups act as global symmetries. We refer to this as a \emph{partial decoupling limit}. Since
$\mathcal T_{\rm free}$ contains a free gauge sector, the endpoint has a higher-spin symmetry and hence lies at infinite Zamolodchikov distance \cite{Baume:2020dqd,Perlmutter:2020buo,Baume:2023msm}. The higher-spin currents predicted by the CFT Distance Conjecture reside precisely in this free factor.

The presence of the interacting remainder $\mathcal T_{\rm int}$ raises a separate question: Does the spectrum of $\Tm_{\rm int}$ remain largely unchanged at the boundary or does it also undergo a non-trivial reorganisation? This question was analysed in detail for four-dimensional $\mathcal N=2$ quiver SCFTs in \cite{Mantegazza:2026spd}, elaborating on the original analysis performed in \cite{Gadde:2009dj}. The prototype theory is the $\Zb_2$ orbifold of $\Nm=4$ SYM, a two-node quiver with a two-dimensional conformal manifold. Sending one gauge coupling to zero produces a free gauge sector together
with an interacting $\mathcal N=2$ SCQCD remainder theory.

At this boundary of the conformal manifold the spectrum exhibits two distinct phenomena. First, the free sector develops the expected tower of conserved higher-spin currents, whose degeneracy grows only polynomially. Second, long superconformal multiplets which are unprotected at a generic point of the conformal manifold reach unitarity bounds and decompose into short multiplets. In schematic form,
\begin{equation}
    \mathcal A
    \quad\longrightarrow\quad
    \mathcal C_1\oplus\mathcal C_2\oplus\cdots \,,
    \label{eq:review-recombination}
\end{equation}
according to the appropriate superconformal recombination rules
\cite{Dolan:2002zh,Cordova:2016emh}, see Appendix \ref{App:SCA} for a summary. Some of the resulting short multiplets consist of protected states entirely within $\mathcal T_{\rm int}$ \cite{Mantegazza:2026spd}.

The main result of \cite{Mantegazza:2026spd} was that these
latter states form an exponentially degenerate BPS tower. They are
qualitatively different from the higher-spin currents: their dimensions do not receive corrections in the decoupling limit, but their holographic masses remain at the AdS scale,
\begin{equation}
    m_{\rm BPS} L_{AdS} \sim \mathcal O(1)\,,
\end{equation}
whereas the higher-spin fields become massless.\footnote{Note that the free sector likewise contains exponentially degenerate towers of weakly coupled states with a trivially vanishing anomalous dimension $\gamma_J =0$ which are dual to massive states at the AdS scale. The existence of this exponential free sector is implicitly understood in the sequel.} Thus a partial infinite-distance limit contains simultaneously the following characteristic sectors:
\begin{equation}
\begin{array}{c|c|c|c}
 & \text{sector} & \text{AdS mass} & \text{degeneracy} \\ \hline
 \text{higher-spin currents}
 & \mathcal T_{\rm free}
 & mL_{AdS}\rightarrow0
 & \text{polynomial}
 \\[1mm]
 \text{extra BPS states}
 & \mathcal T_{\rm int}
 & mL_{AdS}\sim\mathcal O(1)
 & \text{exponential}\\[1mm]
 \text{free states with $\gamma \to 0$}
 & \mathcal T_{\rm free}
 & mL_{AdS}\sim\mathcal O(1)
 & \text{exponential}
\end{array}
\label{tab:review-two-towers}
\end{equation}
The higher-spin tower is the one directly required by the CFT Distance Conjecture, while the exponentially\footnote{The exponential growth of states is a typical feature of large $N$ CFTs, while at finite $N$ the growth is usually sub-exponential. At finite $N$, we expect that the extra states presented in this work cease to have an exponential growth as well. We will comment more on this below \eqref{tab:review-special-loci}.} growing protected spectrum is an additional feature of the interacting remainder living at the infinite-distance boundary of the conformal manifold.
This suggests that partial decoupling limits should be characterised not only by the tensionless higher-spin sector, but also by the string-like density of states which emerges in the interacting theory \cite{Mantegazza:2026spd} (see also \cite{Calderon-Infante:2024oed, Calderon-Infante:2026rkj, Baume:2026svx, Calderon-Infante:2026zmd} for related discussions on the Hagedorn growth of the full spectrum of the theory in overall weak-coupling limits).

\paragraph{Multiplet recombination and supersymmetry}
The appearance of the additional protected spectrum is naturally described in terms of superconformal representation theory. Away from the decoupling locus, operators which are built only from fields of $\Tm_{\rm free}$ (class I), only from fields of $\Tm_{\rm int}$ (class II), or from both (mixed operators, class III), combine into long multiplets. In the infinite-distance limit, the coupling between the two sectors vanishes and long multiplets which reach a shortening threshold split into several short multiplets, whose highest-weight states can belong to different classes.

In the $\mathcal N=2$ example of \cite{Mantegazza:2026spd},  recombination channels involving the higher-spin fields account for a polynomial subset of the new protected class II states, while the exponentially large part of the class II spectrum originates from other long multiplets which simultaneously reach their unitarity bounds. This observation is particularly relevant when reducing the amount of supersymmetry. The shortening and recombination rules of $\mathfrak{su}(2,2|1)$ differ from those of $\mathfrak{su}(2,2|2)$ \cite{Dolan:2002zh, Cordova:2016emh}. Consequently, the detailed way in which protected states emerge need not survive unchanged from $\mathcal N=2$ to $\mathcal N=1$. One of the questions addressed in this paper is precisely which aspects of the spectrum are universal features of partial infinite-distance limits and which instead depend on the superconformal algebra at hand.

For the $\mathcal N=1$ orbifold theories considered below we will find the same broad two-sector structure. The decoupled sector contains the higher-spin currents required by the CFT Distance Conjecture, while the interacting remainder develops an  exponentially degenerate protected spectrum. The representation-theoretic origin is nevertheless different: the $\mathcal N=1$ higher-spin current multiplets (class I) do not themselves generate recombination channels contributing to the class II spectrum.
Instead, the extra states exclusively arise from other long multiplets which split when the free and interacting sectors decouple.

\paragraph{Finite-distance symmetry enhancement}
The partial decoupling limits not only lie at infinite distance on the conformal manifold, but they also give rise to an infinite symmetry enhancement in the form of the higher-spin symmetry.
A second mechanism for the appearance of new protected states occurs at \emph{finite-distance} symmetry-enhancement loci. If a continuous flavour symmetry which is broken at a generic point of the conformal manifold is restored at a special locus, the corresponding current multiplet becomes short. Additional protected operators can then arise through the associated
multiplet recombination \cite{Green:2010da,Cordova:2016emh}.

In the examples studied in this paper these loci are reached by varying superpotential couplings and remain at finite Zamolodchikov distance. According to \cite{Baume:2023msm}, they therefore cannot be higher-spin points and are not governed by the CFT Distance Conjecture. Finite distance, however, does not by itself imply that the Zamolodchikov geometry is smooth at the enhancement locus. Since the conformal manifold is obtained as a quotient by the complexified flavour group \cite{Green:2010da}, an enhanced stabiliser can lead to a non-trivial local quotient geometry even when the locus is reached at finite distance. We will analyse this distinction explicitly for the symmetry-enhancement loci below.

At these loci the protected spectrum jumps due to the presence of new BPS towers built from the protected current multiplet. These towers provide a useful comparison with the infinite-distance case: their multiplicities grow only polynomially, rather than exponentially. The two types of non-trivial special loci considered in the text can therefore be summarised as follows:
\begin{equation}
\begin{array}{c|c|c|c}
\text{locus}
&
\text{symmetry enhancement}&
\text{distance}
&
\text{new protected spectrum}
\\ \hline
\text{partial decoupling}& 
\text{higher spin (infinite-dim)}
&
\text{infinite}
&
\begin{array}{c}
\text{polynomial higher-spin tower}\\
+\ \text{exponential BPS tower}
\end{array}
\\[3mm]
\hline
\text{flavour enhancement}
&
\text{flavour (finite-dim)} &
\text{finite}
&
\text{polynomial BPS tower}
\end{array}
\label{tab:review-special-loci}
\end{equation}
The distinction between exponential and polynomial growth refers to the single-trace spectrum in the planar limit, where we first take $N\to\infty$ at fixed conformal dimension and subsequently investigate the large-$\Delta$ behaviour. At large but finite $N$, we expect the exponential growth of Hagedorn type observed at the decoupling loci to persist in the regime $1\ll\Delta\ll N$, before trace relations become important. If we instead keep $N$ fixed and take $\Delta\to\infty$, the high-temperature behaviour of the theory on $S^3$ implies that the full density of states grows as $\rho(\Delta)\sim e^{c\,\Delta^{3/4}}$, with $c\propto N^{1/2}$ at large $N$~\cite{Sundborg:1999ue,Benjamin:2023qsc,Aharony:2003sx}, providing a sub-exponential upper bound on the growth of any protected subsector.

The two types of special loci are further distinguished by the size of the enhanced symmetry. At the decoupling loci, gauge groups of rank $\mathcal{O}(N)$ become flavour symmetries of the interacting remainder, whereas at the finite-distance enhancement loci only a finite number of additional conserved currents appears. Interestingly, as we will see below, the exponential growth of protected states at the decoupling loci is already visible upon restricting to the singlet sector of the non-Abelian flavour group.

\paragraph{String dual description}

On the string side, the two kinds of special loci on the conformal manifold behave very differently. Symmetry-enhancement loci correspond to particular values of the Leigh--Strassler deformations \cite{Leigh:1995ep,Lunin:2005jy}, where the isometries of the compact part $\mathcal{M}_5$ of the dual $AdS_5\times\mathcal{M}_5$ background are enhanced. Decoupling limits, by contrast, sit at infinite distance \cite{Perlmutter:2020buo, Baume:2023msm} and exhibit an exponentially degenerate tower of extra BPS states which cannot be accounted for by KK-modes \cite{Mantegazza:2026spd}, signalling a drastic transition of the dual string theory. In Section~\ref{Sec:non_critical} we argue that this transition leads to stringy geometry and in certain cases non-critical string backgrounds \cite{Kutasov:1990ua,Giveon:1999zm,Gadde:2009dj} (see \cite{Calderon-Infante:2024oed, Calderon-Infante:2026rkj, Baume:2026svx, Calderon-Infante:2026zmd} for recent discussions in overall weak-coupling limits). In the case of $\mathbb{Z}_k\times \mathbb{Z}_\ell$ orbifold theories, trading the $\mathbb{Z}_k$ orbifold action for NS5 branes by T-duality \cite{Ooguri:1995wj,Tong:2002rq} and taking a limit of colliding NS5 branes \cite{Callan:1991at,Giveon:1999px}, we are led to propose that the decoupling limit in which a column of $\ell$ nodes decouples has a dual description in terms of D-branes on a $\mathbb{Z}_\ell$ orbifold of the Kazama--Suzuki background \cite{Kazama:1988qp}
\begin{equation}\label{eq:noncrit-intro}
    \mathbb{R}^{1,3}\times 
 \frac{\mathbb{C}\times\text{SL}(2)_k/\text{U}(1)\times \text{SU}(2)_k/\text{U}(1)}{\mathbb{Z}_k[0,1,-1]\times \mathbb{Z}_\ell[1,0,-1]}\,.
\end{equation}
In the special case of $k=2$ the last factor trivialises and the spacetime dimension shrinks, generalising the non-critical string description of $\mathcal{N}=2$ SCQCD \cite{Gadde:2009dj}. A similar construction applies to the partial decoupling limit of the $\mathbb{Z}_4$ example. A second T-duality furthermore relates this setup to the brane-box frame \cite{Hanany:1997tb,Hanany:1998it,Hanany:1998ru}, while more general decoupling limits may be described in terms of brane tilings \cite{Hanany:2005ve,Franco:2005rj,Feng:2005gw}. The protected spectrum supports this picture: in the two-node decoupling limits of the $\mathbb{Z}_4$ and $\mathbb{Z}_2\times\mathbb{Z}_2$ theories the untwisted BPS towers match the KK spectrum of an $AdS_5\times S^1\times\mathcal{M}$ background \cite{Klebanov:2004ya} with reduced compact dimensionality, and the extra states correspond to strings that remain at the AdS scale even when the interacting sector is strongly coupled.

\paragraph{Structure of the paper} The remainder of this paper provides an explicit $\mathcal N=1$ realisation of this general picture. Section~\ref{sec:part I} reviews the field-theoretic and spectral tools developed in \textbf{Part~I} \cite{Mantegazza:2026rni} and introduces the two $\mathbb{Z}_4$ and $\mathbb{Z}_2\times\mathbb{Z}_2$ example SCFTs we will focus on in the following. We then determine special loci on their conformal manifolds which consist of decoupling limits and symmetry-enhancement points. In Section \ref{Sec:Special_Loci} we study the behaviour of the protected spectrum at these points and observe additional towers of BPS states, which are exponentially degenerate in decoupling limits and polynomially degenerate at finite symmetry-enhancement points. In Section~\ref{Sec:non_critical} we propose a non-critical string dual to the two-node decoupling limit of both $\mathbb{Z}_4$ and $\mathbb{Z}_2\times\mathbb{Z}_2$ and probe it using the gauge theory spectrum we determined before. We also comment on the string-side interpretation of the other special loci. In Section~\ref{Sec:Conclusion} we summarise our findings and discuss important open questions and future directions, one of which being the connection to $\mathcal{N}=1$ SQCD. Technical details on superconformal representation theory and the conformal manifolds are presented in two appendices. 

\section{\texorpdfstring{$\mathcal{N}=1$}{N=1} orbifolds and their conformal manifolds}\label{sec:part I}

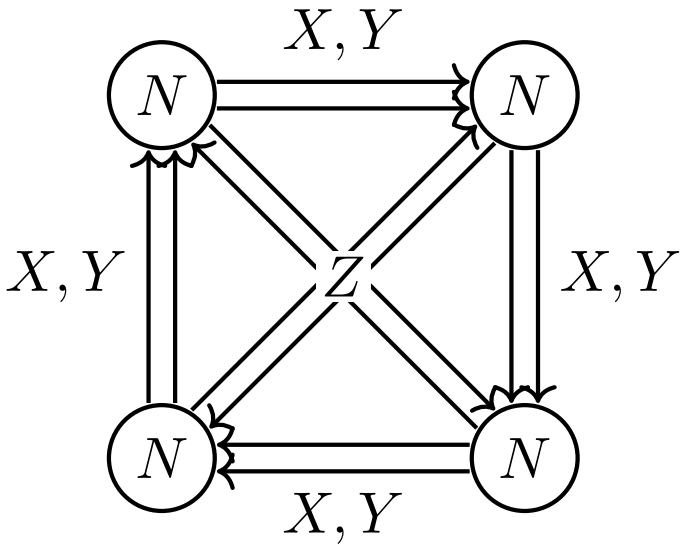
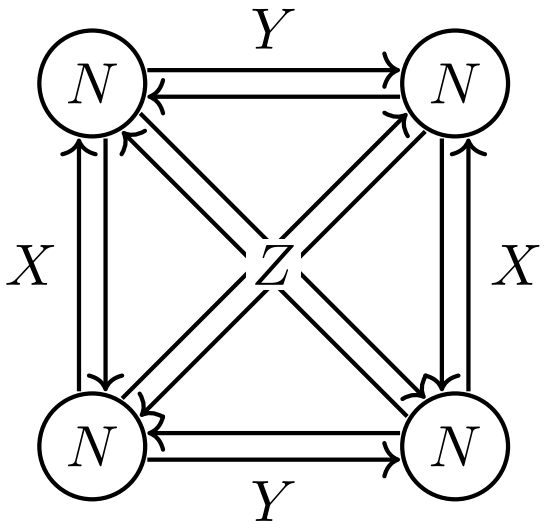
\begin{figure}[t]
\centering

% ============================================================
% ORIGINAL Z_4 QUIVER
% ============================================================
\begin{subfigure}{0.46\textwidth}
\centering
\begin{tikzpicture}[
    vertex/.style={
        circle,
        draw,
        minimum size=7mm,
        thick,
        inner sep=0pt
    },
    arrow/.style={->, thick},
    scale=0.8
]
\def\off{2.5pt}
\def\offd{1.7pt}

\node[vertex] (q1) at (0,0) {$N$};
\node[vertex] (q2) at (3,0) {$N$};
\node[vertex] (q3) at (3,3) {$N$};
\node[vertex] (q4) at (0,3) {$N$};

% ======================
% q1 -- q2: X,Y
% ======================
\draw[
    arrow,
    transform canvas={yshift=\off}
]
    (q2) -- (q1);

\draw[
    arrow,
    transform canvas={yshift=-\off}
]
    (q2) -- node[below] {$X,Y$} (q1);

% ======================
% q2 -- q3: X,Y
% ======================
\draw[
    arrow,
    transform canvas={xshift=-\off}
]
    (q3) -- (q2);

\draw[
    arrow,
    transform canvas={xshift=\off}
]
    (q3) -- node[right] {$X,Y$} (q2);

% ======================
% q3 -- q4: X,Y
% ======================
\draw[
    arrow,
    transform canvas={yshift=\off}
]
    (q4) -- node[above] {$X,Y$} (q3);

\draw[
    arrow,
    transform canvas={yshift=-\off}
]
    (q4) -- (q3);

% ======================
% q4 -- q1: X,Y
% ======================
\draw[
    arrow,
    transform canvas={xshift=-\off}
]
    (q1) -- node[left] {$X,Y$} (q4);

\draw[
    arrow,
    transform canvas={xshift=\off}
]
    (q1) -- (q4);

% ======================
% q4 <-> q2: Z
% ======================
\draw[
    arrow,
    transform canvas={xshift=\offd,yshift=\offd}
]
    (q4) -- (q2);

\draw[
    arrow,
    transform canvas={xshift=-\offd,yshift=-\offd}
]
    (q2) -- (q4);

% ======================
% q1 <-> q3: Z
% ======================
\draw[
    arrow,
    transform canvas={xshift=-\offd,yshift=\offd}
]
    (q1) -- (q3);

\draw[
    arrow,
    transform canvas={xshift=\offd,yshift=-\offd}
]
    (q3) -- (q1);

\node[
    fill=white,
    inner sep=1pt
] at (1.5,1.5) {$Z$};

\end{tikzpicture}

\caption{$\mathbb Z_4$ orbifold}
\label{Fig:Z4Quiver}
\end{subfigure}
\hfill
% ============================================================
% ORIGINAL Z_2 x Z_2 QUIVER
% ============================================================
\begin{subfigure}{0.46\textwidth}
\centering
\begin{tikzpicture}[
    vertex/.style={
        circle,
        draw,
        minimum size=7mm,
        thick,
        inner sep=0pt
    },
    arrow/.style={->, thick},
    scale=0.8
]
\def\off{2.5pt}
\def\offd{1.7pt}

\node[vertex] (q1) at (0,0) {$N$};
\node[vertex] (q2) at (3,0) {$N$};
\node[vertex] (q3) at (3,3) {$N$};
\node[vertex] (q4) at (0,3) {$N$};

% ======================
% q1 -- q2: X,Y
% ======================
\draw[
    arrow,
    transform canvas={yshift=\off}
]
    (q2) -- (q1);

\draw[
    arrow,
    transform canvas={yshift=-\off}
]
    (q1) -- node[below] {$Y$} (q2);

% ======================
% q2 -- q3: X,Y
% ======================
\draw[
    arrow,
    transform canvas={xshift=-\off}
]
    (q3) -- (q2);

\draw[
    arrow,
    transform canvas={xshift=\off}
]
    (q2) -- node[right] {$X$} (q3);

% ======================
% q3 -- q4: X,Y
% ======================
\draw[
    arrow,
    transform canvas={yshift=\off}
]
    (q4) -- node[above] {$Y$} (q3);

\draw[
    arrow,
    transform canvas={yshift=-\off}
]
    (q3) -- (q4);

% ======================
% q4 -- q1: X,Y
% ======================
\draw[
    arrow,
    transform canvas={xshift=-\off}
]
    (q1) -- node[left] {$X$} (q4);

\draw[
    arrow,
    transform canvas={xshift=\off}
]
    (q4) -- (q1);

% ======================
% q4 <-> q2: Z
% ======================
\draw[
    arrow,
    transform canvas={xshift=\offd,yshift=\offd}
]
    (q4) -- (q2);

\draw[
    arrow,
    transform canvas={xshift=-\offd,yshift=-\offd}
]
    (q2) -- (q4);

% ======================
% q1 <-> q3: Z
% ======================
\draw[
    arrow,
    transform canvas={xshift=-\offd,yshift=\offd}
]
    (q1) -- (q3);

\draw[
    arrow,
    transform canvas={xshift=\offd,yshift=-\offd}
]
    (q3) -- (q1);

\node[
    fill=white,
    inner sep=1pt
] at (1.5,1.5) {$Z$};

\end{tikzpicture}

\caption{$\mathbb Z_2 \times \mathbb{Z}_2$ orbifold}
\label{Fig:Z2Z2Quiver}
\end{subfigure}

\caption{
(a): Quiver diagram of the $\mathbb Z_4$ orbifold theory.
(b): Quiver diagram of the $\mathbb Z_2 \times \mathbb{Z}_2$ orbifold theory.
Circular vertices denote $\text{SU}(N)$ gauge symmetries while arrows correspond to bifundamental chiral multiplets. Throughout this paper, we number the four nodes clockwise starting from the upper-left corner, using indices $i\in \{1,2,3,4\}$, and retain their relative positions in the quivers obtained by decoupling gauge nodes. Note the subtle difference in arrow directions.
}
\label{Fig:Z4-and-Z2Z2}
\end{figure}

To set up the framework of the paper, let us quickly review the previous discussion of $\mathcal{N}=1$ orbifold theories in \textbf{Part~I} \cite{Mantegazza:2026rni} and then specialise to two instructive examples, the $\mathbb{Z}_4$ and $\mathbb{Z}_2\times \mathbb{Z}_2$ quiver gauge theories whose quiver diagrams are depicted in Figure \ref{Fig:Z4-and-Z2Z2}. In the following sections we will mostly focus on these examples for concreteness, expecting more general orbifold theories to exhibit similar behaviour. 

\subsection{Summary of Part I}\label{sec:lightningreview}

The $\mathcal N=1$ orbifold theories we consider here are obtained by taking the quotient of $\mathcal{N}=4$ SYM by a discrete Abelian subgroup $\Gamma$ of the $ \text{SU}(4)$ R-symmetry
\begin{equation}
    \Gamma\subset \text{SU}(3)\subset \text{SU}(4),
\end{equation}
preserving four supercharges \cite{Kachru:1998ys,Lawrence:1998ja}. We identify two families of Abelian orbifolds generated by $\Gamma=\mathbb{Z}_k$ and $\Gamma=\mathbb{Z}_k\times\mathbb{Z}_{\ell}$, acting on the three complex scalars of $\mathcal{N}=4$ SYM and their superpartners as
\begin{equation}
\begin{split}
   \mathbb{Z}_k[a_X, a_Y, a_Z]& \qquad\,\,\, \gamma: \,\quad(X,Y,Z) \to \left(\omega_k^{a_X}X,\omega_k^{a_Y}Y,\omega_k^{a_Z}Z\right)\,,\qquad \,\omega_k=\exp(\tfrac{2\pi i}{k})\, , \\
   \mathbb{Z}_k \times \mathbb{Z}_\ell& \quad   \begin{cases}
    \gamma_X: &\,\, (X,Y,Z) \to \left(\omega_kX,Y,\omega_k^{-1}Z\right)\,,\qquad \qquad\,\,\,\omega_k=\exp(\frac{2\pi i}{k})\,,\\
    \gamma_Y: &\,\, (X,Y,Z) \to \left(X,\omega_\ell Y,\omega_\ell^{-1}Z\right)\,,\,\,\qquad\qquad \,\,\omega_\ell=\exp(\frac{2\pi i}{\ell})\,,\end{cases}
\end{split}
\end{equation}
where the configuration numbers $a_i$ satisfy $a_X + a_Y + a_Z = 0 \mod k$ and $a_i \neq 0 \mod k$ so that exactly $\Nm=1$ supersymmetry is preserved.
On the gravity side these theories are dual to type-IIB string theory on $AdS_5\times S^5/\Gamma$, while on the field-theory side they are described by $\mathcal{N}=1$ quiver gauge theories with $|\Gamma|$ gauge nodes and bifundamental chiral multiplets descending from the three complex scalars $X,Y,Z$ of the parent theory. After decoupling the non-conformal Abelian gauge factors, the interacting theory has gauge group $\text{SU}(N)^{|\Gamma|}$ and an inherited cubic superpotential. In the large-$N$ holographic description, single-trace operators correspond to single-particle (or rather single-closed-string) bulk states. Their scaling dimensions determine the corresponding energies in AdS units, allowing us to investigate bulk towers of states through the spectrum of gauge-invariant operators. Gauge-invariant single-trace operators are equivalently described by closed paths in the quiver diagram associated to the theory at hand (see Figures \ref{Fig:Z4-and-Z2Z2} and \ref{Fig:Z4Decoupling} for examples). 

We briefly fix our trace conventions. Fields carry fundamental and antifundamental indices of the gauge nodes they connect, e.g. $F^{A_i}{}_{B_i}$ and $X^{A_i}{}_{B_{i+a_X}}$. In products of fields, adjacent indices are implicitly contracted, for example $ (FX)^{A_i}{}_{C_{i+a_X}} =F^{A_i}{}_{B_i}X^{B_i}{}_{C_{i+a_X}}$. We can therefore denote single-trace operators in an almost index-free form as $ \Tr_i(FXXXY\cdots), $ where the subscript $i$ specifies the initial gauge node and the contractions along the chain can be read off from the quiver diagram. Closure of the trace precisely encodes the orbifold projection.

The protected spectrum at the orbifold point provides a reference against which we can identify the additional protected states appearing at special loci. \textbf{Part~I}  \cite{Mantegazza:2026rni} determined this spectrum at large $N$, including both the untwisted sector and the special twisted sectors. The untwisted sector follows from decomposing the protected $\mathcal{N}=4$ spectrum into $\mathcal{N}=1$ multiplets and imposing the orbifold projection. In the bulk, these are the states descending from the Kaluza--Klein spectrum of type-IIB supergravity on $S^5$ \cite{Kim:1985ez}. In addition, orbifold group elements that leave an $S^1\subset S^5$ fixed define \emph{special twisted sectors}, which support additional protected towers with a local description on $AdS_5\times S^1$ \cite{Gukov:1998kk, Gadde:2009dj}. As a consistency check of this construction we use the superconformal index \cite{Kinney:2005ej,Romelsberger:2005eg,Rastelli:2016tbz} in the unrefined form
\begin{equation}
    \Im(t,x) = \Tr_{\ker \Hm} (-1)^F t^{\frac{2}{3}(\Delta + j_2)} x^{2 j_1} \, ,
    \label{Eq:Index_Alpha_T}
\end{equation}
where $\mathcal H = \Delta -2  j_2 - \frac{3}{2}r$. The spin quantum numbers are denoted by $j_1,j_2$ and the $\text{U}(1)_r$ R-charge by $r$. Another set of fugacities commonly used in the literature is $p,q$ defined as
\begin{equation}
    t = (pq)^{\frac{1}{2}} \,, \quad x = \left (\frac{p}{q} \right )^{\frac{1}{2}} \, .
\end{equation}
The untwisted and special twisted BPS spectra determined in \textbf{Part~I} \cite{Mantegazza:2026rni} exactly reproduce the large-$N$ single-trace superconformal indices (see also \cite{Nakayama:2005mf})
\begin{equation}
    \begin{split}
         \Im^{s.t.}_{\mathbb{Z}_k[a_X, a_Y, a_Z]}(t)&= \ell_X \frac{t^{\frac{2k}{3\ell_X}}}{1- t^{\frac{2k}{3\ell_X}}} + \ell_Y \frac{t^{\frac{2k}{3\ell_Y}}}{1- t^{\frac{2k}{3\ell_Y}}}  + \ell_Z \frac{t^{\frac{2k}{3\ell_Z}}}{1- t^{\frac{2k}{3\ell_Z}}} \, , \quad  \ell_i = \text{gcd}(k,a_i) \, ,\\
          \Im^{s.t.}_{\mathbb{Z}_k \times \mathbb{Z}_{\ell}}(t)&= \ell \frac{t^{\frac{2k}{3}}}{1- t^{\frac{2k}{3}}} + k \frac{t^{\frac{2\ell}{3}}}{1- t^{\frac{2\ell}{3}}}  + \text{gcd}(k,\ell) \frac{t^{\frac{2k \, \ell}{3 \text{gcd}(k,\ell)}}}{1- t^{\frac{2k \, \ell}{3\text{gcd}(k,\ell)}}} \, ,
    \end{split}
    \label{Eq:Zk_ZkZl_indices}
\end{equation}
which both turn out to be $x$-independent.
Note that the index is invariant under exactly marginal deformations and computes a net degeneracy of short multiplets \cite{Kinney:2005ej,Romelsberger:2005eg,Rastelli:2016tbz}; this invariance, however, while allowing us to match some protected contributions at different points of the conformal manifold, does not imply that the number of protected states remains unchanged. Indeed, the multiplicities of BPS multiplets may jump at special loci on the conformal manifold as a consequence of multiplet recombination~\cite{Kinney:2005ej,Green:2010da, Beem:2012yn, Kim:2018lfo, Razamat:2020pra}. We will therefore combine the index with a direct analysis of operator dimensions.

Before studying limits of the conformal manifold, we must identify which couplings can be varied while preserving conformality. In the holographic description, these exactly marginal directions parametrise continuous deformations of the AdS vacuum. In gauge theory we may construct BPS operators of protected conformal dimension $\Delta=4$, which, added to the Lagrangian, generate marginal deformations. However, these deformations may be obstructed if the operators recombine with conserved flavour currents and develop an anomalous dimension. Continuous global symmetries -- the non-anomalous combinations of the decoupled $\text{U}(1)$ gauge factors as well as flavour symmetries of the quiver -- have conserved currents in short $\hat{\Cm}_{(0,0)}$ multiplets, where we refer the reader to Appendix \ref{App:N1Reps} for our notation of $\Nm=1$ superconformal multiplets. Marginal chiral operators instead sit in $\bar{\mathcal{B}}_{2(0,0)}$ multiplets and their conjugates in $\Bm_{-2(0,0)}$. A marginal operator need not generate an exactly marginal deformation: if the deformation breaks a continuous flavour symmetry, the corresponding current can recombine with the marginal operator and its conjugate,
\begin{equation}
    \mathcal{A}^{\,2}_{0(0,0)}
    \;\longrightarrow\;
    \hat{\mathcal C}_{(0,0)}
    \oplus
    \mathcal{B}_{-2(0,0)}
    \oplus
    \bar{\mathcal{B}}_{2(0,0)} .
    \label{eq:review-C00}
\end{equation}
Accordingly, the conformal manifold is locally described as a quotient of the space of marginal couplings by the complexified continuous flavour group \cite{Green:2010da,Cordova:2016xhm, Razamat:2020pra},
\begin{equation}
    \mathcal{M}_{\rm C}\simeq\{\lambda_i\}/G_F^{\mathbb C}\,.
    \label{eq:review-conformal-quotient}
\end{equation}
This quotient is understood as the space of orbits containing a solution of the moment-map (D-term) conditions, which at weak coupling coincide with the vanishing of the beta function. In particular, protected marginal operators present at a special fixed point need not extend to independent directions on the conformal manifold. This is precisely why the number of short multiplets can increase at symmetry-enhancement loci without changing the dimension of the conformal manifold. The quotient therefore identifies the truly independent deformation directions, discarding the ones related by flavour symmetries or not extending the conformal manifold.

For our purposes, the exactly marginal deformations fall into two broad classes. The first consists of \emph{gauge-coupling deformations}. The overall coupling $g_0$ inherited from the $\Nm=4$ coupling is always exactly marginal, while only certain relative deformations survive after current-multiplet recombination. We can then parametrise this submanifold by an overall coupling $g_0$ and ratios
\begin{equation}
    \kappa_i=\frac{g_i}{g_0},
    \qquad
    \sum_i\kappa_i^2=|\Gamma| \,,
    \label{eq:review-kappa}
\end{equation}
where $i$ runs over all gauge nodes in the quiver diagram. The overall coupling $g_0$ controls perturbation theory, whereas the (generically interdependent) ratios $\kappa_i$ allow us to weaken selected gauge interactions while keeping others finite. The limits $\kappa_i\to0$ produce the partial decoupling boundaries discussed in Section \ref{sec:swampland}. Although these boundaries occur at finite coordinate values, $\kappa_i=0$, they lie at infinite Zamolodchikov distance. Finally, we note that conformality relates the gauge and superpotential couplings, so motion along this ``gauge-coupling submanifold'' generally involves a correlated variation of both.

The second class consists of genuine \emph{superpotential deformations}. All theories admit the universal Leigh--Strassler deformation inherited from the parent $\mathcal{N}=4$ theory \cite{Leigh:1995ep,Aharony:2002tp}. Special orbifold actions may allow further cubic marginal operators, but not all of them define exactly marginal directions: some are obstructed by the flavour quotient and are instead marginally irrelevant
\cite{Aharony:2002tp,Green:2010da, Mantegazza:2026rni}. For the examples discussed below, the only marginal superpotential modulus is the universal Leigh--Strassler deformation, whose strength we denote by $h$. The parameters $\{g_0, \kappa_i,h\}$ thus provide convenient coordinates on the real slice of the conformal manifolds that we will probe.

These deformations allow us to compare the two physically different mechanisms for spectral enhancement that we introduced in Section \ref{sec:swampland}: \emph{Partial gauge-decoupling limits} and \emph{flavour-symmetry enhancement loci} reached through superpotential deformations. Comparing their protected spectra allows us to distinguish features associated with infinite distance directions from those associated with symmetry enhancement more generally. 

To determine which states approach shortening thresholds and start contributing to the number of protected states, we must follow their scaling dimensions as the couplings vary. Holographically, these determine the energies of the corresponding bulk states in AdS units. We compute their leading quantum corrections using the planar one-loop dilatation operator constructed in \textbf{Part~I} \cite{Mantegazza:2026rni}.
At the orbifold point the dilatation operator is inherited from the harmonic action of $\mathcal{N}=4$ SYM \cite{Beisert:2003jj} and takes the form of a nearest-neighbour Hamiltonian 
\begin{equation}
    D=D_0+g_0^2 H+\mathcal{O}(g_0^4),
    \qquad
    H=\sum_{n=1}^{L}H_{n,n+1}\,,
    \label{eq:review-dilatation}
\end{equation}
where $L$ denotes the number of fields in the trace and $H_{n,n+1}$ acts on neighbouring pairs of fields.
The spectral problem then reduces to diagonalisation of finite mixing matrices between operators with equal lengths and global quantum numbers, where the kernel at the orbifold point reproduces the protected spectrum obtained independently from superconformal representation theory and the index.

Crucially, this construction can be continued away from the orbifold point \cite{Gadde:2009dj}. The elementary reshuffling processes of the harmonic action acquire weights determined by the local gauge and superpotential couplings, giving a coupling-dependent Hamiltonian
\begin{equation}
    H=H(\kappa_i,h)
\end{equation}
determined in \textbf{Part~I} \cite{Mantegazza:2026rni}. This allows us to track one-loop anomalous dimensions and operator mixing along the conformal manifold. Since the superconformal index only measures a signed sum over short multiplets, it cannot by itself resolve jumps in their total number. The one-loop spectrum complements it by identifying the eigenvalues that vanish and the operators that become candidate BPS states at special loci.

We now apply these tools to two orbifold theories that share a common interacting remainder in their partial decoupling limits. This allows us to ask whether the additional protected spectrum is a characteristic feature of that remainder, and how it differs from the spectrum appearing at finite-distance symmetry-enhancement loci.

\subsection{Example: The \texorpdfstring{$\mathbb{Z}_4$}{Z4} orbifold theory \label{sec:Z4}}

\begin{figure}[t]
\centering
% ============================================================
% DECOUPLED QUIVER
% ============================================================
\centering
\begin{tikzpicture}[
    vertex/.style={
        circle,
        draw,
        minimum size=7mm,
        thick,
        inner sep=0pt
    },
    squarevertex/.style={
        rectangle,
        draw,
        minimum size=8mm,
        thick,
        inner sep=0pt
    },
    arrow/.style={->, thick},
    scale=0.8
]
\def\offd{1.7pt}

\node[squarevertex] (p1) at (0,0) {$2N$};
\node[vertex]       (p2) at (3,0) {$N$};
\node[squarevertex] (p3) at (3,3) {$2N$};
\node[vertex]       (p4) at (0,3) {$N$};

% ======================
% p2 -> p1: mathfrak X
% ======================
\draw[arrow]
    (p2) --
    node[below] {$\mathfrak X$}
    (p1);

% ======================
% p3 -> p2: mathfrak X
% ======================
\draw[arrow]
    (p3) --
    node[right] {$\mathfrak X$}
    (p2);

% ======================
% p4 -> p3: mathfrak X
% ======================
\draw[arrow]
    (p4) --
    node[above] {$\mathfrak X$}
    (p3);

% ======================
% p1 -> p4: mathfrak X
% ======================
\draw[arrow]
    (p1) --
    node[left] {$\mathfrak X$}
    (p4);

% ======================
% p4 <-> p2: Z
% ======================
\draw[
    arrow,
    transform canvas={xshift=\offd,yshift=\offd}
]
    (p4) -- (p2);

\draw[
    arrow,
    transform canvas={xshift=-\offd,yshift=-\offd}
]
    (p2) -- (p4);

\draw[draw=none]
    (p4) --
    node[above right] {$Z$}
    (p2);

\end{tikzpicture}

\caption{
Quiver obtained by decoupling gauge nodes $2$ and $4$ in the $\mathbb{Z}_4$ orbifold theory. The circular vertices at nodes $1$ and $3$ denote the remaining $\text{SU}(N)$ gauge symmetries, while the square vertices denote the enhanced $\text{SU}(2N)$ flavour symmetries.}
\label{Fig:Z4Decoupling}
\end{figure}
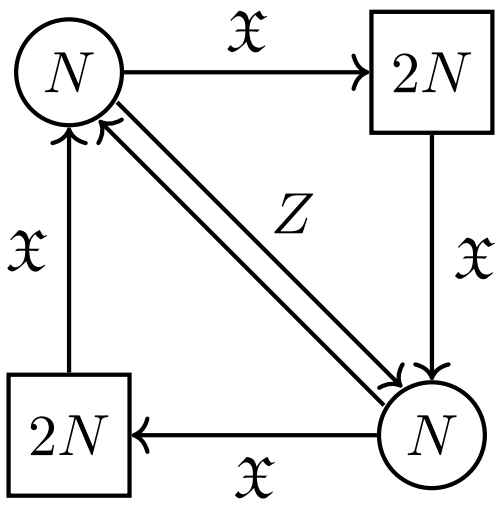

Up to field redefinitions, the unique $\mathcal{N}=1$ $\mathbb{Z}_4$ orbifold without further supersymmetry enhancement has configuration numbers $[a_X,a_Y,a_Z]=[1,1,2]$, which we will therefore not further specify in the rest of the paper. 
We start this section by presenting the relevant information about its conformal manifold, relegating technical details and the underlying computations to Appendix \ref{App:Marginal_Def}. The theory interpolating between the orbifold point and the different special loci is represented in Figure \ref{Fig:Z4Quiver}. The theory has four gauge nodes, which we label clockwise by the indices $i \in \{1,2,3,4\}$ and assume a periodic identification $i\sim i+ 4$. The chiral fields $X$ and $Y$ have the same orbifold charge, so their arrows run in parallel between neighbouring nodes. At the orbifold point, these fields are related by a global $\text{SU}(2)$ symmetry. The $Z$ arrows connect opposite nodes and complete the triangles of the inherited cubic superpotential. 

Once we turn on the couplings of the theory, we have to analyse which global symmetries remain unbroken by the various terms in the Lagrangian. As explained in Appendix \ref{App:Marginal_Def}, we can pick a basis for the non-anomalous $\text{U}(1)$'s preserved by the superpotential deformations which is diagonal in the $X$ and $Y$ fields. This consists of the baryonic and mesonic assignment 
\begin{alignat}{4}
\text{U}(1)_B:\quad & X_i \longmapsto e^{(-1)^{i+1}\alpha}X_i\,, \quad && Y_i \longmapsto e^{(-1)^{i+1}\alpha}Y_i\,, \quad && Z_{i,i+2} \longmapsto Z_{i,i+2}\,, \\
\text{U}(1)_M:\quad & X_i \longmapsto e^{\frac{\alpha}{2}}X_i\,, \quad && Y_i \longmapsto e^{\frac{\alpha}{2}}Y_i\,, \quad && Z_{i,i+2} \longmapsto e^{-\alpha}Z_{i,i+2}\,,
\end{alignat}
and of the diagonal Cartan element $\text{U}(1)_H$ of $\text{SU}(2)^4$
\begin{equation}\label{eq: U(1)H}
     \text{U}(1)_H:\quad X_i\longmapsto e^{\alpha}X_i\,, \quad Y_i\longmapsto e^{-\alpha}Y_i\,, \quad Z_i\longmapsto Z_i\,,
\end{equation}
where $\alpha$ is purely imaginary if we consider the compact $\text{U}(1)$, while for the complexified version in the quotient \eqref{eq:review-conformal-quotient} we assume $\alpha \in \mathbb{C}$.
The Cartan and mesonic symmetries presented above are the same as those used in \textbf{Part I} \cite{Mantegazza:2026rni}, where they were referred to as $\text{U}(1)_{\alpha}$ and $\text{U}(1)_{\beta}$, respectively. The node-dependent baryonic one is a twisted $\text{U}(1)$ symmetry carrying the non-trivial $\Zb_4$ character $(-1)^i$. We report the field content of the theory in the chosen $\text{U}(1)$ basis in Table \ref{Tab:Z4_Abe_fin}. 

\begin{table}
\begin{centering}
\begin{tabular}{c||c|c|c|c|c|c|c}
 & $\text{SU}(N)_i$ & $\text{SU}(N)_{i+1}$ & $\text{SU}(N)_{i+2}$ & $\text{U}(1)_M$ & $\text{U}(1)_B$ & $\text{U}(1)_H$ & $\text{U}(1)_r$ \tabularnewline
\hline
\hline 
$X_{i,i+1}$ & $\mathbf{N}$ & $\bar{\mathbf{N}}$ & $\mathbf{1}$ & $\frac{1}{2}$ & $(-1)^{i+1}$ & $1$ & $\frac{2}{3}$ \\
$Y_{i,i+1}$ & $\mathbf{N}$ & $\bar{\mathbf{N}}$ & $\mathbf{1}$ & $\frac{1}{2}$ & $(-1)^{i+1}$ & $-1$ & $\frac{2}{3}$ \\
$Z_{i,i+2}$ & $\mathbf{N}$ & $\mathbf{1}$ & $\bar{\mathbf{N}}$ & $-1$ & $0$ & $0$ & $\frac{2}{3}$ \\
\end{tabular}
\par\end{centering}
\caption{\label{Tab:Z4_Abe_fin}  Table of matter content of the $\mathbb{Z}_4$ theory listing the charges under the unbroken/non-anomalous gauge and global symmetries. }
\end{table}

\begin{figure}[t]
\centering
\includegraphics[width=0.95\textwidth]{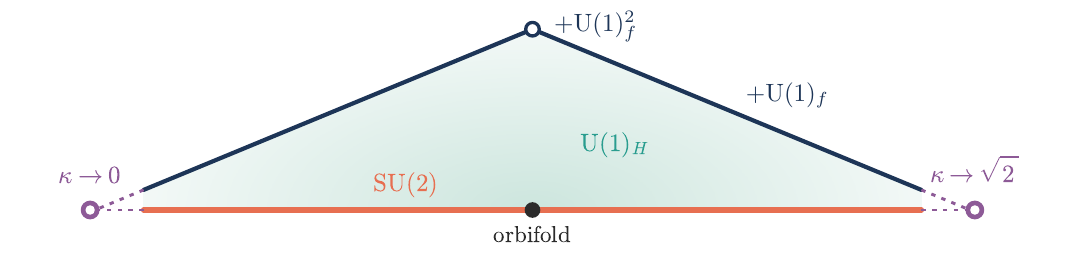}
\caption{\label{Fig:Z4ConformalManifold}
Schematic real slice of the conformal manifold of the $\mathbb{Z}_4$ orbifold theory at fixed overall gauge coupling $g_0>0$. The horizontal direction is the ratio of gauge couplings, $\kappa^2=g_2^2/g_0^2$, and the vertical direction is the Leigh--Strassler coupling $h$, where we only depict a fundamental cell of the $h\leftrightarrow -h$ identification. 
The superpotential preserves a diagonal $\mathrm{SU}(2)$ flavour symmetry along the orange line $h=0$, which contains the orbifold point at $\kappa=1$. For generic $h$ (shaded region), only its Cartan subgroup $\mathrm{U}(1)_H$ is preserved. On the dark blue boundary $|h|=h_{\max}(\kappa)$, some cubic interactions vanish and an additional global $\mathrm{U}(1)_f$ symmetry is restored (two at the marked point at $\kappa=1$). Both enhancement loci lie at finite distance.
The limits $\kappa\to0$ and $\kappa\to\sqrt2$, on the other hand, lie at infinite distance, and the allowed range of $h$ shrinks to zero there. For $\kappa\to0$ nodes $2$ and $4$ decouple, leaving an interacting $\mathrm{SU}(N)_1\times\mathrm{SU}(N)_3$ theory with a single complex modulus. The limit $\kappa\to\sqrt2$ is equivalent, with odd and even nodes exchanged.}
\end{figure}

The conformal manifold has complex dimension three (Appendix~\ref{App:Marginal_Def}). Two exactly marginal directions vary the gauge couplings together with the superpotential couplings required by conformality. On the real slice of Section~\ref{sec:lightningreview}, the odd nodes share one coupling, $g_1=g_3$, and the even nodes share another, $g_2=g_4$. We parametrise their overall and relative strengths by
\[
    g_0^2=\frac{g_1^2+g_2^2}{2}\,, \qquad \kappa=\frac{g_2}{g_0}\in[0,\sqrt{2}]\,.
\]
The third direction is the Leigh--Strassler deformation. Varying its parameter $h$ changes the relative strengths of the cubic superpotential interactions at fixed gauge couplings. We depict the submanifold spanned by $(\kappa,h)$ in Figure \ref{Fig:Z4ConformalManifold}. The orbifold point sits at $\kappa=1$ and $h=0$. 

Sending $g_0\to0$ at fixed $(\kappa,h)$ renders the entire quiver free. At fixed non-zero $g_0$, sending $\kappa\to0$ decouples nodes $2$ and $4$ while nodes $1$ and $3$ remain interacting. The limit $\kappa\to \sqrt{2}$ is equivalent with even and odd nodes exchanged. Moving towards $\kappa=0$ along the $h=0$ submanifold, the geodesic length grows as $|\log\kappa|$, signalling an infinite-distance limit. At the decoupled endpoint, the two vector multiplets of the even nodes and the two $Z$ multiplets linking them form a free sector with conserved higher-spin currents. 

After the decoupling limit, the interacting remainder has gauge group $\mathrm{SU}(N)_1\times\mathrm{SU}(N)_3$, as shown in Figure~\ref{Fig:Z4Decoupling}. The indices of the ungauged nodes become flavour labels, each $X,Y$ pair now supplies $2N$ copies of the same representation of its surviving gauge node, and the cubic interactions preserve two $\mathrm{SU}(2N)$ flavour groups. As we move to $\kappa \to 0$, the allowed range of $h$ shrinks to zero. It follows that the interacting theory itself has a single complex modulus, which simultaneously varies the common gauge coupling of its two nodes and the cubic couplings in the superpotential.

Finally, let us also consider the effect of the Leigh--Strassler deformation $h$. At $h=0$ the superpotential preserves a diagonal $\mathrm{SU}(2)$ flavour symmetry that rotates $X$ and $Y$ on all four sides of the quiver. This locus contains the orbifold point at $\kappa=1$ and extends to unequal gauge couplings. A generic value of $h$ breaks this $\mathrm{SU}(2)$ to its Cartan subgroup $\mathrm{U}(1)_H$, while at the maximal allowed $|h|=\min(\kappa^2,2-\kappa^2)$ on the real slice, some cubic interactions vanish, restoring an additional $\mathrm{U}(1)_f$ for unequal gauge couplings (or two at equal gauge couplings). Both symmetry-enhancement loci lie at finite Zamolodchikov distance.

\subsection{Example: The \texorpdfstring{$\mathbb{Z}_2\times \mathbb{Z}_2$}{Z2 x Z2} orbifold theory \label{sec:Z2Z2}}

\begin{table}[b]
\begin{centering}
\begin{tabular}{c||c|c|c|c|c|c}
 & $\text{U}(1)_{M_1}$ & $\text{U}(1)_{M_2}$ & $\text{U}(1)_{B_1}$ & $\text{U}(1)_{B_2}$ & $\text{U}(1)_{B_3}$ & $\text{U}(1)_r$ \tabularnewline
\hline
\hline 
$X_{i}$ & 1 & 0 & $\chi_a(i)$ & $\chi_b(i)$ & 0 & $\frac{2}{3}$ \\
$Y_{i}$ & 0 & 1 & 0 & $\chi_b(i)$ & $\chi_{ab}(i)$ & $\frac{2}{3}$ \\
$Z_{i}$ & -1  & -1 & $\chi_a(i)$ & 0 & $\chi_{ab}(i)$ & $\frac{2}{3}$ \\
\end{tabular}
\par\end{centering}
\caption{\label{Tab:Z2Z2_Abe_fin}  Table of matter content of the $\mathbb{Z}_2 \times \mathbb{Z}_2$ theory listing the charges under the unbroken/non-anomalous global symmetries. }
\end{table}

We now turn to the $\mathbb{Z}_2 \times \mathbb{Z}_2$ orbifold theory, keeping the same labelling of the four $\mathrm{SU}(N)$ gauge nodes as in Section~\ref{sec:Z4}. Here the chiral fields $X$, $Y$ and $Z$ carry distinct orbifold charges, so their arrows lead from each node to three different neighbours, as shown in Figure~\ref{Fig:Z2Z2Quiver}. Each cubic interaction in the inherited superpotential follows a triangle with one arrow of each type.

Once we turn on generic couplings, five non-anomalous $\mathrm{U}(1)$ flavour symmetries remain, two mesonic and three baryonic. The mesonic symmetries act uniformly on all four nodes. We choose their generators to assign charges $(1,0,-1)$ and $(0,1,-1)$ to $(X,Y,Z)$ under $\mathrm{U}(1)_{M_1}$ and $\mathrm{U}(1)_{M_2}$, respectively, so that every cubic interaction is neutral under both. The baryonic charges depend on the nodes at the two ends of each arrow and can be expressed in terms of the three non-trivial orbifold characters. In our node ordering these read
\begin{equation}
\begin{tabular}{c|c c c c}
    $i$ & 1 & 2 & 3 & 4 \\
    \hline
    $\chi_a(i)$ & 1 & 1 & -1 & -1 \\
    $\chi_b(i)$ & 1 & -1 & 1 & -1 \\
    $\chi_{ab}(i)$ & 1 & -1 & -1 & 1
\end{tabular}
\label{Tab:Orb_Char}
\end{equation}
The ${\rm U(1)}$ assignments are listed in Table~\ref{Tab:Z2Z2_Abe_fin}.

The conformal manifold has complex dimension five. In its interior we can vary all four gauge couplings independently, adjusting the superpotential couplings to preserve conformality. On the real slice introduced in Section~\ref{sec:lightningreview}, we parametrise these directions by
\[
    g_0^2=\frac{1}{4}\sum_{i=1}^4 g_i^2\,, \qquad \kappa_i=\frac{g_i}{g_0}\,, \qquad \sum_{i=1}^4\kappa_i^2=4\,,
\]
so that $g_0$ sets the overall coupling and three of the ratios $\kappa_i\in[0,\sqrt{2}]$ can be varied independently. The fifth direction is the Leigh--Strassler deformation, whose parameter $h$ changes the relative strengths of the cubic superpotential interactions at fixed gauge couplings. The orbifold point sits at $\kappa_i=1$ and $h=0$.

\begin{figure}[t]
\centering
% ============================================================
% LEFT: Z2 x Z2, one node decoupled
% ============================================================
\begin{subfigure}[t]{0.48\linewidth}
\centering
\begin{tikzpicture}[
    vertex/.style={circle, draw, minimum size=7mm, thick, inner sep=0pt},
    squarevertex/.style={rectangle, draw, minimum size=7mm, thick, inner sep=0pt},
    arrow/.style={->, thick},
    scale=0.8
]
\def\off{2.5pt}
\def\offd{1.7pt}

\node[vertex] (q1) at (0,0) {$N$};
\node[vertex] (q2) at (3,0) {$N$};
\node[vertex] (q3) at (3,3) {$N$};
\node[squarevertex] (q4) at (0,3) {$N$};

% q1 -- q2
\draw[arrow, transform canvas={yshift=\off}]  (q2) -- (q1);
\draw[arrow, transform canvas={yshift=-\off}] (q1) -- node[below] {$Y$} (q2);
% q2 -- q3
\draw[arrow, transform canvas={xshift=-\off}] (q3) -- (q2);
\draw[arrow, transform canvas={xshift=\off}]  (q2) -- node[right] {$X$} (q3);
% q3 -- q4
\draw[arrow, transform canvas={yshift=\off}]  (q4) -- node[above] {$Y$} (q3);
\draw[arrow, transform canvas={yshift=-\off}] (q3) -- (q4);
% q4 -- q1
\draw[arrow, transform canvas={xshift=-\off}] (q1) -- node[left] {$X$} (q4);
\draw[arrow, transform canvas={xshift=\off}]  (q4) -- (q1);
% q4 <-> q2: Z
\draw[arrow, transform canvas={xshift=\offd,yshift=\offd}]   (q4) -- (q2);
\draw[arrow, transform canvas={xshift=-\offd,yshift=-\offd}] (q2) -- (q4);
% q1 <-> q3: Z
\draw[arrow, transform canvas={xshift=-\offd,yshift=\offd}]  (q1) -- (q3);
\draw[arrow, transform canvas={xshift=\offd,yshift=-\offd}]  (q3) -- (q1);

\node[fill=white, inner sep=1pt] at (1.5,1.5) {$Z$};
\end{tikzpicture}
\caption{Single-node decoupling ($g_1\to0$)}
\label{Fig:Z2Z2SingleDecoupling}
\end{subfigure}
\hfill
% ============================================================
% RIGHT: DECOUPLED QUIVER
% ============================================================
\begin{subfigure}[t]{0.48\linewidth}
\centering
\begin{tikzpicture}[
    vertex/.style={circle, draw, minimum size=7mm, thick, inner sep=0pt},
    squarevertex/.style={rectangle, draw, minimum size=8mm, thick, inner sep=0pt},
    arrow/.style={->, thick},
    scale=0.8
]
\def\offd{1.7pt}

\node[squarevertex] (p1) at (0,0) {$2N$};
\node[vertex]       (p2) at (3,0) {$N$};
\node[squarevertex] (p3) at (3,3) {$2N$};
\node[vertex]       (p4) at (0,3) {$N$};

\draw[arrow] (p2) -- node[below] {$\mathfrak X$} (p1);
\draw[arrow] (p3) -- node[right] {$\mathfrak X$} (p2);
\draw[arrow] (p4) -- node[above] {$\mathfrak X$} (p3);
\draw[arrow] (p1) -- node[left]  {$\mathfrak X$} (p4);

% p4 <-> p2: Z
\draw[arrow, transform canvas={xshift=\offd,yshift=\offd}]   (p4) -- (p2);
\draw[arrow, transform canvas={xshift=-\offd,yshift=-\offd}] (p2) -- (p4);
\draw[draw=none] (p4) -- node[above right] {$Z$} (p2);
\end{tikzpicture}
\caption{Two-node decoupling ($g_2,g_4\to0$)}
\label{Fig:Z2Z2DoubleDecoupling}
\end{subfigure}

\caption{\label{Fig:Z2Z2Decoupling}
Decoupling limits of the $\mathbb{Z}_2 \times \mathbb{Z}_2$ quiver gauge theory. Circular vertices denote $\text{SU}(N)$ gauge symmetries, while square vertices denote flavour symmetries. We may decouple either a single (a) or two gauge nodes (b). In the latter case the resulting flavour symmetry is enhanced and the theory matches the $\mathbb{Z}_4$ decoupling limit in Figure \ref{Fig:Z4Decoupling}.
}
\end{figure}
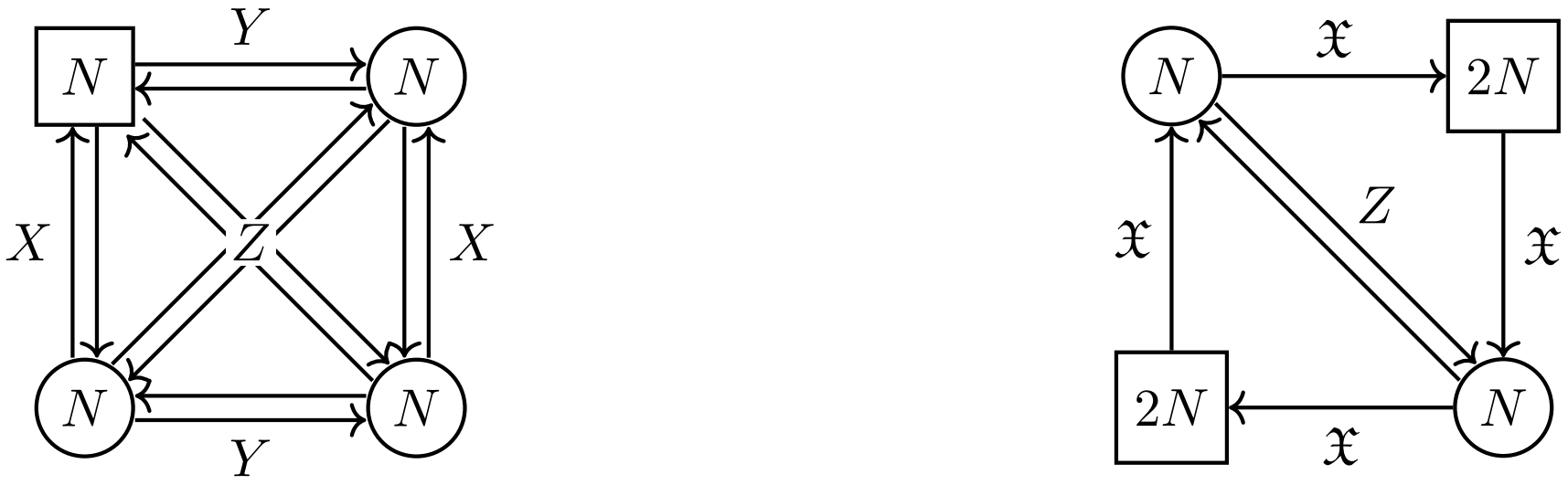

Sending $g_0\to0$ at fixed $\kappa_i$ and $h$ again makes the whole quiver free, while at fixed non-zero $g_0$ we can decouple either one or two nodes at infinite Zamolodchikov distance. Consider first the limit $g_1\to0$ with the other three gauge couplings kept non-zero. The vector multiplet at node $1$ becomes free, and $\mathrm{SU}(N)_1$ acts as a flavour symmetry of the interacting three-node quiver shown in Figure~\ref{Fig:Z2Z2SingleDecoupling}. Turning $g_1$ back on then gauges this flavour symmetry. Within the three-node theory the cubic couplings remain generically non-zero, so the Leigh--Strassler deformation survives the limit. Together with the three remaining gauge deformations, this gives four exactly marginal directions inherited from the parent theory.

For the two-node limit we may choose any pair of gauge couplings to vanish. We shall use $\kappa_2,\kappa_4\to0$ in analogy to the previous example. The vector multiplets at these nodes and the two $Z$ multiplets linking them form a free sector with conserved higher-spin currents, while the interacting remainder has gauge group $\mathrm{SU}(N)_1\times\mathrm{SU}(N)_3$, as reported in Figure~\ref{Fig:Z2Z2DoubleDecoupling}. As we approach this boundary, the allowed range of $h$ shrinks to zero and the two surviving gauge couplings approach the same maximal value $\kappa_1=\kappa_3=\sqrt{2}$ on our real slice.

To see why this gives the same interacting theory as in Section~\ref{sec:Z4}, consider the fields $X_{14}$ and $Y_{12}$. Once nodes $4$ and $2$ are ungauged, their colour indices become flavour labels, so these two fields supply $2N$ copies of the same representation of $\mathrm{SU}(N)_1$. Grouping the other fields in the same way brings the surviving cubic interactions to the form found for the $\mathbb{Z}_4$ theory, with the same two $\mathrm{SU}(2N)$ flavour groups. Both orbifolds thus reach the same family of interacting SCFTs, with a single complex modulus along which the common gauge and superpotential couplings vary simultaneously (see Appendix~\ref{App:Marginal_Def} for further details). In the next sections we will study the protected spectrum of this family in the flavour-singlet sector and demonstrate the appearance of extra BPS states.

Finally, let us consider the effect of the Leigh--Strassler deformation $h$. On the real slice, reality of the superpotential couplings requires $|h|\leq 2-\max_i\kappa_i^2$. When this bound is saturated, one or more cubic interactions vanish and the superpotential may admit additional phase rotations. In particular, at $\kappa_i=h=1$, where four of the eight cubic interactions vanish, the superpotential preserves eight independent $\mathrm{U}(1)$ symmetries, making three new Abelian currents protected at one-loop. However, cancellation of the mixed gauge anomalies imposes three independent constraints, leaving precisely the five flavour symmetries reported in Table~\ref{Tab:Z2Z2_Abe_fin} and giving a two-loop anomalous dimension to these flavour currents. More generally, we find no enhancement of the Abelian flavour symmetry anywhere on the real slice as long as all four gauge couplings remain non-zero.

\section{Special loci on the conformal manifold}
\label{Sec:Special_Loci}

In this section, we illustrate several interesting mechanisms that arise at special loci on the conformal manifold of $\Nm=1$ orbifold theories discussed in Section \ref{sec:swampland}.  Although the phenomena we describe are quite general and do not rely on any particular orbifold configuration, we will consider the two prototypical examples discussed in Section \ref{sec:part I} for concreteness. We distinguish two types of special loci on the conformal manifold which can be studied comprehensively. 

The first type consists of decoupling points at infinite distance on the conformal manifold: We may send gauge couplings to zero by sending $\kappa_i\to0$. In the $\mathbb{Z}_4$ theory only one relative gauge coupling deformation is exactly marginal so we can decouple only half of the quiver as depicted in Figure \ref{Fig:Z4Decoupling}. In the $\mathbb{Z}_2\times \mathbb{Z}_2 $ quiver we may decouple either a single gauge node or two gauge nodes at the same time, obtaining the theories in Figure \ref{Fig:Z2Z2Decoupling}. The latter case leads to the same interacting remainder theory as in the $\mathbb{Z}_4$ decoupling limit. We will show that the remainder theories feature new exponential towers of BPS states which were not present at finite distance. We focus mostly on the common remainder theory after two-node decoupling, and
discuss the one-node limit of the $\mathbb{Z}_2\times\mathbb{Z}_2$ theory
briefly at the end of Section~\ref{subsec:Dec_Extra}. It also features an
exponentially degenerate tower of extra protected states, but its inherited BPS
spectrum differs qualitatively from the two-node case, which will be important
for the dual description in Section~\ref{Sec:non_critical}.

The second type of special loci are symmetry-enhancement submanifolds. They lie at finite distance according to the Zamolodchikov metric and, as we will see, feature only polynomially growing towers of extra BPS states. These occur due to an enhancement of the global flavour symmetry and the presence of new protected operators charged under this symmetry. We will discuss both non-Abelian and Abelian flavour symmetry enhancement in the $\mathbb{Z}_4$ theory, while the $\Zb_2 \times \Zb_2$ theory does not admit any.

\subsection{Decoupling limits and the exponential tower}
\label{subsec:Dec_Extra}

\begin{table}
\begin{centering}
\begin{tabular}{c||c|c|c|c|c|c|c|c}
 & $\text{SU}(N)_1$ & $\text{SU}(N)_3$ & $\text{SU}(2N)_{13}$ & $\text{SU}(2N)_{31}$ & $\text{U}(1)_q$ & $\text{U}(1)_b$ & $\text{U}(1)_c$ & $\text{U}(1)_r$ \tabularnewline
\hline
\hline 
$\mathfrak{X}_{1}$ & $N$ & $1$ & $\bar{2N}$ & $1$ & $\frac{1}{2}$ & $0$ & $0$ &  $\frac{2}{3}$ \\
$\mathfrak{X}_{2}$ & $1$ & $\bar{N}$ & $2N$ & $1$ & $\frac{1}{2}$ & $1$ & $0$ &  $\frac{2}{3}$ \\
$\mathfrak{X}_{3}$ & $1$ & $N$ & $1$ & $\bar{2N}$ & $\frac{1}{2}$ & $0$ & $1$  & $\frac{2}{3}$ \\
$\mathfrak{X}_{4}$ & $\bar{N}$ & $1$ & $1$ & $2N$ & $\frac{1}{2}$ & $1$ & $1$ &  $\frac{2}{3}$ \\
$Z_{13}$ & $N$ & $\bar{N}$ & $1$ & $1$ & $-1$ & $-1$ & $-2$ &  $\frac{2}{3}$ \\
$Z_{31}$ & $\bar{N}$ & $N$ & $1$ & $1$ & $-1$ & $-1$ & $0$ &  $\frac{2}{3}$ \\
\end{tabular}
\par\end{centering}
\caption{\label{Tab:Dec_Abe_fin} Table of the matter content of the remainder theory after decoupling two gauge nodes, listing the charges under the unbroken/non-anomalous gauge and global symmetries. }
\end{table}

The two orbifold theories of Sections~\ref{sec:Z4} and~\ref{sec:Z2Z2} reach the same interacting $\mathcal{N}=1$ theory when $g_2,g_4\to0$, with non-vanishing overall coupling $g_0$. In this limit the vector multiplets at nodes $2$ and $4$ become free, together with the two chiral multiplets $Z_{24}$ and $Z_{42}$, giving rise to a tower of conserved higher-spin currents in this free sector. Here we are interested in the protected spectrum of the interacting remainder, whose gauge group is $\mathrm{SU}(N)_1\times\mathrm{SU}(N)_3$ and whose two nodes are still connected by the bifundamentals $Z_{13}$ and $Z_{31}$, as shown in Figure~\ref{Fig:Z4Decoupling}.

Once nodes $2$ and $4$ are ungauged, their colour indices become flavour labels, so the $X$ and $Y$ fields together supply $2N$ fundamentals and $2N$ antifundamentals at each surviving node. The cubic interaction containing $Z_{31}$ pairs the fundamentals of node $1$ with the antifundamentals of node $3$, while the interaction containing $Z_{13}$ pairs the other two sets. Each pairing preserves its own diagonal $\mathrm{SU}(2N)$, enhancing the non-Abelian flavour group to $\mathrm{SU}(2N)_{13} \times\mathrm{SU}(2N)_{31}$. This enhancement is between the global $\text{SU}(2)$ symmetries rotating the $X,Y$ chiral multiplets\footnote{At a generic point of the conformal manifold this flavour symmetry is broken by the Leigh--Strassler deformation. However, the decoupling limit restores the $\text{SU}(2)$ flavour symmetry. } in the interpolating model and the decoupled $\text{SU}(N)$ gauge groups, giving two $\text{SU}(2N)$ flavour groups. Further enhancement to a larger flavour group is explicitly obstructed by the charged $Z$ fields. We call 
\begin{equation}
\mathfrak{X}_{i} = \begin{pmatrix}
        X_{i,i+1}\\ Y_{i,i+1}
    \end{pmatrix}
    \label{Eq:Doublet}
\end{equation}
the multiplets charged under the new global symmetry and we report the field content of the remainder theory in Table \ref{Tab:Dec_Abe_fin}. In the $\Zb_2 \times \Zb_2$ theory, once nodes $2$ and $4$ are decoupled, $X_{14}$ and $Y_{12}$ (and likewise the other pairs) become $2N$ copies of the same $\text{SU}(N)_1$ representation and combine into $\mathfrak{X}$, as 
\begin{equation}
\begin{split}
   & \mathfrak{X}_{1 A} = \begin{pmatrix}
        X_{14} & Y_{12}
    \end{pmatrix} \,, \quad  \mathfrak{X}^{A}_{\phantom{A} 3} = \begin{pmatrix}
        Y_{43} \\ -X_{23}
    \end{pmatrix} \,, \\
    & \mathfrak{X}_{3 \dot A} = \begin{pmatrix}
        X_{32} & Y_{34}
    \end{pmatrix} \,, \quad  \mathfrak{X}^{\dot A}_{\phantom{\alpha} 1} = \begin{pmatrix}
        Y_{21} \\ -X_{41}
    \end{pmatrix} \,.
\end{split}
\label{Eq:Xfrak}
\end{equation}

On the real slice we consider, the two cubic superpotential couplings vary together with the common gauge coupling $g_1=g_3$ along the single exactly marginal direction of the interacting theory, giving a one-dimensional conformal manifold. The details are explicitly discussed in Appendix~\ref{App:Marginal_Def}.

In this subsection we proceed to study the decoupling limit just presented through the lens of the BPS states appearing as a consequence of the infinite-distance limit. Proceeding along the lines of \cite{Mantegazza:2026spd}, we will use the superconformal index of the flavour-singlet sector as a preliminary tool to show the existence of extra states arising in the decoupling limit and the one-loop dilatation operator \cite{Mantegazza:2026rni} as a cross-check to fix the quantum numbers of the lightest novel BPS state and assess its recombination into a long multiplet away from the infinite-distance point. The state determined in this way is then protected to all loop orders by the index.

\paragraph{Exponential growth of BPS states at the decoupling limit}
We begin with the single-trace index \eqref{Eq:Zk_ZkZl_indices} of the $\mathbb{Z}_4[1,1,2]$ and $\mathbb{Z}_2 \times \mathbb{Z}_2$ orbifold theories.
We refine the index by adding fugacities for each $\text{U}(1)$ flavour symmetry, which are reported in Tables \ref{Tab:Z4_Abe_fin} and \ref{Tab:Z2Z2_Abe_fin}. We will label them with fugacities corresponding to the name of the $\text{U}(1)$, so $m,b,h$ for the $\mathbb{Z}_4$ theory and $m_1,m_2,b_1,b_2,b_3$ for the $\mathbb{Z}_2 \times \Zb_2$ orbifold.
Single-trace operators are neutral under the baryonic symmetries $\text{U}(1)_B$ and $\text{U}(1)_{B_1},\text{U}(1)_{B_2},\text{U}(1)_{B_3}$, since every closed path in the quiver enters and leaves each node equally often; the single-trace index is therefore independent of the corresponding fugacities.\footnote{Baryonic charge is carried only by determinant operators, whose dimension grows linearly with $N$: at finite $N$ they contribute to the index at order $t^{\mathcal{O}(N)}$, and they drop out of the large-$N$ index at fixed $\Delta$. Holographically, they correspond to D3 branes wrapped on three-cycles of $S^5/\Gamma$~\cite{Gukov:1998kn}.}
The two refined indices read \cite{Mantegazza:2026rni}
\begin{equation}
\begin{split}
   & \Im^{\mathbb{Z}_4}(t,h,m)= \frac{ \frac{m^2 t^{\frac{8}{3}}}{h^4} }{1-\frac{m^2 t^{\frac{8}{3}}}{h^4}} + \frac{ m^2 h^4 t^{\frac{8}{3}} }{1-m^2 h^4 t^{\frac{8}{3}}} + \frac{2 \frac{ t^{\frac{4}{3}}}{m^2} }{1-\frac{ t^{\frac{4}{3}}}{m^2}} \, , \\
   & \Im^{\Zb_2 \times \Zb_2}(t,m_1,m_2)= 2 \frac{m_1^2 t^{\frac{4}{3}}}{1-m_1^2 t^{\frac{4}{3}}} + 2 \frac{m_2^2 t^{\frac{4}{3}}}{1-m_2^2 t^{\frac{4}{3}}} + 2 \frac{ \frac{t^{\frac{4}{3}}}{m_1^2 m_2^2}}{1-\frac{t^{\frac{4}{3}}}{m_1^2 m_2^2}}\, .
    \label{Eq:IndezZ4_Z2Z2} 
\end{split}
\end{equation}
These indices are saturated by the operator families
\begin{equation}
\begin{split}
     \Zb_4 &: \quad \Tr(\Wm^{a} \Xm ^{4b})\,, \,\,
     \Tr(\Wm^{a} \Ym^{4b})\,, \,\, \Tr(\Wm^{a}\Zm^{2c})\,, \quad a\in\{0,1,2\} \,,\quad b,c\in \mathbb{Z}_{>0} \, , \\
     \Zb_2 \times \Zb_2 &: \quad \Tr(\Wm^{a} \Xm ^{2b})\,, \,\,
     \Tr(\Wm^{a} \Ym ^{2b})\,, \,\,\Tr(\Wm^{a}\Zm^{2c})\,, \quad a\in\{0,1,2\} \,,\quad b,c\in \mathbb{Z}_{>0} \;.
\end{split}
\label{Eq:Op_Indices}
\end{equation}
Here the $\Xm$, $\Ym$ and $\Zm$ are the chiral superfields whose lowest scalar components are the respective $X$, $Y$ and $Z$ fields shown in Figure \ref{Fig:Z4-and-Z2Z2}, while the $\Wm$ are the vector-multiplet superfields, which should be inserted in a symmetrised fashion. The only difference in the counting is given by the fact that in the $\Zb_2 \times \Zb_2$ theory it is possible to build chains of $\Xm$ or $\Ym$ fields of length $2k$, $k\in \Zb_{>0}$, to form a gauge invariant operator, while for the $\Zb_4$ theory these operators have to wrap the quiver, forming length $4 k$ chains.
The operators counted in \eqref{Eq:Op_Indices} sit, respectively, in the multiplets 
\begin{equation}
\begin{split}
    & \Zb_4 : \quad \bar{\Bm}_{\frac{8}{3}b+a,(\frac{\delta_{a,1}}{2},0)}, \quad \bar{\Bm}_{\frac{8}{3}b+a,(\frac{\delta_{a,1}}{2},0)}, \quad \bar{\Bm}_{\frac{4}{3}c+a,(\frac{\delta_{a,1}}{2},0)} \, , \\
    & \Zb_2 \times \Zb_2 : \quad \bar{\Bm}_{\frac{4}{3}b+a,(\frac{\delta_{a,1}}{2},0)}, \quad \bar{\Bm}_{\frac{4}{3}b+a,(\frac{\delta_{a,1}}{2},0)}, \quad \bar{\Bm}_{\frac{4}{3}c+a,(\frac{\delta_{a,1}}{2},0)} \, .
\end{split}
\end{equation}

\begin{figure}[ht]
    \centering

    \begin{subfigure}{0.48\linewidth}
        \centering
        \includegraphics[width=\linewidth]{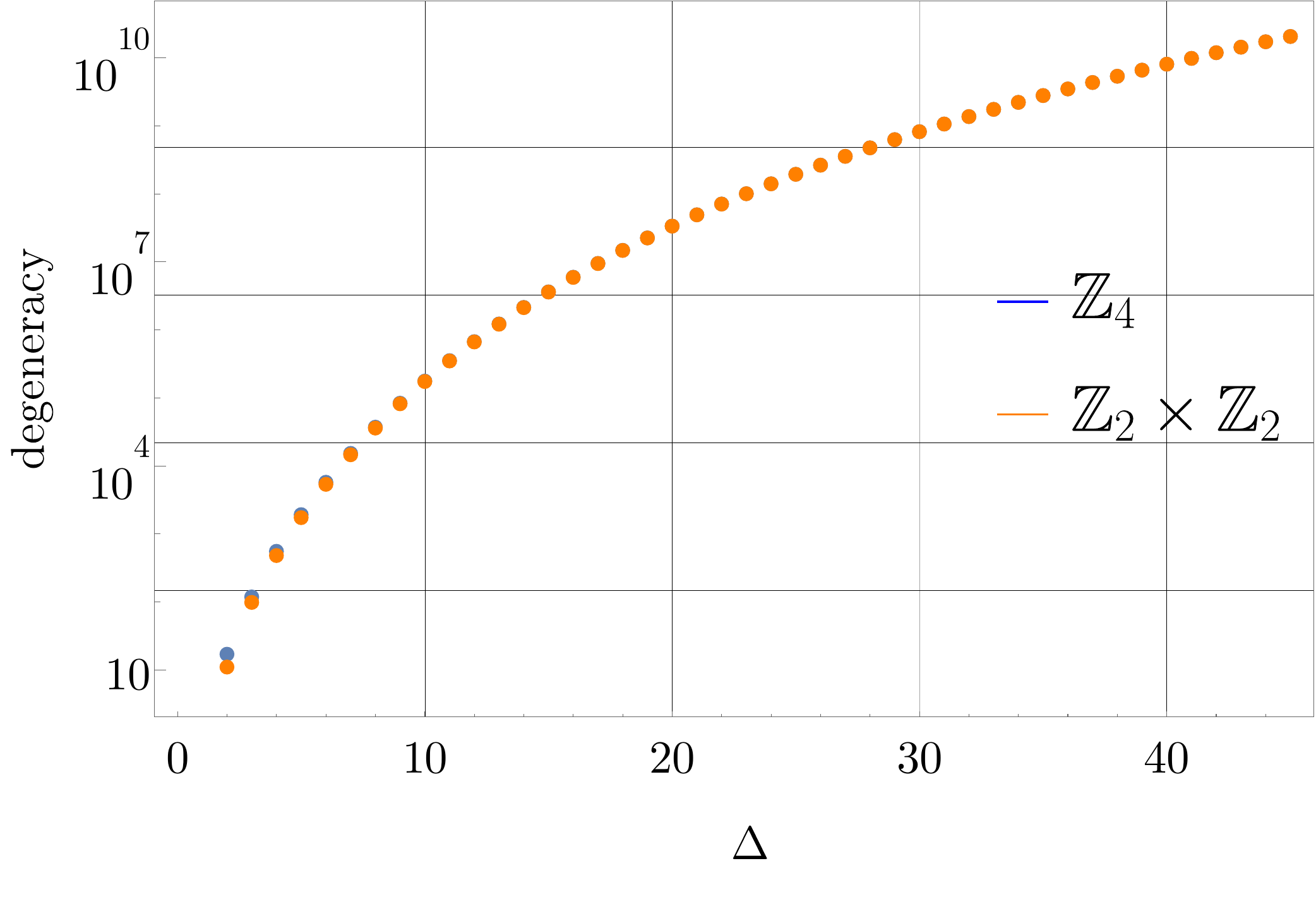}
        \caption{$\mathbb{Z}_4$ and $\Zb_2 \times \Zb_2$ orbifold theories}
        \label{Fig:Orb_deg}
    \end{subfigure}
    \hfill
    \begin{subfigure}{0.48\linewidth}
        \centering
        \includegraphics[width=\linewidth]{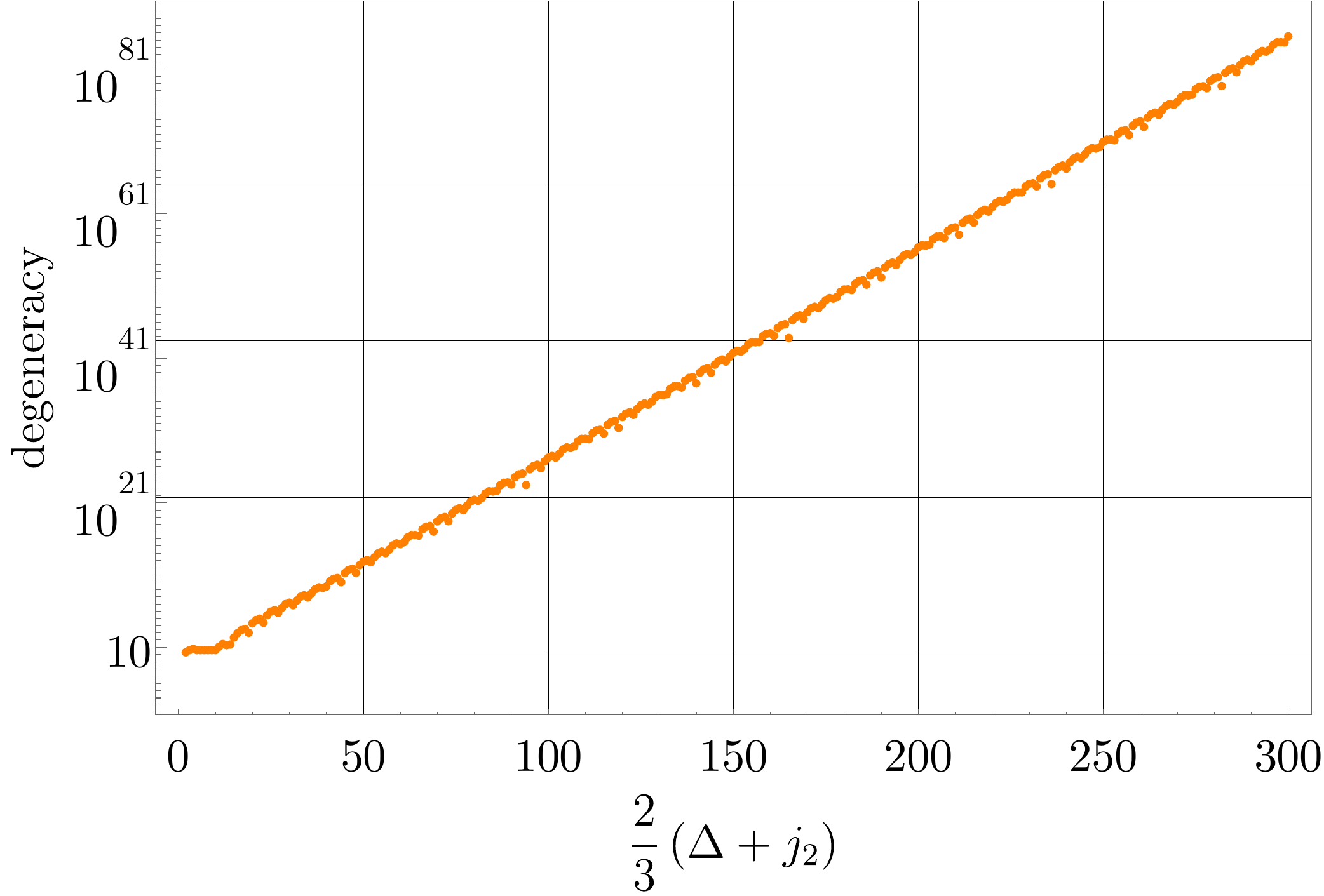}
        \caption{Remainder theory after decoupling}
        \label{Fig:Decoupled_Index}
    \end{subfigure}

    \caption{The two panels compare the growth of the protected BPS spectrum before and after the decoupling limit, represented using different measures. (a) displays the ungraded orbifold degeneracy obtained from the character decomposition, while (b) displays BPS state degeneracies of the interacting remainder theory as counted by the index. The exponentially growing index coefficients provide an exponential lower bound on the full number of protected BPS states. Interestingly, the exponential growth rate of the index coefficients as a function of $\Delta+j_2$ coincides with that observed in \textbf{Figure~7} of~\cite{Mantegazza:2026spd} for $\Nm=2$ SCQCD. This observation is reminiscent of the universality of Hagedorn temperatures encountered in overall weak-coupling limits of four-dimensional SCFTs~\cite{Calderon-Infante:2024oed,Calderon-Infante:2026rkj,Baume:2026svx,Calderon-Infante:2026zmd}.
    \label{Fig:Degeneracy_Comparison}}
\end{figure}

We know from the decomposition of states performed in \textbf{Part I} \cite{Mantegazza:2026rni} that the number of BPS operators is much larger than the number counted by the index. For example, protected operators of the form $\Tr(\Wm^a (\Xm \Ym)^{2b})$ are not counted by the index. This is because the index records an alternating sum over short multiplets, and multiplets that can in principle recombine into long representations contribute with cancelling signs. The invariance of the index along the conformal manifold means precisely that only this net degeneracy is protected, while the number of individual short multiplets can jump at special loci.\footnote{This strong cancellation is expected for orbifold theories, since the Cardy asymptotics of the four-dimensional superconformal index with real fugacities are controlled by the central charge difference $c-a$, rather than by the total central charge \cite{DiPietro:2014bca}. Consequently, for large-$N$ orbifold quivers with $\tfrac{a}{c} \rightarrow1$, the index growth is parametrically suppressed, reflecting strong cancellations in the graded BPS trace. For complex fugacities the growth is instead governed by $3c - 2a$ \cite{Kim:2019yrz}.} A small index therefore does not imply a small protected spectrum.
To study the ungraded growth as a function of $\Delta$, we instead use the character decomposition obtained after the orbifold projection in \textbf{Part I} \cite{Mantegazza:2026rni}. We observe a sub-exponential growth of states as depicted in Figure \ref{Fig:Orb_deg} for both $\mathbb{Z}_4$ and $\mathbb{Z}_2\times\mathbb{Z}_2$ theories at the orbifold point.

We now contrast this sub-exponentially growing BPS spectrum in the interpolating theory with the decoupling limit. Here we can compute the flavour-singlet index of the interacting remainder theory after separating the decoupled free sector. This flavour-singlet restriction causes the index to display behaviour quite different from \eqref{Eq:IndezZ4_Z2Z2}.

After the decoupling, we first project the multi-trace index of the interacting remainder onto singlets of the enhanced $\mathrm{SU}(2N)_{13}\times\mathrm{SU}(2N)_{31}$ flavour symmetry and subsequently take its plethystic logarithm. While in the orbifold theories the resulting single-trace index could be entirely resummed into a rational function of the fugacities, here only part of the index admits such a resummation, leaving an additional logarithmic contribution. Using the Abelian symmetries introduced in Table~\ref{Tab:Dec_Abe_fin}, with the associated fugacities $q,b,c$, we find
\begin{equation}
    \begin{split}
        & \Im^{\text{dec}}(t,x,q,b,c)= \\
         &\frac{ \frac{ t^{\frac{4}{3}}}{(qbc)^2} }{1-\frac{ t^{\frac{4}{3}}}{(qbc)^2}} -\sum_{n=1}^{\infty} \frac{\varphi(n)}{n}  \log \biggl[ \frac{(qbc)^{2n}  t^{\frac{14 n}{3}}\left( -\left( \frac{1}{x^{2n}} +x^{2 n}+2 \right)+ 2 t^n \left( \frac{1}{x^n} + x^n\right)-t^{2n} \right )}{(1-t^nx^n)^2 (1-t^n/x^n)^2}+  \\
        & +\frac{ t^{2 n} \left(\frac{1}{x^{2n}}+x^{2 n} + 6\right)- 4t^{3 n} \left( \frac{1}{x^n}+ x^n\right)+4 t^{4 n}-2t^n \left( \frac{1}{x^n}+ x^n\right)+1}{(1-t^nx^n)^2 (1-t^n/x^n)^2} \biggr ] \,,
    \end{split}
    \label{Eq:IndexZ4Dec}
\end{equation}
where $\varphi(n)$ is the Euler totient function appearing in the plethystic logarithm \cite{Benvenuti:2006qr, Feng:2007ur, Gadde:2011uv}. We observe that the index depends only on the combination $(qbc)^2$ of the flavour fugacities. This is due to the fact that every flavour-singlet single-trace operator is a closed loop involving equal numbers of fields from the two sets $\{Z_{13},\mathfrak{X}_1 \mathfrak{X}_2\}$ and $\{Z_{31},\mathfrak{X}_3 \mathfrak{X}_4\}$, which results in total $\text{U}(1)$ charges proportional to $(2,2,2)$. The first term in \eqref{Eq:IndexZ4Dec} clearly descends from the orbifold theory and has a simple interpretation at the level of operators: at the orbifold point the operators of the form $\Tr_i(\Wm^a \Zm^{2c})$ contribute in pairs of two involving the two different diagonals of the quiver. After decoupling only one of the diagonals remains, so the contribution to the index is exactly halved. The second term is the additional contribution to the plethystic logarithm generated by the flavour-singlet projection. Its coefficients exhibit exponential growth and we plot the corresponding degeneracy as a function of $\tfrac{2}{3}(\Delta+j_2)$ in Figure~\ref{Fig:Decoupled_Index}. Since the index generically undercounts the BPS spectrum, this indicates exponential growth of the full BPS spectrum as well.

\paragraph{Comparison with the $\Nm=2$ case} 
The appearance of an exponentially growing tower of BPS states in the decoupling limit has also been observed in the $\mathcal{N}=2$ case analysed in \cite{Mantegazza:2026spd}. However, there is a subtle difference in the underlying multiplet recombination, which is peculiar to the $\mathcal{N}=1$ superconformal algebra. 
In $\Nm=2$ theories the higher-spin currents of the decoupled free theory sit in a multiplet of the type $\hat{\Cm}_{0(j_1,j_2)}$. As reviewed in \eqref{Eq:Recombination_Rules3} the $\Nm =2$ superconformal algebra allows for them to recombine with other $\hat{\Cm}$-type multiplets involving interacting remainder theory fields
\begin{equation}
    \Nm=2 : \quad \mathcal{A}^{ j_1 + j_2 +2}_{0,j_2-j_1(j_1,j_2)} \simeq \hat{\mathcal{C}}_{0(j_1,j_2)} \oplus \hat{\mathcal{C}}_{\frac{1}{2}(j_1-\frac{1}{2},j_2)} \oplus \hat{\mathcal{C}}_{\frac{1}{2}(j_1,j_2-\frac{1}{2})} \oplus \hat{\mathcal{C}}_{1(j_1-\frac{1}{2},j_2-\frac{1}{2})}\,.
\end{equation}
This relation was used explicitly in \cite{Mantegazza:2026spd} to show that a polynomial fraction of extra interacting BPS states arising in the infinite-distance limits of $\Nm=2$ conformal manifolds was linked to the higher-spin current becoming protected in the limit. To formalise this analysis, we distinguish operators built entirely from free-sector fields, entirely from interacting-sector fields, and from a mixture of both, sorting them into classes I, II and III, respectively. The key point was that the action of two one-loop-corrected supercharges $\mathcal{Q}$ of the interpolating theory transmutes fields of the decoupling vector multiplet into fields of the remainder theory. Schematically, their action takes the form 
\begin{equation}
\Nm=2 : \quad \check{\bar{\lambda}}\check{\lambda}\quad\underset{\mathcal{Q}}{\longrightarrow} \quad \check{\bar{\lambda}}\check{\bar{\lambda}}\check{\lambda} + \check{\bar{\lambda}}\bar{Q}Q+\dots \quad\underset{\mathcal{Q}}{\longrightarrow} \quad \check{\bar{\lambda}}\check{\bar{\lambda}}\check{\bar{\lambda}}\check{\lambda} + \check{\bar{\lambda}}\check{\bar{\lambda}}\bar{Q}Q+\bar{Q}Q\bar{Q}Q+\dots\,,
\label{Eq:SupQ_N2}
\end{equation}
where $\lambda$'s are the gauginos of the $\Nm=2$ vector multiplet, $Q$ the hypermultiplet scalars and we denoted the fields living in the decoupled sector with a check. The first action connects the decoupled fields (class I) with mixed operators forming multi-trace states in the decoupling limit (class III), while the second action produces additional operators living purely in the interacting theory (class II). Putting everything together the recombination rule written before connects all three classes of operators. We can schematically write this as
\begin{equation}
\label{eq:N2recomb1}
    \Am \simeq \hat{\Cm}^I \oplus \hat{\Cm}^{III}\oplus \hat{\Cm}^{III} \oplus \hat{\Cm}^{II} \, .
\end{equation}
In \cite{Mantegazza:2026spd} it was explicitly checked with the Schur limit of the index, which counts only the $\hat{\Cm}$ contribution to the extra states, that an exponential tower of extra BPS states already appeared due to the above recombination \eqref{eq:N2recomb1}, but with the first short multiplets of class I substituted with a class III one.
The second allowed recombination rule is of the kind \eqref{Eq:Recombination_Rules1}, 
\begin{equation}
\mathcal{A}^{2R + r +2j_1 +2}_{R,r(j_1,j_2)} \simeq \mathcal{C}_{R,r(j_1,j_2)} \oplus \mathcal{C}_{R+\frac{1}{2},r+\frac{1}{2}(j_1-\frac{1}{2},j_2)}\,,
\end{equation}
and its conjugate. The one-loop-corrected supercharge can in this case connect mixed operators of class III to interacting operators of class II (and vice versa), schematically resulting in
\begin{equation}
\label{eq:N2recomb2}
    \Am \simeq \Cm^{III} \oplus \Cm^{II} \, .
\end{equation}

In the $\Nm=1$ case the situation is very different and no class II extra state accompanies the decoupled higher-spin currents. Similarly to the previous case, the $\Nm=1$ higher-spin currents sit in the multiplets $\hat{\Cm}_{(j,j)}$, which can recombine only through the rule \eqref{Eq:RecN13}
\begin{equation}
   \Nm=1: \quad  \Am^{2 + 2j}_{0, (j,j)} \simeq \hat{\Cm}_{(j,j)} \oplus  \Cm_{-1, (j-\frac{1}{2},j)} \oplus \bar{\Cm}_{1, (j, j-\frac{1}{2})} \, .
\end{equation}
This recombination only involves the action of a single supercharge. It follows that no length-two operator composed of decoupled fields can be transformed into an interacting operator, since the schematic action of the supercharges would stop at the first step of \eqref{Eq:SupQ_N2}
\begin{equation}
    \Nm=1 : \quad \check{\bar{\lambda}}\check{\lambda}\quad\underset{\mathcal{Q}}{\longrightarrow} \quad \check{\bar{\lambda}}\check{\bar{\lambda}}\check{\lambda} + \check{\bar{\lambda}}\bar{\phi} \phi +\dots \, .
\end{equation}
Therefore, the decoupled higher-spin current can be linked only to mixed operators of class III, becoming multi-trace operators in the decoupling limit, which do not contribute to the extra states of the interacting theory. Schematically
\begin{equation}
  \Am \simeq \hat{\Cm}^I \oplus  \Cm^{III} \oplus \bar{\Cm}^{III} \, . 
\end{equation}
This implies that the higher-spin currents are not related to the appearance of extra states for $\Nm=1$ theories. Consequently, the rules responsible for the appearance of extra states are \eqref{Eq:RecN11} (plus its conjugate) and \eqref{Eq:RecN13}
\begin{equation}
\begin{split}
    &\Am^{2 + 2j_1-\frac{3}{2}r}_{r <\frac{2}{3}(j_1-j_2), (j_1,j_2)} \simeq \Cm_{r (j_1,j_2)} \oplus \Cm_{r-1 (j_1-\frac{1}{2}, j_2)} \, ,\\
    & \Am^{2 + j_1+j_2}_{\frac{2}{3}(j_1-j_2), (j_1,j_2)} \simeq \hat{\Cm}_{(j_1,j_2)} \oplus  \Cm_{\frac{2}{3}(j_1-j_2)-1, (j_1-\frac{1}{2},j_2)} \oplus \bar{\Cm}_{\frac{2}{3}(j_1-j_2)+1, (j_1, j_2-\frac{1}{2})}\, .
\end{split}
\end{equation}
This is closely analogous to the second $\Nm=2$ decoupling phenomenon \eqref{eq:N2recomb2} where recombinations are connecting mixed states of class III to interacting states of class II. 

We can then summarise the comparison as follows. In both $\Nm=2$ and $\Nm=1$, the extra BPS states are exponentially degenerate. In $\mathcal{N}=2$ a polynomial fraction arises from the splitting of long multiplets associated with higher-spin currents becoming protected in the limit, while the exponentially large fraction is due to additional decompositions occurring alongside, involving only class II and III operators. In $\Nm=1$, by contrast, the higher-spin currents do not produce any extra states in the first place, so that the entire exponentially degenerate set of extra BPS operators originates from the splitting of long multiplets containing mixed class III operators.

\paragraph{The protection mechanism} 

The difference in multiplet recombination just observed raises an important question: While it is clear that class I operators become protected in the decoupling limit where they consist of free fields, the protection mechanism for class III operators is more subtle. However, since the multiplet decomposition we observe in $\mathcal{N}=1$ does not involve class I operators, we have to rely on class III to provide a protection mechanism, which then explains the accompanying extra towers of protected class II operators emerging in the decoupling limit. 

In order to understand this, it is instructive to first return to the $\mathcal N=2$ $\mathbb{Z}_2$ example of \cite{Mantegazza:2026spd}, where two gauge nodes are governed by gauge couplings $g$ and $\check{g}$, respectively. At $\check g=0$ and working at overall weak coupling so that a free-field realisation is available, a generic type III operator can be read as a closed word made of alternating pieces,
\begin{equation}\label{eq:segments}
  \mathcal O_{III}=\mathrm{Tr}\big[F_1\,M_1\,F_2\,M_2\cdots F_k\,M_k\big]\,.
\end{equation}
Here each $F_i$ is a string of letters of the free vector multiplet, and each $M_i$ is a segment of SCQCD fields like $\bar Q(\cdots)Q$ whose two flavour indices are left open, i.e.\ an SCQCD operator in the adjoint of the flavour group $\text{SU}(N) \subset \text{SU}(2 N)$. Neither the $F_i$ nor the $M_i$ are flavour invariant on their own, only the closed word is. The class III operators that can enter recombination with class II operators as we perturb away from the decoupling point should feature only a small number of decoupled fields such as in
\begin{equation}
    \Om_{\rm III}' = \Tr \left [ F M \right ] \,, \quad \Om_{III}'' = \Tr \left[F_1 M_1 F_2 M_2 \right ]
    \label{Eq:O_III}
\end{equation}
where $F$ is a string of one or two letters and $F_i$ are one-letter strings respectively. This is due to the way the supercharges act on these operators. In order to connect these operators with an interacting class II operator, we can act once \eqref{eq:N2recomb2} or twice \eqref{eq:N2recomb1} with the supercharges. So, in total, we can transform a maximum of two decoupled fields into interacting ones.

At $\check g=0$ the free letters have no interaction vertices. In a planar diagram their propagators therefore cannot be crossed, and act as domain walls. The segments interact neither with the free letters nor with each other, so the anomalous dimension is a sum of independent contributions,\footnote{For a single segment $k=1$ this is exact, since the operator is then a product of operators of two decoupled theories. For several segments $k>1$ it holds at large $N$.}
\begin{equation}\label{eq:gamma-additive}
  \gamma(\mathcal O_{\rm mixed})=\sum_{i=1}^k\gamma_{\rm SCQCD}(M_i)\,.
\end{equation}
For our class III operators \eqref{Eq:O_III}, this reads
\begin{equation}\label{eq:gamma-O_III}
  \gamma(\mathcal O_{\rm III}')=\gamma_{\rm SCQCD}(M)\,, \quad \gamma(\mathcal O_{\rm III}'')=\gamma_{\rm SCQCD}(M_1) + \gamma_{\rm SCQCD} (M_2)\,.
\end{equation}
In the one-loop spin chain this is the statement that at $\check g=0$ the quark excitations stop propagating~\cite{Gadde:2010zi}, so that the closed chain decomposes into open chains bounded by quarks. Equation (\ref{eq:gamma-O_III}) means that if the segment $M$ is a BPS operator with respect to some supercharge, then the whole $\Om_{\rm III}'$ operator is protected for any value of the SCQCD coupling $g$, and analogously for the $M_1,M_2$ case. The free segments $F_i$ are arbitrary open words which do not contribute an anomalous dimension and furthermore suppress any interactions between their neighbouring $M$ segments. 

Class II operators contain no free letters, so this argument does not apply to them directly. Their protection follows instead from their link to class III operators. For $\check g\neq0$ the free letters interact, such that class III operators acquire an anomalous dimension and recombine with class II operators into long multiplets. Their dimensions are locked together by supersymmetry. When the class III member reaches its protected value at $\check g=0$, the class II member therefore becomes protected as well. 

The final piece in this argument is to demonstrate the abundance of protected open segments $M$ satisfying $\gamma_{\rm SCQCD}(M)=0$. At one loop this
can be checked explicitly with the dilatation operator constructed in \cite{Mantegazza:2026rni}.
More concretely, to see how an exponentially large number of protected class III operators can arise, it suffices to consider the first operator in \eqref{Eq:O_III} and fix $F=\check\lambda_{1+}$. We work at $\check g=0$ in the Schur sector built from the letters $\{Q_1,\ \bar Q_1,\ \lambda_{1+},\ \bar\lambda_{1\dot+},\ D_{+\dot+}\}$ where the Schur index counts BPS states in terms of the weight $h=\Delta-R$ with fugacity $q$. The single insertion of $F$ fixes a starting point on the trace, so that what remains to be counted is an ordered open word $M$ in SCQCD.

We restrict ourselves to open segments in the adjoint of $\mathrm{SU}(N) \subset \mathrm{SU}(2N)$ which can contract with $F$. Following the large-$N$ counting of \cite{Gadde:2009dj,Mantegazza:2026spd}, we split $M$ at each internal flavour contraction into blocks of the form $\bar Q_1 V_1\cdots V_r Q_1$, where $r\geq 0$ and the $V_i$ are Schur letters of the interacting vector multiplet. Allowing for $D_{+\dot +}$ derivatives on each letter, the two orientations of a hypermultiplet each contribute a term $f_H(q)=\sqrt q/(1-q)$ to the Schur index, while the two gauginos together contribute $f_V(q)=-2q/(1-q)$. The signed contribution of a single block is therefore
\begin{equation}
    B(q)=f_H(q)^2\sum_{r=0}^{\infty}f_V(q)^r
    =\frac{q}{1-q^2}\,.
\end{equation}
The crucial observation is that even with a single free letter the number of these blocks is unrestricted. Contracting neighbouring flavour indices while keeping the two outermost indices open, we obtain the index of a single connected segment,
\begin{equation}\label{eq:SCQCD-open-Schur}
    \mathcal I_{\rm open}(q)=\sum_{s=1}^{\infty}B(q)^s
    =\frac{q}{1-q-q^2}
    =q+q^2+2q^3+3q^4+5q^5+\cdots\,.
\end{equation}
The coefficient of $q^h$ in \eqref{eq:SCQCD-open-Schur} is the $h$-th Fibonacci number and hence grows exponentially as $\big((1+\sqrt 5)/2\big)^h/\sqrt 5$. Since the index already accounts for cancellations between bosons and fermions, this gives a lower bound on the number of protected segments at fixed Schur weight. Multiplying by $1-q$ to remove the $D_{+\dot +}$ descendants leaves the exponential growth unchanged. Moreover, Schur states obey $h\leq\Delta\leq 2h$~\cite{Beem:2013sza}, so we also obtain an exponential lower bound on the cumulative number of states below a given conformal dimension. 

The same result can be obtained through a P\'olya counting of the class III operators of the form $\mathcal O_{\rm III}'$ in \eqref{Eq:O_III}. To this end, we introduce an auxiliary fugacity $z$ keeping track of the number of insertions of a fixed letter $F$ of the decoupled vector multiplet. The generating function counting cyclic words made of $L$ constituents, each of which is either an SCQCD block or a free letter, is given by
\begin{equation}
    \mathcal I_L(q,z)=\frac{1}{L}\sum_{d|L}\varphi(d)\left[B(q^d)+z^d\right]^{L/d}\,,
\end{equation}
where $\varphi(d)$ is Euler's totient function and $d|L$ means that $d$ is a positive divisor of $L$. Since we are interested in operators containing precisely one free letter, we can simply extract the coefficient linear in $z$, to which only the term $d=1$ contributes. We thus obtain
\begin{equation}
    [z]\mathcal I_L(q,z)=\frac{1}{L}\binom{L}{1}B(q)^{L-1}=B(q)^{L-1}\,.
\end{equation}
This has a simple combinatorial interpretation. The single insertion of $F$ provides a distinguished starting point along the trace, so that the $L$ possible positions of the free letter precisely compensate the factor $1/L$ arising from the cyclic identification. Summing over all possible lengths, starting from $L=2$ since $\Tr F=0$, we again arrive at
\begin{equation}
    \mathcal I_{\rm open}(q)=\sum_{L=2}^{\infty}B(q)^{L-1}=\frac{B(q)}{1-B(q)}=\frac{q}{1-q-q^2}\,.
\end{equation}
It is worth stressing that, although we have organised the counting in terms of free-field words, the use of the Schur single-letter indices ensures that the contributions of operators recombining into long multiplets as we turn on the SCQCD coupling $g$ cancel among themselves. The exponential growth observed above therefore provides a lower bound on the degeneracy of protected linear combinations of open words. Restoring the contribution of the undifferentiated gaugino $F=\check\lambda_{1+}$, we thus obtain for the corresponding class III operators
\begin{equation}
    \mathcal I_{\rm III}'(q)=-q\,\mathcal I_{\rm open}(q)=-\frac{q^2}{1-q-q^2}\,,
\end{equation}
which exhibits the same exponential growth. While this establishes the exponential abundance of protected class III operators, determining how many of them participate in recombinations with class II operators requires a separate analysis.

Having established the exponential abundance of protected open segments through the P\'olya counting, we may now ask what these protected Schur operators look like microscopically. To answer this question we can draw an analogy to the chiral-algebra map in \cite{Beem:2013sza}: the $\text{SU}(2N)$ flavour Ward identity becomes an affine current algebra, generated by the moment map
\begin{equation}
    \mu_i{}^j=\big(\bar Q_i^{(I}Q^{J)j}\big)\,,
\end{equation}
whose Schur component $\mu^{11}$ maps to the current $J$. Flavour-contracted products of moment maps and their derivatives that are not null in this current algebra then generate protected flavour-adjoint segments. Examples are the nested commutators
\begin{equation}
    [\mu,D\mu]\,,\quad [\mu,[\mu,D\mu]]\,,\quad [\mu,[\mu,[\mu,D\mu]]]\,,\quad
    [D\mu,[\mu,D\mu]]\,,\ \dots\,.
\end{equation}
These expressions are schematic, since the actual BPS operators may receive corrections, most notably from the mixing of the $Q\bar Q$ junctions with vector-multiplet letters, as can be seen explicitly at one loop in \cite{Liendo:2011xb}. Treating $\mu$ and $D\mu$ as formal generators of a free Lie algebra of Schur weights one and two, respectively, already leads to an exponential proliferation of nested commutators, with the same exponential growth rate as the one obtained in \eqref{eq:SCQCD-open-Schur}. While establishing their independence in the physical chiral algebra would require a careful analysis of null relations~\cite{Beem:2013sza}, this provides a suggestive microscopic interpretation of the exponential degeneracy observed in the Schur index~\cite{Mantegazza:2026spd}.

A similar mechanism can be envisaged for the $\mathcal N=1$ theories, where the $F_i$ are built from the fields of the even nodes 2 and 4, while the segments $M_i$ run through the odd nodes 1 and 3 and end on bifundamentals attached to the even nodes. 
The recombination rules \cref{Eq:RecN11,Eq:RecN12,Eq:RecN13} can then relate protected class III words to class II operators such as \eqref{eq:extra} we will construct below. We will comment on the corresponding string interpretation in Section~\ref{Sec:non_critical}, with the resulting dictionary summarised in Table~\ref{Tab:string_Extra_dictionary}.

\paragraph{Extra BPS states}
We would now like to present the first extra BPS states appearing in the two-node decoupling limit. Writing the index \eqref{Eq:IndexZ4Dec} schematically as
\begin{equation}
 \Im^{\text{dec}}
 =
 \Im^{\text{PE}}+\Im^{\text{not-PE}},
\end{equation}
where $\Im^{\text{not-PE}}$ denotes the additional contribution to the plethystic logarithm after the flavour-singlet projection, we decompose $\Im^{\text{not-PE}}$ into individual multiplet contributions using
the sieve algorithm \cite{Mantegazza:2026spd, Gadde:2009dj}. Since the index does not uniquely identify individual superconformal multiplets, we can only organise these contributions into equivalence classes of short multiplets with identical index contributions defined in \eqref{Eq:N1_Equivalence_Classes}, and then use the one-loop dilatation operator constructed in \cite{Mantegazza:2026rni} to identify candidate representatives. The first few terms are given by
\begin{equation}
    \Im^{\text{not-PE}} = 2 \,[0,0]_+ \oplus (q bc)^2 \,[\frac{8}{3},0]_- \oplus (qbc)^2 \,[\frac{8}{3},1]_-   \oplus 2 \,[3,\frac{1}{2}]_+ \oplus (qbc)^2\, [\frac{11}{3},\frac{3}{2}]_+ \oplus 2 \,[4,0]_+ \oplus \dots\,,
\end{equation}
The first equivalence class, $[0,0]$, contains the multiplets $\hat{\Cm}_{(0,0)}$ and $\bar{\Bm}_{2(0,0)}$, which contribute to the index with opposite signs. In our conventions, the $[0,0]_+$ contribution comes from the $\hat{\Cm}_{(0,0)}$ multiplet, which contains the flavour currents. The net degeneracy $2$ encodes the difference between flavour currents and marginal operators, as we can reproduce explicitly: In the flavour-singlet sector the only flavour currents contributing are the three Abelian ones associated to $\text{U}(1)_{q,b,c}$ and the only flavour-singlet marginal operator we can insert is $\mathcal{O}_{\rm dec}$ \eqref{Eq:App_dec-exactly-marginal} which varies the remaining gauge coupling $g:=g_1=g_3$. We thus find the correct net degeneracy $3-1=2$.

The second equivalence class has three members
\begin{equation}
    \bar{\Cm}_{\frac{11}{3}(0,-\frac{1}{2})} \simeq \bar{\Bm}_{\frac{14}{3}(0,0)} , \quad  \bar{\Cm}_{-\frac{1}{3}(0,\frac{3}{2})} , \quad \bar{\Cm}_{\frac{5}{3}(0,\frac{1}{2})},
\end{equation}
which can contribute positively to the index (see equation \eqref{Eq:I_class}). They can participate in the following recombinations 
\begin{equation}
    \begin{split}
    & \Am^{6}_{\frac{8}{3}, (0,0)} \simeq \bar{\Cm}_{\frac{8}{3} (0,0)} \oplus  \bar{\Bm}_{\frac{14}{3}(0,0)}, \\
    & \Am^{\frac{11}{2}}_{\frac{5}{3}, (0,\frac{1}{2})} \simeq \bar{\Cm}_{\frac{5}{3} (0,\frac{1}{2})} \oplus  \bar{\Cm}_{\frac{8}{3} (0,0)}, \quad  \Am^{5}_{\frac{2}{3}, (0,1)} \simeq \bar{\Cm}_{\frac{2}{3} (0,1)} \oplus  \bar{\Cm}_{\frac{5}{3} (0,\frac{1}{2})},\\
    & \Am^{9/2}_{-\frac{1}{3}, (0,\frac{3}{2})} \simeq \bar{\Cm}_{-\frac{1}{3} (0,\frac{3}{2})} \oplus \bar{\Cm}_{\frac{2}{3} (0,1)}, \quad  \Am^{4}_{-\frac{4}{3}, (0,2)} \simeq \hat{\Cm}_{(0,2)} \oplus \bar{\Cm}_{-\frac{1}{3}(0,\frac{3}{2})} \oplus \Bm_{-\frac{10}{3}(0,2)}.
    \end{split}
\end{equation}

Following \cite{Mantegazza:2026spd}, we construct candidate highest-weight operators for the short multiplets allowed by each equivalence class. The procedure is:
\begin{enumerate}
    \item List all states with the quantum numbers of the proposed
    highest weight.
    \item Act with the complete one-loop dilatation operator \cite{Mantegazza:2026rni} to construct
    the mixing matrix.
    \item Diagonalise the matrix (numerically) and identify zero
    eigenvectors at the decoupling point that are compatible with the
    extra contribution predicted by the index.
    \item Confirm the highest-weight property, i.e. annihilation by all superconformal charges $\Sm,\tilde{\Sm}$.
\end{enumerate}
We stress that a zero eigenvalue at this order identifies a candidate protected operator. By itself, the one-loop computation is not a non-perturbative proof of exact protection. However, the all-loop protection is assured by the multiplet being captured by the index so, as long as a unique candidate can be identified at one-loop, it has to be all-loop protected. Applying this algorithm to the first non-trivial equivalence class yields a unique highest-weight operator with vanishing one-loop anomalous dimension:
\begin{equation}\label{eq:extra}
\begin{split}
&\mathcal{O}_{\text{hw}}(\bar{\Cm}_{\frac{5}{3}(0,\frac{1}{2})})=\\
&+15\,\Tr_1(\bar Z\mathfrak{X}D_{[+\dot+}(\mathfrak{X})\lambda_{-]})
-13\,\Tr_1(\bar ZD_{[+\dot+}(\mathfrak{X})\mathfrak{X}\lambda_{-]})
-2\,\Tr_1(\mathfrak{X}\mathfrak{X}D_{[+\dot+}(\bar Z)\lambda_{-]})\\
&-13\,\Tr_1(\mathfrak{X}D_{[+\dot+}(\mathfrak{X})\bar Z\lambda_{-]})
-15\,\Tr_1(\mathfrak{X}D_{[+\dot+}(\mathfrak{X})\lambda_{-]}\bar Z)
+2\,\Tr_1(D_{[+\dot+}(\bar Z)\lambda_{-]}\mathfrak{X}\mathfrak{X})\\
&+13\,\Tr_1(D_{[+\dot+}(\mathfrak{X})\mathfrak{X}\lambda_{-]}\bar Z)
-13\,\Tr_1(\bar Z\lambda_{[+}\mathfrak{X}D_{-]\dot+}(\mathfrak{X}))
+15\,\Tr_1(\bar Z\lambda_{[+}D_{-]\dot+}(\mathfrak{X})\mathfrak{X})\\
&-2\,\Tr_1(\mathfrak{X}\mathfrak{X}\lambda_{[+}D_{-]\dot+}(\bar Z))
-2\,\Tr_1(D_{[+\dot+}(\bar Z)\mathfrak{X}\mathfrak{X}\lambda_{-]})
+15\,\Tr_1(D_{[+\dot+}(\mathfrak{X})\mathfrak{X}\bar Z\lambda_{-]})\\
&-14\,\Tr_1(\mathfrak{X}D_{[+\dot+}(\mathfrak{X})\psi_{-]}^{\mathfrak{X}}\mathfrak{X})
+14\,\Tr_1(\mathfrak{X}D_{[+\dot+}(\mathfrak{X})\mathfrak{X}\psi_{-]}^{\mathfrak{X}})
+14\,\Tr_1(D_{[+\dot+}(\mathfrak{X})\mathfrak{X}\psi_{-]}^{\mathfrak{X}}\mathfrak{X})\\
&-14\,\Tr_1(D_{[+\dot+}(\mathfrak{X})\mathfrak{X}\mathfrak{X}\psi_{-]}^{\mathfrak{X}})
-14\,\Tr_1(\psi_{[+}^{\mathfrak{X}}\mathfrak{X}\mathfrak{X}D_{-]\dot+}(\mathfrak{X}))
+14\,\Tr_1(\psi_{[+}^{\mathfrak{X}}\mathfrak{X}D_{-]\dot+}(\mathfrak{X})\mathfrak{X})\\
&+14\,\Tr_1(\mathfrak{X}\psi_{[+}^{\mathfrak{X}}\mathfrak{X}D_{-]\dot+}(\mathfrak{X}))
-14\,\Tr_1(\mathfrak{X}\psi_{[+}^{\mathfrak{X}}D_{-]\dot+}(\mathfrak{X})\mathfrak{X})\\
&-16\,\Tr_1(\bar Z\lambda_{[+}\lambda_{-]}\bar\psi_{\dot+}^{\,Z})
+24\,\Tr_1(\bar Z\lambda_{[+}\bar\psi_{\dot+}^{\,Z}\lambda_{-]})
-16\,\Tr_1(\bar Z\bar\psi_{\dot+}^{\,Z}\lambda_{[+}\lambda_{-]})\\
&+16\,\Tr_1(\bar\psi_{\dot+}^{\,Z}\bar Z\lambda_{[+}\lambda_{-]})
+24\,\Tr_1(\bar\psi_{\dot+}^{\,Z}\lambda_{[+}\bar Z\lambda_{-]})
+16\,\Tr_1(\bar\psi_{\dot+}^{\,Z}\lambda_{[+}\lambda_{-]}\bar Z)\\
&+13\,\Tr_1(\bar\psi_{\dot+}^{\,Z}\psi_{[+}^{\mathfrak{X}}\mathfrak{X}\lambda_{-]})
-15\,\Tr_1(\bar\psi_{\dot+}^{\,Z}\mathfrak{X}\psi_{[+}^{\mathfrak{X}}\lambda_{-]})
-13\,\Tr_1(\psi_{[+}^{\mathfrak{X}}\mathfrak{X}\lambda_{-]}\bar\psi_{\dot+}^{\,Z})\\
&+15\,\Tr_1(\mathfrak{X}\psi_{[+}^{\mathfrak{X}}\lambda_{-]}\bar\psi_{\dot+}^{\,Z})
-13\,\Tr_1(\mathfrak{X}\psi_{[+}^{\mathfrak{X}}\bar\psi_{\dot+}^{\,Z}\lambda_{-]})
+15\,\Tr_1(\bar\psi_{\dot+}^{\,Z}\lambda_{[+}\psi_{-]}^{\mathfrak{X}}\mathfrak{X})\\
&-13\,\Tr_1(\bar\psi_{\dot+}^{\,Z}\lambda_{[+}\mathfrak{X}\psi_{-]}^{\mathfrak{X}})
+15\,\Tr_1(\psi_{[+}^{\mathfrak{X}}\mathfrak{X}\bar\psi_{\dot+}^{\,Z}\lambda_{-]}) \,,
\end{split}
\end{equation}
where anti-symmetrisation over the left-handed spinor indices is indicated by the square brackets. $\mathfrak{X}$ denotes the $\text{SU}(2N)$ composite matter fields introduced before, whose contractions before decoupling take the form
\begin{equation}
\begin{split}
  \Zb_4 :& \quad \mathfrak{X}_{12}\mathfrak{X}_{23}=X_{12}Y_{23}-Y_{12}X_{23}\,,  \qquad\mathfrak{X}_{34}\mathfrak{X}_{41}=X_{34}Y_{41}-Y_{34}X_{41}\,, \\
  \Zb_2 \times \Zb_2 :& \quad \mathfrak{X}_{12}\mathfrak{X}_{23}=X_{14}Y_{43}-Y_{12}X_{23}\,,  \qquad\mathfrak{X}_{34}\mathfrak{X}_{41}=X_{32}Y_{21}-Y_{34}X_{41}\,.
\end{split}
\end{equation}
In the long expression above we suppress the node labels on the fields. All traces start at node $1$ and close a circle in the quiver diagram of Figure \ref{Fig:Z4Decoupling}.

\paragraph{One-node decoupling}
In the $\mathbb{Z}_2\times\mathbb{Z}_2$ theory we may instead send a single coupling to zero, $g_1\to0$, keeping the other gauge couplings and all eight superpotential couplings non-zero. The interacting theory has gauge group
$\mathrm{SU}(N)_2\times\mathrm{SU}(N)_3\times\mathrm{SU}(N)_4$, and $\mathrm{SU}(N)_1$ becomes a flavour symmetry without further enhancement. Since any closed path
through node~$1$ contracts its flavour indices pairwise, the singlet projection removes no single-trace operator built from the interacting fields. The planar singlet index is
\begin{equation}
  \mathcal I^{\rm sing}(t, x, m_1,m_2)=\frac{ \frac{ t^{\frac{4}{3}}}{(m_1m_2)^2} }{1-\frac{ t^{\frac{4}{3}}}{(m_1m_2)^2}} + \frac{ m_1^2 t^{\frac{4}{3}}}{1-m_1^2t^{\frac{4}{3}}}+ \frac{ m_2^2 t^{\frac{4}{3}}}{1-m_2^2t^{\frac{4}{3}}} +\mathcal{I}^{\text{not-PE}} \,,
\end{equation}
where $\mathcal{I}^{\text{not-PE}}$ again denotes the part of the index that does not resum to a simple fraction. We can expand this index
\begin{equation}
    \mathcal I^{\rm sing}(t,1,1,1)=6t^{\frac43}-t^2+6t^{\frac73}+6t^{\frac83}+\dots \,,
\end{equation}
and again apply the sieve algorithm. All three scalar towers $\mathrm{Tr}[X^{2p}]$, $\mathrm{Tr}[Y^{2p}]$, $\mathrm{Tr}[Z^{2p}]$ and their complex conjugates survive, whereas only three of the six spinor towers
$\mathrm{Tr}[\mathcal W_{\alpha}\Phi^{2p}]$ do: at $g_1=0$ the chiral-ring relation $g_i\mathcal W_i\Phi_{i1}-g_1\Phi_{i1}\mathcal W_1\simeq0$ removes the towers on cycles through node~$1$. The $t^2$ coefficient 
$4-5=-1$ reflects the four inherited exactly marginal directions and five Abelian currents discussed in Appendix \ref{app:decouplings}.  Beyond the inherited towers the $\mathcal{I}^{\text{not-PE}}$ contribution grows exponentially, providing an exponential lower bound on the number of extra protected states.

\subsection{Symmetry enhancement and the polynomial tower}

The decoupling limit described above is reminiscent of the decoupling that occurs at the boundaries of the conformal manifolds of $\mathcal{N}=2$ orbifold theories \cite{Mantegazza:2026spd}. However, the conformal manifold of $\mathcal{N}=1$ theories is enlarged by additional superpotential deformations, which add further compact dimensions at overall weak coupling. Despite the lack of infinite-distance limits, moving in these dimensions can result in the appearance of additional towers of BPS states due to symmetry enhancement.

We demonstrate this phenomenon by means of the $\mathbb{Z}_4$ quiver gauge theory, which features an $\text{SU}(2)$ global symmetry-enhancement locus of the conformal manifold at $h=0$. The submanifold characterised by this symmetry enhancement includes the orbifold point and is spanned by pure gauge-coupling deformations. Away from this submanifold at generic values of the Leigh--Strassler deformation $ h \neq  0$  the superpotential
\begin{equation}\label{Eq: superpot}
    W=g_0\sum_{i=1}^4 \left(f^+_i\Tr_{i}(\Xm\Ym\Zm)-f^-_i\Tr_{i}(\Xm\Zm\Ym)\right)
\end{equation}
only preserves a $\text{U}(1)_H$ flavour symmetry \eqref{eq: U(1)H}. In the limit $ h \to  0$ this $\text{U}(1)_H$ symmetry is enhanced to a full diagonal $\text{SU}(2)_{\text{diag}}$, which rotates the doublets $(\Xm, \Ym)$ and is preserved by the superpotential
\begin{equation}
    \lim_{h\to 0}W=g_1\sum_{i\in\{1,3\}} \left(\Tr_{i}(\Xm\Ym\Zm)-\Tr_{i}(\Ym\Xm\Zm)\right)+g_2\sum_{i\in\{2,4\}} \left(\Tr_{i}(\Xm\Ym\Zm)-\Tr_{i}(\Ym\Xm\Zm)\right)\,.
\end{equation}
We note that the symmetry-enhancement locus is reached at finite Zamolodchikov distance: At $h=0$ the metric component transverse to the enhancement locus is
\begin{equation}
    g_{h h}\big|_{h=0}
    =
    \frac{2g_0^2}{\kappa^2(2-\kappa^2)}\,.
    \label{Eq:Non_abe_g}
\end{equation}
For $g_0\neq0$ and $0<\kappa^2<2$, this is finite and positive, while the mixed components with the gauge-coupling directions vanish. Hence, at fixed $(g_0,\kappa)$ the geodesic distance
\begin{equation}
    \Dm(h,0)
    =
    \frac{\sqrt{2}\,g_0}{\kappa\sqrt{2-\kappa^2}}\,|h|
    +\mathcal{O}(|h|^3)
\end{equation}
to the $\text{SU}(2)_{\rm diag}$ enhancement locus remains finite.
Finite distance does not mean that the locus is a smooth point of the conformal manifold. The Weyl element of $\text{SU}(2)_{\rm diag}$, acting as $\mathcal{X}\to\mathcal{Y}$,
$\mathcal{Y}\to-\mathcal{X}$ on all links, maps $\mathrm{Tr}_i(\mathcal{X}\mathcal{Y}\mathcal{Z})\to-\mathrm{Tr}_{i+1}(\mathcal{X}\mathcal{Z}\mathcal{Y})$ and therefore exchanges $f_i^+\leftrightarrow f_{i+1}^-$. By \eqref{Eq:Z4_Param} this is the reflection $h\to-h$ at fixed $(g_0,\kappa)$. Since it is an element of the complexified flavour group, $h$ and $-h$ describe the same point of the quotient \eqref{eq:review-conformal-quotient}, so the appropriate transverse coordinate is $h^2$ and the locus is locally $\mathbb{C}_{h}/\mathbb{Z}_2$: the metric \eqref{Eq:Non_abe_g}, regular in $h$, is conical in the invariant coordinate, exactly as for the Abelian locus that we will discuss in the next section.

The effect of this global symmetry enhancement is to increase the number of BPS operators, due to the associated current becoming protected. We list a few examples in Table \ref{Tab:Enhanced_Ops}. The index cannot detect this jump in the number of BPS states due to its invariance under exactly marginal deformations.\footnote{A restriction to the flavour singlet operators does not resolve this jump either, since the only flavour-singlet states counted by the index, the $\mathcal{W}^a Z^{2c}$ operators, are uncharged under the Cartan $\text{U}(1)_H$ as well.} We therefore have to rely on the one-loop dilatation operator \cite{Mantegazza:2026rni} to identify candidate BPS states and we will build our statements upon this perturbative computation. Since these additional BPS states are not directly counted by the index, higher-order corrections could in principle give them a non-vanishing anomalous dimension, but since they arise from a symmetry-enhancement effect and their construction is parallel to the construction of the chiral-ring dressings in \cite{Gadde:2009dj}, we do not expect higher-order corrections to spoil the BPS property. 

The enhancement of the flavour symmetry from $\text{U}(1)_H$ to $\text{SU}(2)_{\text{diag}}$ leads to the appearance of two further protected global currents, $\Jm_+$ and $\Jm_-$, in addition to the Cartan $\Jm_H$. These currents sit in protected $\hat{\mathcal{C}}_{(0,0)}$ multiplets, whose highest-weight operators are of the schematic form 
\begin{equation}\label{eq: flavour highest weight}
    \Mm_+\sim \sum_i\Tr_i (X\bar{Y})\,,\qquad \Mm_-\sim \sum_i\Tr_i (Y\bar{X})\,.
\end{equation} 
We explicitly turned off the marginal deformation breaking these symmetries, so only at the point $h=0$ do $\Mm_\pm$ sit in short multiplets. Turning the deformation on again would instantly break the enhanced symmetry and make the operators \eqref{eq: flavour highest weight} part of a long $\mathcal{A}^{\,2}_{0(0,0)}$ multiplet, recombining with marginally irrelevant deformations. 

At the symmetry-enhancement point we can construct new candidate BPS operators by dressing $\Mm_\pm$ with further fields.\footnote{The naive operators obtained as $\mathcal{J}^n$, with $n>1$, are not BPS. This can be understood by noticing that this kind of operator has an increasing scaling dimension at fixed quantum numbers, thus not satisfying any BPS bound.} In particular one can explicitly check with the one-loop dilatation operator that the following families of operators
\begin{equation}
    \Tr_i(\mathcal{M}_\pm X^{p_X} Y^{p_Y} Z^{p_Z})\, ,  
\end{equation}
mix with other orderings to give protected superconformal primaries of the multiplets $\bar{\mathcal{C}}_{\frac{2 m}{3}(0,0)}$, where $m=p_X+p_Y+p_Z$. The exponents are constrained by \cite{Mantegazza:2026rni}
\begin{equation}
    p_X+ p_Y +2 p_Z \in 4\mathbb{N}_0\,.
    \label{Eq:p_I}
\end{equation}
 These states are dressings of chiral-ring states $\sim X^{p_X} Y^{p_Y} Z^{p_Z}$ by a flavour current, which mixes holomorphic operators with anti-holomorphic ones, spoiling the chiral-ring structure and inducing admixture of further operators. We observe that these states form BPS towers whose degeneracy grows at most polynomially with the conformal dimension. Indeed, the families reported in Table~\ref{Tab:Enhanced_Ops} are parametrised by the three exponents $p_X,p_Y,p_Z$, where the permutations entering each dressing are understood to form a specific linear combination. At fixed conformal dimension $\Delta=L+2$, the number of possible dressings of each current is therefore bounded by the number of non-negative integer solutions to $p_X+p_Y+p_Z=L$ and \eqref{Eq:p_I}, which grows quadratically with $L$. 

This first example of a symmetry-enhancement locus featured an emergent non-Abelian flavour symmetry and an associated tower of BPS states of polynomial degeneracy. In a discussion of marginally deformed orbifold theories, the logic may seem slightly inverted since the initial orbifold theory already features the enhanced symmetry and one instead observes the breakdown of said $\text{SU}(2)$ symmetry when turning on a Leigh--Strassler deformation. However, symmetry enhancement can also occur at less expected loci of the conformal manifold and we will discuss a complementary example in the following section. 

\begin{table}
\begin{centering}
\begin{tabular}{c|c}
 Multiplet & Primary operator \\
\hline
$\hat{\Cm}_{(0,0)}$ & $\Mm_+=\Tr [X \bar Y] + \text{perms}$\\
$\hat{\Cm}_{(0,0)}$ & $\Mm_- =\Tr [Y \bar X]+ \text{perms}$\\
$\bar{\Cm}_{\frac{2(p_X+p_Y+p_Z)}{3}(0,0)}$ & $\Tr [\mathcal{M}_\pm X^{p_X} Y^{p_Y} Z^{p_Z}] +  \text{perms}$\\
\end{tabular}
\par\end{centering}
\caption{\label{Tab:Enhanced_Ops} Superconformal primaries of the additional BPS operators arising at the $\text{SU}(2)$ symmetry-enhancement locus. Away from $h=0$ they recombine into long multiplets. The exponents $p_I$ follow the restriction \eqref{Eq:p_I}.}
\end{table}

\subsection{Special loci at large superpotential deformation}
\label{Sec: large superdeformation}
As observed below \eqref{Eq:Z4_Param}, on the real slice of the $\mathbb{Z}_4$ theory the Leigh--Strassler parameter is bounded, $|h|\le\min(\kappa^2,2-\kappa^2)$, since the squared superpotential couplings $(f^\pm)^2\in\{\kappa^2\pm h, 2-\kappa^2\pm h\}$ are assumed to be non-negative. The points where this bound is saturated are, however, not boundaries of the conformal manifold; they only look like boundaries in the coordinate $h$. Consider for definiteness $\kappa<1$ and let $h$ approach
$\kappa^2$, where $f_1^-=f_3^-=\sqrt{\kappa^2-h}$ vanishes. A good coordinate near this point is the vanishing coupling itself,
\begin{equation}\label{Eq:u}
  u:= f_1^-=f_3^-\,,\qquad h=\kappa^2-u^2\,,
\end{equation}
in terms of which the remaining superpotential couplings
\begin{equation}
  f_1^+=f_3^+=\sqrt{2-u^2}\,,\qquad f_2^+=f_4^+=\sqrt{2\kappa^2-u^2}\,,\qquad
  f_2^-=f_4^-=\sqrt{2-2\kappa^2+u^2}
\end{equation}
are regular around $u=0$. In this patch $h=\kappa^2$ is the regular point $u=0$, and nothing prevents us from continuing to $u<0$. This does not produce new theories: $h=\kappa^2-u^2$ is even in $u$, and the sign of $u$ can be absorbed in the field redefinition
\begin{equation}
\begin{split}
  X_{12}\to iX_{12}\,,\quad &Y_{34}\to iY_{34}\,,\quad Z_{24}\to iZ_{24}\,,\\
  X_{41}\to -iX_{41}\,,\quad &Y_{23}\to -iY_{23}\,,\quad Z_{42}\to -iZ_{42}\,
\end{split}
  \label{Eq:sign-flip}
\end{equation}
so that $u$ and $-u$ describe the same SCFT. Continuing all the way to $u=-\kappa$ we thus return to the locus $h=0$, with a different but equivalent sign choice for $f_1^-$ and $f_3^-$. The same happens at every point where the bound $|h|\le\min(\kappa^2,2-\kappa^2)$ is saturated, i.e.\ for the opposite hierarchy $\kappa>1$ and at the symmetric point $\kappa=1$: the real slice continues onto another branch of the square roots, which describes the same theory.
In total, this discussion shows that the Leigh--Strassler deformation generates a compact one-dimensional subspace of the conformal manifold. We can thus represent the (real slice of the) conformal manifold as an $S^1/\mathbb{Z}_2$ fibration over the submanifold of gauge coupling deformations, which is depicted in Figure \ref{Fig: Banana}. The fibre is drawn as a circle, whose two arcs are related by $u\to-u$ and therefore describe the same theories; the physically distinct theories form a single arc, i.e.\ an interval running from the $\text{SU}(2)_{\rm diag}$ enhancement locus to the Abelian enhancement locus. We observed in \eqref{Eq:O_Dec_inherited} that this fibre degenerates to a point in the decoupling limit $\kappa\to0 $ and equivalently for $\kappa\to \sqrt{2}$.

As we will show momentarily, the locus $u=0$ exhibits an Abelian global symmetry enhancement. This enhancement locus lies at finite Zamolodchikov distance from a generic point on the conformal manifold. At fixed $(g_0,\kappa)$, the leading-order metric component along $u$, computed as in \eqref{Eq:Non_abe_g} but in coordinates \eqref{Eq:u}, is
\begin{equation}
  g_{uu}=2g_0^2\left[1+\frac{u^2}{2-u^2}+\frac{u^2}{2\kappa^2-u^2}
  +\frac{u^2}{2-2\kappa^2+u^2}\right]=2g_0^2+O(u^2)\,,
\end{equation}
so that $\mathcal{D}(u,0)=\sqrt2\,g_0|u|+O(|u|^3)$. The quotient geometry is nevertheless non-trivial. 

The two signs of $u$ are related by a flavour transformation and therefore describe the same point on the quotient. Again the transverse direction is locally $\mathbb{C}_u/\mathbb{Z}_2$, and the regular metric in $u$ becomes conical in the invariant coordinate $z_{\rm A}= I_W^{-1}$, where $I_W$ is defined in \eqref{Eq:Z4-superpotential-invariant}. At $\kappa=h=1$ two such enhancement loci intersect.

\paragraph{Additional BPS multiplets} At $u=0$, the terms $\Tr_1(XZY)$ and $\Tr_3(XZY)$ disappear from the superpotential. 
This results in a global symmetry enhancement which introduces one additional conserved $\text{U}(1)_f$ current multiplet $\hat{\Cm}_{(0,0)}$, whose highest-weight operator takes the form
\begin{equation}
\begin{split}
    \Mm_f =& \frac12\Big(\mathrm{Tr}\big[\bar X_{12}X_{12}\big]
      -\mathrm{Tr}\big[\bar Y_{12}Y_{12}\big]+\mathrm{Tr}\big[\bar X_{23}X_{23}\big]
      -\mathrm{Tr}\big[\bar Y_{23}Y_{23}\big]-
      \mathrm{Tr}\big[\bar X_{34}X_{34}\big]\\
      &+\mathrm{Tr}\big[\bar Y_{34}Y_{34}\big]
      -\mathrm{Tr}\big[\bar X_{41}X_{41}\big]
      +\mathrm{Tr}\big[\bar Y_{41}Y_{41}\big]\Big)
      +\mathrm{Tr}\big[\bar Z_{24}Z_{24}\big]-\mathrm{Tr}\big[\bar Z_{42}Z_{42}\big]\,.
\end{split}
\end{equation}
The current multiplet arises from a decomposition \eqref{eq:review-C00} with decomposition partners $\mathcal{B}_{-2(0,0)}$ and $\bar{\mathcal{B}}_{2(0,0)}$. The superconformal primary of the latter is exactly the difference of the two cubic operators that drop out of the superpotential
\begin{equation}
    \Tr_1(XZY) - \Tr_3(XZY)\,.
\end{equation}
As a consequence of the symmetry enhancement we can again construct towers of new BPS operators by dressing chiral-ring operators with $\Mm_f$
\begin{equation}
    \Om_f = \Tr[\Mm_f X^{p_X} Y^{p_Y} Z^{p_Z}] + \text{perms} \,.
\end{equation}
Their growth is polynomial and we list them in Table \ref{Tab:U(1)_Enhanced_Ops}.

At the special coincidence line $\kappa=h=1$, two such symmetry-enhancement submanifolds intersect, all $f^-_i$ vanish and a total of two additional $\hat{\Cm}_{(0,0)}$, $\mathcal{B}_{-2(0,0)}$ and $\bar{\mathcal{B}}_{2(0,0)}$  multiplets appear, the latter generated by the decoupling superpotential terms
\begin{equation}
    \Tr_1(XZY) - \Tr_3(XZY)\,, \quad \Tr_2(XZY) - \Tr_4(XZY) \, .
\end{equation}
One may now also repeat the decoupling analysis $\kappa\to0$ along the $u=0$ subspace, where for example the tangent vectors \eqref{Eq:O_g0}--\eqref{Eq:O_h} would be ill-defined. We then have to perform a coordinate change $u\to \sqrt{2}\kappa \cos \phi $ in accordance with $f^{-}_{1,3}= \sqrt{2}\kappa \cos \phi$ in order to avoid additional branch cuts in $f_{2,4}^+$.  In complete analogy to the discussion leading to \eqref{Eq:O_Dec_inherited} we find a degeneration of the conformal manifold that results in a single marginal deformation of the remainder theory after decoupling.

We stress that, although $u=0$ is an endpoint of the real Leigh--Strassler fibre, it is not a boundary of the conformal manifold: it lies at finite distance, and in the complex coupling $u$ the transverse geometry is $\mathbb{C}_u/\mathbb{Z}_2$. Moving away from this locus restores the missing superpotential terms and breaks the additional $\text{U}(1)_f$ symmetry.

Additional protected operators occur at both finite- and infinite-distance loci in our examples, and we expect similar behaviour to arise in more complicated quiver gauge theories, in particular the families discussed in \cite{Mantegazza:2026rni}. The distinction between the special loci lies in the accompanying physics: flavour enhancement produces additional currents and current-dressed families, while partial decoupling also produces a free higher-spin sector and an exponentially growing protected spectrum in the interacting remainder. The existence of an additional protected tower alone therefore does not diagnose infinite distance, but exponential degeneracy seems to be a good indicator.

\begin{table}
\begin{centering}
\begin{tabular}{c|c}
 Multiplet & Primary operator \\
\hline
$\hat{\Cm}_{(0,0)}$ & $\Mm_f$\\
$\bar{\Cm}_{\frac{2(p_X+p_Y+p_Z)}{3}(0,0)}$ & $\Tr [\mathcal{M}_f X^{p_X} Y^{p_Y} Z^{p_Z}] +  \text{perms}$\\
\end{tabular}
\par\end{centering}
\caption{\label{Tab:U(1)_Enhanced_Ops} Superconformal primaries of the BPS operators arising at the $\text{U}(1)_f$ symmetry-enhancement locus. Away from $u=0$ they recombine into long multiplets. The $p_I$ exponents obey the constraint \eqref{Eq:p_I}.}
\end{table}

\section{Towards a string dual description}
\label{Sec:non_critical}

As discussed in \textbf{Part I} \cite{Mantegazza:2026rni}, the marginal deformations of the orbifold theories can be matched on the string side to three separate kinds of parameters: while the overall 't Hooft coupling is related to the AdS scale $L_{AdS}$, the relative gauge-coupling deformations $\kappa_i$ are dual to twisted two-form fields wrapping special orbifold resolution cycles and the Leigh--Strassler deformation $h$ to a deformation of the $S^5$ geometry which retains a $\text{U}(1)\times \text{U}(1)$ isometry and turns on various RR and NSNS background fields \cite{Leigh:1995ep,Lunin:2005jy}. This matching provides a dual description of the conformal manifold.

In gauge theory, we have encountered two kinds of special loci on the conformal manifold: decoupling limits at infinite distance \cite{Perlmutter:2020buo} and symmetry-enhancement loci, which sit at finite distance. The latter arise at particular values of the Leigh--Strassler deformations \cite{Leigh:1995ep,Berenstein:2000ux,Aharony:2002hx,Lunin:2005jy,Dorey:2002pq}, where the isometries of the compact part $\mathcal{M}_5$ of the dual $AdS_5\times\mathcal{M}_5$ background are enhanced. The additional BPS states then have a natural supergravity origin: they are KK-modes on $\mathcal{M}_5$ which become protected once they fill out multiplets of the enhanced symmetry, while the dual geometry itself remains weakly curved.

The decoupling limit, on the other hand, results in a large-$N$ gauge theory with a drastically different spectrum from the original orbifold theory, including an exponentially degenerate tower of extra BPS states which cannot be accounted for by KK-modes alone. We therefore expect the dual string theory to undergo a similarly drastic transition. This transition may be investigated in the dual brane constructions detailed in \textbf{Part I} \cite{Mantegazza:2026rni}. 

\begin{figure}[t]
    \centering

    \begin{tikzpicture}[
        line cap=round,
        line join=round,
        font=\small,
        ns5/.style={
            draw=gray!65!black,
            fill=gray!18,
            very thick
        },
        d4/.style={
            draw= black,
            line width=2.5pt
        }
    ]

    % ============================================================
    % (a) COMPACT CONFIGURATION
    % ============================================================
    \begin{scope}[xshift=0cm]

        \draw[d4]
            (0,0)
            ellipse[
                x radius=2.8cm,
                y radius=0.82cm
            ];

        \begin{scope}[xshift=-1.45cm]

            \filldraw[ns5]
                (-0.48,-2.10)
                -- ( 0.48,-1.70)
                -- ( 0.48, 2.10)
                -- (-0.48, 1.70)
                -- cycle;

        \end{scope}

        \begin{scope}[xshift=1.45cm]

            \filldraw[ns5]
                (-0.48,-2.10)
                -- ( 0.48,-1.70)
                -- ( 0.48, 2.10)
                -- (-0.48, 1.70)
                -- cycle;

        \end{scope}

        \node[
            black
        ] at (-1.45,2.48)
        {$\mathrm{NS5}$};

        \node[
            black
        ] at (1.45,2.48)
        {$\mathrm{NS5}$};

        \node[
            black
        ] at (0,-1.23)
        {$N\times\mathrm{D4}$};

        \node[
            black
        ] at (0,0.45)
        {$N\times\mathrm{D4}$};
    
    \draw[d4]
    ({2.8*cos(240)},{0.82*sin(240)})
    arc[
        start angle=240,
        end angle=250,
        x radius=2.8cm,
        y radius=0.82cm
    ];
    \draw[d4]
    ({2.8*cos(303)},{0.82*sin(303)})
    arc[
        start angle=303,
        end angle=360,
        x radius=2.8cm,
        y radius=0.82cm
    ];

        % Panel label
        \node[
            font=\normalsize
        ] at (0,-2.80)
        {(a)};

    \end{scope}

    \begin{scope}[xshift=7.3cm]

        \draw[d4]
            (-2.95,-0.82)
            --
            ( 2.95,-0.82);

        \begin{scope}[xshift=-0.72cm]

            \filldraw[ns5]
                (-0.48,-2.10)
                -- ( 0.48,-1.70)
                -- ( 0.48, 2.10)
                -- (-0.48, 1.70)
                -- cycle;

        \end{scope}

        \begin{scope}[xshift=0.72cm]

            \filldraw[ns5]
                (-0.48,-2.10)
                -- ( 0.48,-1.70)
                -- ( 0.48, 2.10)
                -- (-0.48, 1.70)
                -- cycle;

        \end{scope}

        \node[
            black
        ] at (-0.72,2.48)
        {$\mathrm{NS5}$};

        \node[
            black
        ] at (0.72,2.48)
        {$\mathrm{NS5}$};

        \node[
            black,
            anchor=west
        ] at (1.6,-1.23)
        {$N\times\mathrm{D4}$};
        
        \draw[d4]
    (-0.65,-0.82) -- (0,-0.82);

        \draw[d4]
            (0.85,-0.82)
            --
            ( 2.95,-0.82);

        % Panel label
        \node[
            font=\normalsize
        ] at (0,-2.80)
        {(b)};

    \end{scope}

    \end{tikzpicture}
    % reference keys for the panels (a) and (b) drawn inside the tikzpicture
    {\phantomsubcaption\label{fig:IIA-Hanany--Witten-compact}}%
    {\phantomsubcaption\label{fig:IIA-Hanany--Witten-decoupled}}%

    \caption{
        Type IIA Hanany--Witten brane configuration \cite{Hanany:1996ie,Witten:1997sc,Lykken:1997gy} dual to an $\mathcal{N}=2$ $\mathbb{Z}_2$~orbifold theory. (a) D4 branes wrapping the T-duality circle are suspended between NS5 branes which arise as dual description of the orbifold geometry. The distance between the NS5 branes determines the extension of the D4 branes and thus the gauge coupling of the worldvolume gauge theory. Decompactification of a D4 segment as in (b) signals the decoupling of the associated gauge theory. Relative to the decompactifying circle, the NS5 branes collide as described by the CHS limit \cite{Callan:1991at}. String theory on this geometry is captured by a worldsheet sigma model in non-critical dimension \cite{Gadde:2009dj}.
    }
    \label{fig:IIA-Hanany--Witten}

\end{figure}
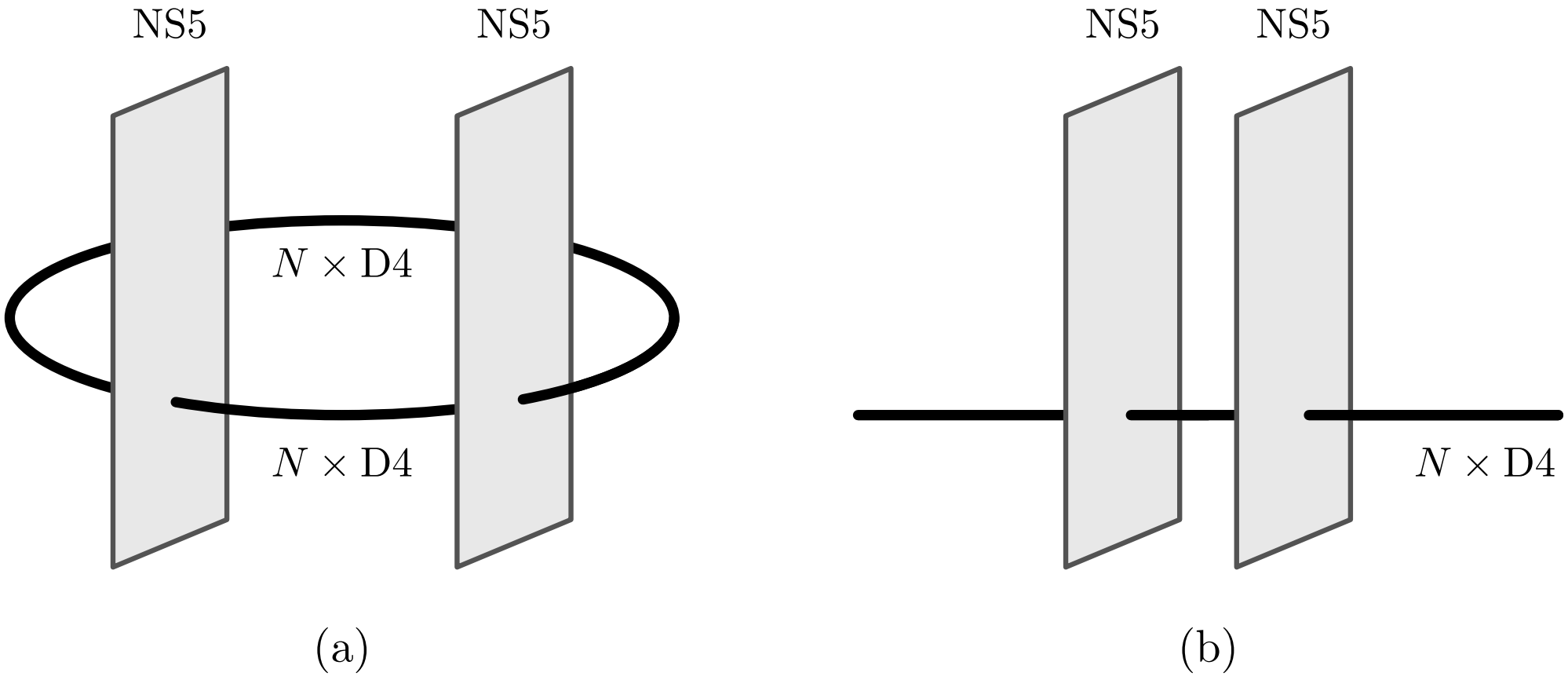

As a guiding example we may refer back to the decoupling limit of the $\mathcal{N}=2$ $\mathbb{Z}_k$~orbifold theories discussed in \cite{Mantegazza:2026spd}. The associated brane construction is depicted in Figure \ref{fig:IIA-Hanany--Witten} for the simplest $\mathbb{Z}_2$ example and is related by T-duality to $N$ D3 branes probing $\mathbb{C}^2/\mathbb{Z}_k$, whose near-horizon geometry is $AdS_5\times S^5/\mathbb{Z}_k$. The resulting type IIA Hanany--Witten setup \cite{Hanany:1996ie, Witten:1997sc, Lykken:1997gy,Gadde:2009dj} features NS5 branes distributed along the T-duality circle and stacks of D4 branes suspended between them. In this frame, the marginal gauge-coupling deformations (which are the only marginal deformations preserving $\mathcal{N}=2$ supersymmetry) are realised geometrically as the distances between the various NS5 branes. Decoupling occurs when one of the distances becomes parametrically larger than the others, or, after rescaling the circle size, when the NS5 branes collapse onto each other. The resulting string theory can be described in the CHS limit \cite{Callan:1991at} in terms of a string sigma model \cite{Kazama:1988qp,Aharony:1998ub,Kutasov:1990ua,Gadde:2009dj} (see also \cite{Dei:2024frl,Calderon-Infante:2024oed,Dei:2025ilx,Calderon-Infante:2026rkj,Baume:2026svx,Calderon-Infante:2026zmd} for recent discussions).

This brane construction naturally generalises to the family of $\mathcal{N}=1$ $\mathbb{Z}_k\times \mathbb{Z}_\ell$ orbifold theories if we interpret them as an iterated $\mathbb{Z}_\ell$ orbifold of an $\mathcal{N}=2$ $\mathbb{Z}_k$ orbifold theory. This suggests that we can take an analogous orbifold of the type IIA Hanany--Witten construction as a valid dual description. For a detailed discussion of this construction we refer to \textbf{Appendix~A.3.1} of~\cite{Calderon-Infante:2026zmd}, and in particular to \textbf{Figure~10} therein for the $\mathbb{Z}_2\times\mathbb{Z}_2$ example. This already allows us access to one specific type of decoupling limit, where we would have to project the limiting sigma model according to the additional $\mathbb{Z}_\ell$ orbifold action.

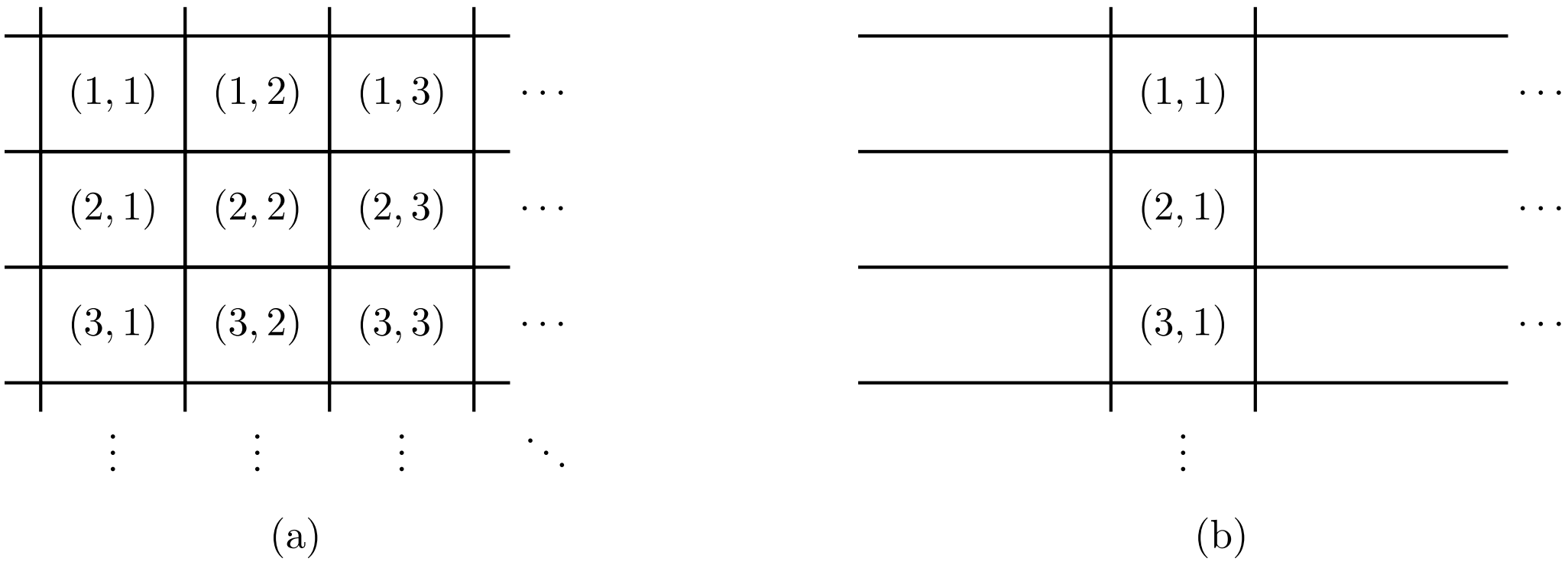
\begin{figure}[t]
    \centering

    %------------------------------------------------------------
    % Left panel: brane-box diagram
    %------------------------------------------------------------
    \begin{subfigure}[c]{0.47\textwidth}
        \centering
        \begin{tikzpicture}[
            x=1.25cm,
            y=1.00cm,
            line width=0.8pt,
            every node/.style={font=\small}
        ]

        % 3 x 3 array of brane boxes
        \foreach \i in {1,2,3}{
            \foreach \j in {1,2,3}{
                \draw (\j-1,-\i+1) rectangle (\j,-\i);
                \node at (\j-0.5,-\i+0.5) {$(\i,\j)$};
            }
        }

        % Short stubs indicating continuation of horizontal branes
        \foreach \y in {0,-1,-2,-3}{
            \draw (-0.25,\y) -- (0,\y);
            \draw (3,\y) -- (3.25,\y);
        }

        % Short stubs indicating continuation of vertical branes
        \foreach \x in {0,1,2,3}{
            \draw (\x,0.25) -- (\x,0);
            \draw (\x,-3) -- (\x,-3.25);
        }

        % Continuation dots only on right boundary
        \foreach \y in {-0.5,-1.5,-2.5}{
            \node at (3.50,\y) {$\cdots$};
        }

        % Continuation dots only on bottom boundary
        \foreach \x in {0.5,1.5,2.5}{
            \node at (\x,-3.50) {$\vdots$};
        }

        \node at (3.50,-3.50) {$\ddots$};

        \end{tikzpicture}

        \caption{}
        \label{fig:brane-box-orbifold}
    \end{subfigure}
    \hfill
    %------------------------------------------------------------
    % Right panel: decoupling limit
    %------------------------------------------------------------
    \begin{subfigure}[c]{0.47\textwidth}
        \centering
        \begin{tikzpicture}[
            x=1.25cm,
            y=1.00cm,
            line width=0.8pt,
            every node/.style={font=\small}
        ]

        % Surviving first column, centered at x=0
        \foreach \i in {1,2,3}{
            \draw (-0.5,-\i+1) rectangle (0.5,-\i);
            \node at (0,-\i+0.5) {$(\i,1)$};
        }

        % Shorter decompactified horizontal branes
        \foreach \y in {0,-1,-2,-3}{
            \draw (-2.25,\y) -- (-0.5,\y);
            \draw ( 0.5,\y) -- ( 2.25,\y);
        }

        % Vertical stubs on surviving column
        \draw (-0.5,0.25) -- (-0.5,0);
        \draw ( 0.5,0.25) -- ( 0.5,0);
        \draw (-0.5,-3) -- (-0.5,-3.25);
        \draw ( 0.5,-3) -- ( 0.5,-3.25);

        % Dots only on right boundary
        \foreach \y in {-0.5,-1.5,-2.5}{
            \node at (2.50,\y) {$\cdots$};
        }

        % Bottom continuation
        \node at (0,-3.50) {$\vdots$};

        \end{tikzpicture}

        \caption{}
        \label{fig:brane-box-decoupling}
    \end{subfigure}

    \caption{
        Depiction of the T-duality torus in the brane-box construction of $\mathbb{Z}_k\times \mathbb{Z}_\ell$ quiver gauge theories. (a) At the orbifold point. Each rectangle denotes a D5 patch hosting a worldvolume $\text{SU}(N)$ gauge theory with coupling determined by the area of the patch. The lines correspond to NS5 branes intersecting the torus.  Toroidal identification of the lattice is implied. We may describe decoupling limits by decompactifying some subset of D5 patches. In (b) we demonstrate this limit for a column of D5 patches in a $\mathbb{Z}_2\times \mathbb{Z}_\ell$ orbifold theory. Note the similarity to the $\mathcal{N}=2$ decoupling limit in Figure \ref{fig:IIA-Hanany--Witten-decoupled}. One may alternatively decompactify a row of D5s or take double-scaling limits.}
    \label{fig:brane-box}
\end{figure}

If we want to completely resolve all orbifold actions, we have to perform yet another T-duality which brings us back to a type IIB background which now contains an intersecting grid of NS5
branes with D5 branes stretched between them. These models are known as ``brane-box'' models \cite{Hanany:1997tb,Hanany:1998it,Hanany:1998ru} and were described in \textbf{Part I} \cite{Mantegazza:2026rni}. One may depict the grid of NS5 branes on the T-duality torus as in Figure \ref{fig:brane-box-orbifold} where the rectangular areas denote stacks of $N$ D5 branes which host the various $\text{SU}(N)_{(i,j)}$ gauge groups on their worldvolume. The size of each patch is linked to the associated gauge coupling constant via \cite{Imamura:2007dc}
\begin{equation}
    \frac{1}{g_{(i,j)}^2}\sim \frac{\mathcal{A}_{(i,j)}}{\alpha'g_s^{TT}}\sim\frac{\mathcal{A}_{(i,j)}}{\mathcal{A}_{T^2}}\frac{1}{g_s}\,,\label{eq:arealaw}
\end{equation}
where the new string coupling $g_s^{TT}\sim\frac{\mathcal{A}_{T^2}}{\alpha'}g_s $ is related to the orbifold string coupling $g_s$ by two successive T-dualisations to a dual torus of area $\mathcal{A}_{T^2}$. We can thus consider decompactification limits by moving the NS5 branes relative to each other, making the area of a subset of D5 patches parametrically large while the other branes collide. This is depicted in Figure~\ref{fig:brane-box-decoupling}. The local geometry is thus again controlled by a CHS limit \cite{Callan:1991at}, with the slight subtlety that additional NS5 branes now intersect the colliding branes and should be introduced in the Kazama--Suzuki background of \cite{Gadde:2009dj}. 

\subsection{Orbifolding the Kazama--Suzuki background}

Let us first consider the case of the partially converted $\mathbb{Z}_k\times \mathbb{Z}_\ell$ orbifold background without D-branes and at $\alpha'=1$, where we apply one T-duality to arrive at a type IIA Hanany--Witten scenario and then directly take the decoupling limit. We may write the original  orbifold background in Hopf-fibration form as
\begin{equation}\label{eq:Hopf}
    \dd s_{10}^2=\dd s_{\mathbb{R}^{1,3}}^2+ \dd y^2 + y^2 \dd\varphi^2+\frac1r\bigl(\dd r^2+r^2\dd\theta^2+r^2\sin^2\theta\,\dd\phi^2\bigr)
 +r\bigl(\dd\psi+\cos\theta\,\dd\phi\bigr)^2\,,
\end{equation}
where $\theta\in[0,\pi]$, $\varphi,\phi\in[0,2\pi)$ and the restriction of the fibre $\psi\in[0,\tfrac{4\pi}{k})$ encodes the $\mathbb{Z}_k$ part of the orbifold projection. The additional $\mathbb{Z}_\ell$ orbifold action further identifies
\begin{equation}\label{eq: Z_l action}
    (\varphi,\phi,\psi)\sim\left(\varphi+\frac{2\pi}{\ell},\phi-\frac{2\pi}{\ell},\psi+\frac{2\pi}{\ell}\right)\,.
\end{equation}
We then T-dualise the fibre $\psi$ and, in terms of the radial coordinate $\tilde r:=2r/k$ and the dual angle $\tilde\psi\in[0,2\pi)$, arrive at the background \cite{Ooguri:1995wj}
\begin{align}\label{eq:HW}
 \dd s_{10,T}^2&=\dd s_{\mathbb{R}^{1,3}}^2+\dd y^2 + y^2 \dd\varphi^2
 +V(\tilde r,\tilde\psi)\left(\dd\tilde r^2+\tilde r^2\dd\theta^2+\tilde r^2\sin^2\theta\,\dd\phi^2
 +\dd\tilde\psi^2\right)\,,\\
 e^{2\Phi_{T}}&=V(\tilde r,\tilde\psi)\,,\qquad 
 H_{T}=*_{4}\dd V(\tilde r,\tilde\psi)\,,
\end{align}
where the 4d Hodge dual $*_{4}$ is taken with respect to the unwarped flat metric in
$(\tilde r,\theta,\phi,\tilde\psi)$. The potential $V(\tilde r,\tilde{\psi})$ includes the worldsheet instanton effects discussed in \cite{Gregory:1997te,Tong:2002rq}
\begin{equation}
 V(\tilde r,\tilde\psi)
 =\frac1{2\tilde r}\sum_{i=1}^k
 \frac{\sinh\tilde r}{\cosh\tilde r-\cos(\tilde\psi-\tilde\psi_i)}\,.
\end{equation}
This background is the expected type IIA background with $k$ NS5 branes localised at $\tilde\psi_i$ and each sourcing one unit of Kalb-Ramond H-flux.

We now need to track the $\mathbb{Z}_\ell$ action \eqref{eq: Z_l action} which still acts on this background as
\begin{equation}\label{eq: Zl after T}
    (\varphi,\phi)\sim\left(\varphi+\frac{2\pi}{\ell},\phi-\frac{2\pi}{\ell}\right)\,,
\end{equation}
but the additional shift in $\psi$ should now act on winding modes. However, in a supergravity approximation where we restrict ourselves to non-winding states, this shift is not directly visible. More strikingly, since the decoupling limit we are about to perform results in a decompactification of the T-dual $\tilde{\psi}$ circle, the winding modes charged under the $\psi$-shift become parametrically heavy, thus allowing us to neglect the $\psi$-shift in \eqref{eq: Z_l action} in the following. 

This decoupling of winding modes has another side-effect we want to comment on here. In $\mathbb{Z}_k[a_X,a_Y,a_Z]$ theories, gauge-coupling deformations arise whenever special subgroups, e.g. $\mathbb{Z}_{\gcd(a_Z,k)}[a_X, a_Y, 0]$, exist that fix a 6d subspace. In these cases too, we can first dualise the $\mathbb{Z}_{\gcd(a_Z,k)}$ subgroup to a Hanany--Witten background and then consider the action of the remaining group elements. If any action on $\psi$ is present originally, we may drop it in the decoupling limit. In the $\mathbb{Z}_4$ and $\mathbb{Z}_2\times \mathbb{Z}_2$ examples we considered in this paper, this treatment results in \emph{precisely the same decoupling behaviour}: a Hanany--Witten setup \eqref{eq:HW} with two NS5 branes and an additional orbifold action
\begin{equation}
    (\varphi,\phi)\sim\left(\varphi+\pi,\phi-\pi\right)\,.
\end{equation}
The difference between these models becomes negligible in the decoupling limit and, indeed, we saw the same limiting theories arise in Figures \ref{Fig:Z4Decoupling} and \ref{Fig:Z2Z2DoubleDecoupling}. We expect that other matching decoupling limits of distinct Abelian orbifold theories can be attributed to the same winding-sector suppression.

Now considering the CHS limit \cite{Callan:1991at,Callan:1991dj} of coincident NS5 branes on a decompactified circle
\begin{equation}
 V\longrightarrow\frac{k}{R^2}\,,\qquad
 R^2=\tilde r^2+\tilde\psi^2\,,
\end{equation}
we may introduce a new set of coordinates 
\begin{equation}
   \rho:=\log R\in\mathbb{R}\,,\quad \eta:=\arcsin\frac{\tilde r\sin\theta}{R}\in[0,\tfrac{\pi}{2}]\,,\quad
\chi:=\arg\bigl(\tilde\psi-i\,\tilde r\cos\theta\bigr)\in[0,2\pi)\,,
\end{equation}
such that the background takes the form 
\begin{align}
 \dd s_{10,\text{CHS}}^2&=\dd s_{\mathbb{R}^{1,3}}^2+\dd y^2 + y^2 \dd\varphi^2
 +k\left(\dd\rho^2
 +\dd\eta^2+\cos^2\eta\,\dd\chi^2+\sin^2\eta\,\dd\phi^2\right)\,,\\
 e^{2\Phi_{\text{CHS}}}&=k e^{-2\rho}\,,\qquad 
 H_{\text{CHS}}=2k \sin\eta\cos\eta \dd\eta\wedge\dd\chi\wedge\dd\phi\,.
\end{align}
As in \cite{Gadde:2009dj}, we may relate this background to a Kazama--Suzuki background \cite{Kazama:1988qp} if we T-dualise a second time along the $\chi$ isometry and rescale the T-dual angle 
\begin{equation}\label{eq: xiperiod}
    \xi:=-\frac{\tilde\chi}{k}\in[0,\tfrac{2\pi}{k})\,,
\end{equation}
resulting in the asymptotic linear-dilaton background
\begin{align}\label{eq:ks-unresolved-metric}
 \dd s_{10,\text{LD}}^2
 &=\dd s_{\mathbb{R}^{1,3}}^2+\dd y^2+y^2\dd\varphi^2
 +k\left(\dd\rho^2+\dd\xi^2
 +\dd\eta^2+\tan^2\eta\,(\dd\phi -\dd \xi)^2\right)\,,\\
 e^{2\Phi_{\text{LD}}}&=\frac{e^{-2\rho}}{\cos^2\eta}\,.
\end{align}
A proper treatment of slightly separated NS5 branes in an appropriate double-scaling limit \cite{Giveon:1999px,Giveon:1999tq} would result in a modification of the $(\rho,\xi)$ factor replacing it by a ``cigar'' background $\text{SL}(2)_k/\text{U}(1)$. In this sense we arrive at the Kazama--Suzuki product
\begin{equation}
    \mathbb{R}^{1,3}\times \mathbb{C}\times
 \frac{\text{SL}(2)_k/\text{U}(1)\times \text{SU}(2)_k/\text{U}(1)}{\mathbb{Z}_k}\,,
\end{equation}
where the ``level'' $k$ on the group manifolds indicates the radius and the $\mathbb{Z}_k$ quotient is encoded in the periodicity of $\xi$ \eqref{eq: xiperiod} and the simultaneous shift in the $\text{SU}(2)/\text{U}(1)$ factor spanned by $(\eta,\phi-\xi)$. It is now easy to see that the $\mathbb{Z}_\ell$ action \eqref{eq: Zl after T} is unaffected by the CHS limit and additional T-duality and simply acts on the spectator $\mathbb{C}$ and the $\text{SU}(2)_k/\text{U}(1)$ factor, resulting in a combined background 
\begin{equation}\label{eq: noncrit}
    \mathbb{R}^{1,3}\times 
 \frac{\mathbb{C}\times\text{SL}(2)_k/\text{U}(1)\times \text{SU}(2)_k/\text{U}(1)}{\mathbb{Z}_k[0,1,-1]\times \mathbb{Z}_\ell[1,0,-1]}\,,
\end{equation}
where the square brackets are introduced to signal on which factor in the numerator the respective quotient acts. 

Supersymmetry of this model is realised on the worldsheet, where both cosets in the numerator are governed by $\mathcal{N}=2$ coset SCFTs with $c=3\pm\tfrac{6}{k}$, combining with $\mathbb{R}^{1,3}\times\mathbb{C}$ to the critical central charge. The $\mathbb{Z}_k$ quotient implements the GSO projection onto states of integral total $\mathrm{U}(1)_R$ charge, yielding 16 spacetime supercharges \cite{Giveon:1999px,Giveon:1999zm}, while the $\mathbb{Z}_\ell$ quotient breaks half of them down to 8 supercharges. 
For $k=2$ (as in our examples $\mathbb{Z}_4$ and $\mathbb{Z}_2\times\mathbb{Z}_2$), the $\text{SU}(2)_2/\text{U}(1)$ factor has central charge $0$ and trivialises completely \cite{Gadde:2009dj}, such that the second orbifold action reduces to a rotation of the $\mathbb{C}$ factor combined with an R-symmetry twist. In this case we thus find a non-critical string, i.e. a string background of \emph{non-critical} spacetime dimension, despite the worldsheet CFT being perfectly critical. At $k>2$ the $\text{SU}(2)_k/\text{U}(1)$ factor contributes a two-dimensional stringy geometry which can alternatively be resolved into a compact parafermion CFT.

By following the orbifold actions from the original $\mathbb{R}^{1,3}\times \mathbb{C}^3/(\mathbb{Z}_k\times\mathbb{Z}_\ell)$ to the Kazama--Suzuki limit \eqref{eq: noncrit}, we arrived at a holographic dual description of the decoupling limit of $\mathbb{Z}_k\times \mathbb{Z}_\ell$ orbifolds where a column of $\ell$ gauge nodes decouples. This captures in particular the two-node remainder theory that arises as decoupling limit of the $\mathbb{Z}_4$ and $\mathbb{Z}_2\times \mathbb{Z}_2$ examples we discussed above (see Figures \ref{Fig:Z4Decoupling} and \ref{Fig:Z2Z2DoubleDecoupling}). We see that the dual model simply descends from the non-critical dual to $\mathcal{N}=2$ SCQCD  \cite{Gadde:2009dj} by another $\mathbb{Z}_2$ orbifold action. 

A major technical challenge remaining in this construction is the introduction of D3 branes in the original orbifold background, which become D4 brane segments in the Hanany--Witten setup. In the Kazama--Suzuki frame, the D4 branes on the decompactified interval become flavour D5 branes wrapping the cigar, while those between the colliding NS5 branes become colour D3 branes localised at its tip \cite{Fotopoulos:2005cn,Ashok:2005py}. The backreaction of a large number $N$ of these branes on the background geometry will result in a significantly modified worldsheet theory, which so far evades an exact description already in the $\mathcal{N}=2$ scenario. It stands to reason that the $\mathcal{N}=1$ case will not behave drastically different but the same technical difficulties apply here too. Nevertheless we can gain some insights into the theory by analysing the BPS spectrum on the gauge theory side, which should be matched across the holographic correspondence and will confirm the non-critical nature of the string-dual description of the $\mathbb{Z}_4$ and $\mathbb{Z}_2\times\mathbb{Z}_2$ examples. We will discuss these arguments below. Before moving to a discussion of the BPS spectrum, however, let us briefly make contact with the brane-box construction in Figure \ref{fig:brane-box}.

\subsection{Further T-duality frames}

 In the previous subsection, a single T-duality traded the $\mathbb{Z}_k$ action for NS5 branes and after decoupling and further transformations led to the orbifolded Kazama--Suzuki background \eqref{eq: noncrit}. We will now provide an alternative perspective by performing a second T-duality which trades the $\mathbb{Z}_\ell$ action for NS5 branes as well.
 
 To this end we have to introduce a Hopf fibration as in \eqref{eq:Hopf} in the space spanned by $\{y,\varphi, \tilde r \sin\theta,\phi\}$ via
\begin{equation}
    \beta:=\varphi+\phi\,,\qquad \Psi:=\varphi-\phi\,,
\end{equation}
where the $\mathbb{Z}_\ell$ quotient \eqref{eq: Zl after T} leaves $\beta\in[0,2\pi)$ invariant and restricts the Hopf fibre to $\Psi\in[0,\tfrac{4\pi}{\ell})$. After a convenient gauge choice
\begin{equation}
    B_T=(1-\cos\theta)\,\dd\phi\wedge\mathcal{A}\,,\qquad
    \mathcal{A}:=\tilde r^2\bigl(\partial_{\tilde r}V\,\dd\tilde\psi-\partial_{\tilde\psi}V\,\dd\tilde r\bigr)\,,
\end{equation}
we may T-dualise the fibre $\Psi$, with dual angle $\tilde\Psi\in[0,2\pi)$, resulting in the type IIB background
\begin{align}\label{eq:HW2}
 \dd s_{10,TT}^2&=\dd s_{\mathbb{R}^{1,3}}^2+\dd y^2
 +V\bigl(\dd\tilde r^2+\tilde r^2\dd\theta^2+\dd\tilde\psi^2\bigr)
 +y^2\Bigl(1-\frac{y^2W}{\ell^2}\Bigr)\dd\beta^2
 +W\,\mathcal{D}\tilde\Psi^2\,,\\
 B_{TT}&=-\frac{y^2W}{\ell}\,\dd\beta\wedge\mathcal{D}\tilde\Psi\,,\qquad
 e^{2\Phi_{TT}}=V\,W\,,
\end{align}
with
\begin{equation}
    W:=\frac{\ell^2}{y^2+V\tilde r^2\sin^2\theta}\,,\qquad
    \mathcal{D}\tilde\Psi:=\dd\tilde\Psi-\frac{1-\cos\theta}{\ell}\,\mathcal{A}\,,
\end{equation}
where we dropped a closed constant term from $B_{TT}$ and coordinate dependences for compactness of the expressions. As before, the supergravity background does not see the shift of $\psi$ in \eqref{eq: Z_l action} which acts on winding modes along $\tilde\psi$.  

The harmonic function $W$ of $\ell$ additional NS5 branes at $y=\tilde r \sin \theta=0$ spanning $\mathbb{R}^{1,3}$ and the $(\tilde r \cos \theta,\tilde\psi)$ plane is so far smeared along $\tilde \Psi$. Including worldsheet instanton effects along the dual circle, we again expect a localisation of the harmonic function of approximate form
\begin{equation}\label{eq:W-localised}
    W(\hat R,\tilde\Psi)\sim\frac{1}{2\hat R}\sum_{j=1}^{\ell}\frac{\sinh\hat R}{\cosh\hat R-\cos(\tilde\Psi-\tilde\Psi_j)}\,,\qquad
    \hat R:=\frac{y^2+V\tilde r^2\sin^2\theta}{2\ell}\,,
\end{equation}
describing $\ell$ NS5 branes localised at $\tilde\Psi_j\in[0,2\pi)$, each carrying a single unit of $H$-flux. This proposal is exact for constant $V$, i.e.\ away from the first stack of NS5 branes, while a fully localised solution of the intersecting system of NS5-brane stacks is beyond the scope of this work. The schematic picture is precisely that of the brane-boxes in Figure \ref{fig:brane-box-orbifold}, where both orbifold actions have been resolved into NS5-brane configurations.

We are now again in the situation where decoupling limits could be discussed, involving CHS-type scaling and possibly additional T-duality transformations. For example, we can perform the same decoupling we performed above: in the CHS limit $V\to k/R^2$ and in the coordinates $(\rho,\eta,\chi)$, the fibre connection becomes $(1-\cos\theta)\mathcal{A}\to k\cos^2\eta\,\dd\chi$ up to an exact term that can be absorbed into $\tilde\Psi$. T-dualising along $\chi$ and introducing $\xi:=-\tilde\chi/k$ as before together with $\bar\beta:=\beta-\xi$, we end up with the type IIA background
\begin{align}\label{eq:IIA-decoupled}
 \dd s_{10}^2&=\dd s_{\mathbb{R}^{1,3}}^2+\dd y^2+k\bigl(\dd\rho^2+\dd\xi^2+\dd\eta^2\bigr)
 +y^2\Bigl(1-\frac{y^2\widetilde W}{\ell^2}\Bigr)\dd\bar\beta^2+\widetilde W\,\dd\tilde\Psi^2\,,\\
 B&=-\frac{y^2\widetilde W}{\ell}\,\dd\bar\beta\wedge\dd\tilde\Psi\,,\qquad
 e^{2\Phi}=\frac{\widetilde W\,e^{-2\rho}}{\cos^2\eta}\,,\qquad
 \widetilde W:=\frac{\ell^2}{y^2+k\tan^2\eta}\,,
\end{align}
with $\tilde\Psi\in[0,2\pi)$ and $(\xi,\bar\beta)\sim(\xi,\bar\beta+2\pi)\sim(\xi+\tfrac{2\pi}{k},\bar\beta-\tfrac{2\pi}{k})$. It has the same structure as \eqref{eq:HW2}: $\ell$ NS5 branes smeared along $\tilde\Psi$, now located at $y=\eta=0$ and wrapping $\mathbb{R}^{1,3}$ times the $(\rho,\xi)$ cylinder, i.e.\ the fixed locus of the $\mathbb{Z}_\ell$ action. As before, worldsheet instantons are expected to localise the branes along $\tilde\Psi$,
\begin{equation}
    \widetilde W(\hat R,\tilde\Psi)\sim\frac{1}{2\hat R}\sum_{j=1}^{\ell}\frac{\sinh\hat R}{\cosh\hat R-\cos(\tilde\Psi-\tilde\Psi_j)}\,,\qquad
    \hat R:=\frac{y^2+k\tan^2\eta}{2\ell}\,,
\end{equation}
which agrees with the localised $W$ of \eqref{eq:W-localised} near the branes at $y=\eta=0$, where the third T-duality acts along their worldvolume. The full resolved solution should capture the decoupling limit displayed in Figure \ref{fig:brane-box-decoupling}.

This background is equally obtained by T-dualising the linear-dilaton background \eqref{eq:ks-unresolved-metric} along the Hopf fibre $\varphi-(\phi-\xi)$ of the $\mathbb{Z}_\ell$ action on $\mathbb{C}\times\text{SU}(2)_k/\text{U}(1)$, which suggests that T-duality transformations commute with the decoupling limit, thus providing different perspectives on the holographic dual of the $\mathcal{N}=1$ quiver gauge theory after decoupling. 

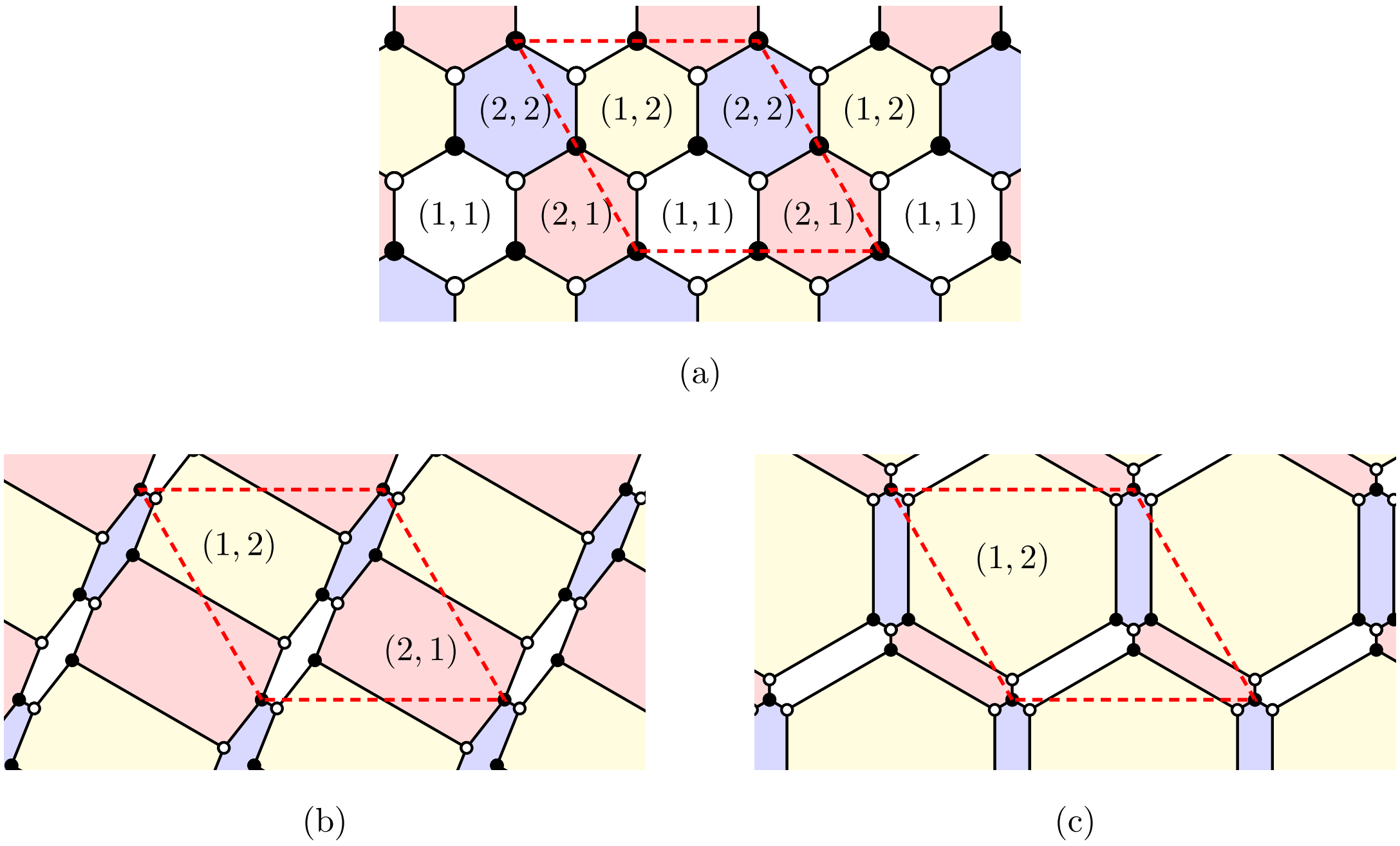
\begin{figure}[t]
\centering
\usetikzlibrary{calc}

%====================================================
% PANEL (a): ORIGINAL BRANE TILING
%====================================================
\begin{subfigure}[t]{0.58\textwidth}
\vspace{0pt}
\centering

\begin{tikzpicture}[
    line width=0.8pt,
    hexlabel/.style={
        font=\small,
        inner sep=1.5pt
    },
    blackvertex/.style={
        circle,
        draw=black,
        fill=black,
        minimum size=5pt,
        inner sep=0pt
    },
    whitevertex/.style={
        circle,
        draw=black,
        fill=white,
        minimum size=5pt,
        inner sep=0pt
    },
    unitcell/.style={
        draw=red,
        densely dashed,
        line width=1.1pt
    }
]

%----------------------------------------------------
% Geometric parameters
%----------------------------------------------------

\pgfmathsetmacro{\s}{0.72}
\pgfmathsetmacro{\dx}{sqrt(3)*\s}
\pgfmathsetmacro{\dy}{1.5*\s}

%----------------------------------------------------
% Fixed bounding box (same as panels (b) and (c))
%----------------------------------------------------

\path[use as bounding box]
    (-1.6,{-2*\dy-0.1})
    rectangle
    ({4*\dx+0.4},{\dy+0.1});

\begin{scope}
\clip (-1.4,{-2*\dy}) rectangle ({4*\dx+0.2},{\dy});

\foreach \j in {-2,...,3}{
    \foreach \i in {-3,...,7}{
        \pgfmathtruncatemacro{\pari}{mod(\i+10,2)}
        \pgfmathtruncatemacro{\parj}{mod(\j+10,2)}
        \pgfmathsetmacro{\x}{(\i+0.5*\j)*\dx}
        \pgfmathsetmacro{\y}{-\j*\dy}
        \ifnum\pari=1
            \ifnum\parj=1 \def\col{white}\else\def\col{yellow!15}\fi
        \else
            \ifnum\parj=1 \def\col{red!15}\else\def\col{blue!15}\fi
        \fi
        \begin{scope}[shift={(\x,\y)}]
            \filldraw[fill=\col,draw=black]
                (90:\s)   --
                (30:\s)   --
                (-30:\s)  --
                (-90:\s)  --
                (-150:\s) --
                (150:\s)  --
                cycle;

            % Black vertices
            \node[blackvertex] at (90:\s) {};
            \node[blackvertex] at (-30:\s) {};
            \node[blackvertex] at (-150:\s) {};

            % White vertices
            \node[whitevertex] at (30:\s) {};
            \node[whitevertex] at (-90:\s) {};
            \node[whitevertex] at (150:\s) {};
        \end{scope}
        \pgfmathtruncatemacro{\inside}{
            and(and(\x-0.5*\dx>=-1.4, \x+0.5*\dx<=4*\dx+0.2),
                and(\y-\s>=-2*\dy, \y+\s<=\dy))}
        \ifnum\inside=1
            \pgfmathtruncatemacro{\ga}{2-\pari}
            \pgfmathtruncatemacro{\gb}{2-\parj}
            \node[hexlabel] at (\x,\y) {$(\ga,\gb)$};
        \fi
    }
}

\end{scope}

\coordinate (ucBL) at ({\dx},{-2*\s});
\coordinate (ucTL) at (0,{\s});
\coordinate (ucTR) at ({2*\dx},{\s});
\coordinate (ucBR) at ({3*\dx},{-2*\s});

\draw[unitcell]
    (ucBL) -- (ucTL) -- (ucTR) -- (ucBR) -- cycle;

\end{tikzpicture}

\caption{}
\label{fig:brane-tiling-orbifold_Z2Z2}
\end{subfigure}

\vspace{1.2em}

%====================================================
% PANEL (b): TWO-NODE DECOUPLING
%====================================================
\begin{subfigure}[t]{0.49\textwidth}
\vspace{0pt}
\centering

\begin{tikzpicture}[
    line width=0.8pt,
    hexlabel/.style={
        font=\small,
        inner sep=1.5pt
    },
    blackvertex/.style={
        circle,
        draw=black,
        fill=black,
        minimum size=3.2pt,
        inner sep=0pt
    },
    whitevertex/.style={
        circle,
        draw=black,
        fill=white,
        minimum size=3.2pt,
        inner sep=0pt
    },
    unitcell/.style={
        draw=red,
        densely dashed,
        line width=1.1pt
    }
]

\pgfmathsetmacro{\s}{0.72}
\pgfmathsetmacro{\dx}{sqrt(3)*\s}
\pgfmathsetmacro{\dy}{1.5*\s}

\pgfmathsetmacro{\eps}{0.18}
\pgfmathsetmacro{\del}{0.09}

\pgfmathsetmacro{\dZ}{\del-0.5*\s}
\pgfmathsetmacro{\dB}{\s-\eps}
\pgfmathsetmacro{\dC}{1.5*\s-\del-\eps}

\pgfmathsetmacro{\dM}{0.5*\s-0.5*\eps}

\path[use as bounding box]
    (-1.6,{-2*\dy-0.1})
    rectangle
    ({4*\dx+0.4},{\dy+0.1});

\begin{scope}

\clip (-1.4,{-2*\dy}) rectangle ({4*\dx+0.2},{\dy});

\foreach \j in {-2,...,4}{
    \foreach \i in {-3,...,8}{
        \pgfmathtruncatemacro{\pari}{mod(\i+10,2)}
        \pgfmathtruncatemacro{\parj}{mod(\j+10,2)}
        \pgfmathsetmacro{\x}{(\i+0.5*\j)*\dx}
        \pgfmathsetmacro{\y}{-\j*\dy}
        
        \ifnum\pari=\parj
            % (2,2) or (1,1): collapsing band
            \ifnum\pari=1 \def\col{white}\else\def\col{blue!15}\fi
            \def\va{0}\edef\vb{\dB}\edef\vc{\dC}
            \edef\vd{\dB}\def\ve{0}\edef\vf{\dZ}
        \else
            % (1,2) or (2,1): growing faces
            \ifnum\pari=1 \def\col{yellow!15}\else\def\col{red!15}\fi
            \edef\va{\dC}\edef\vb{\dZ}\def\vc{0}
            \edef\vd{\dZ}\edef\ve{\dC}\edef\vf{\dB}
        \fi
        \begin{scope}[shift={(\x,\y)}]
            \coordinate (P1) at ($(90:\s)+(150:\va)$);
            \coordinate (P2) at ($(30:\s)+(150:\vb)$);
            \coordinate (P3) at ($(-30:\s)+(150:\vc)$);
            \coordinate (P4) at ($(-90:\s)+(150:\vd)$);
            \coordinate (P5) at ($(-150:\s)+(150:\ve)$);
            \coordinate (P6) at ($(150:\s)+(150:\vf)$);
            \filldraw[fill=\col,draw=black]
                (P1) -- (P2) -- (P3) -- (P4) -- (P5) -- (P6) -- cycle;
            \node[blackvertex] at (P1) {};
            \node[blackvertex] at (P3) {};
            \node[blackvertex] at (P5) {};
            \node[whitevertex] at (P2) {};
            \node[whitevertex] at (P4) {};
            \node[whitevertex] at (P6) {};
        \end{scope}
    }
}

\end{scope}

% Labels on the growing faces inside the unit cell
\node[hexlabel] at ($({\dx},0)+(150:\dM)$) {$(1,2)$};
\node[hexlabel] at ($({2.5*\dx},{-\dy})+(150:\dM)$) {$(2,1)$};

%----------------------------------------------------
% Unit cell (same as panel (a))
%----------------------------------------------------

\coordinate (ucBL) at ({\dx},{-2*\s});
\coordinate (ucTL) at (0,{\s});
\coordinate (ucTR) at ({2*\dx},{\s});
\coordinate (ucBR) at ({3*\dx},{-2*\s});

\draw[unitcell]
    (ucBL) -- (ucTL) -- (ucTR) -- (ucBR) -- cycle;

\end{tikzpicture}

\caption{}
\label{fig:brane-tiling-two-node_Z2Z2}
\end{subfigure}
\hfill
%====================================================
% PANEL (c): SINGLE-NODE DECOUPLING OF (1,2)
%====================================================
\begin{subfigure}[t]{0.49\textwidth}
\vspace{0pt}
\centering

\begin{tikzpicture}[
    line width=0.8pt,
    hexlabel/.style={
        font=\small,
        inner sep=1.5pt
    },
    blackvertex/.style={
        circle,
        draw=black,
        fill=black,
        minimum size=3.2pt,
        inner sep=0pt
    },
    whitevertex/.style={
        circle,
        draw=black,
        fill=white,
        minimum size=3.2pt,
        inner sep=0pt
    },
    unitcell/.style={
        draw=red,
        densely dashed,
        line width=1.1pt
    }
]

%----------------------------------------------------
% Geometric parameters (same lattice as panel (a))
%----------------------------------------------------

\pgfmathsetmacro{\s}{0.72}
\pgfmathsetmacro{\dx}{sqrt(3)*\s}
\pgfmathsetmacro{\dy}{1.5*\s}

% Width of the collapsing strips (w = \dx reproduces panel (a))
\pgfmathsetmacro{\w}{0.36}
% Half-width and half-length of a strip face
\pgfmathsetmacro{\h}{0.5*\w}
\pgfmathsetmacro{\L}{\s-\w/(2*sqrt(3))}
% Circumradius of the grown (1,2) faces
\pgfmathsetmacro{\R}{2*\s-\w/sqrt(3)}

%----------------------------------------------------
% Fixed bounding box (same as panel (a))
%----------------------------------------------------

\path[use as bounding box]
    (-1.6,{-2*\dy-0.1})
    rectangle
    ({4*\dx+0.4},{\dy+0.1});

\begin{scope}
% Top and bottom cuts pass through the centres of the
% first and last visible rows of faces in panel (a)
\clip (-1.4,{-2*\dy}) rectangle ({4*\dx+0.2},{\dy});

\def\none{none}
\foreach \j in {-2,...,4}{
    \foreach \i in {-4,...,7}{
        \pgfmathtruncatemacro{\pari}{mod(\i+10,2)}
        \pgfmathtruncatemacro{\parj}{mod(\j+10,2)}
        \pgfmathsetmacro{\x}{(\i+0.5*\j)*\dx}
        \pgfmathsetmacro{\y}{-\j*\dy}
        \ifnum\pari=1 \ifnum\parj=1
            \def\ang{30}\def\col{white}% (1,1)
        \else
            \def\ang{none}% (1,2): drawn below
        \fi\else \ifnum\parj=1
            \def\ang{150}\def\col{red!15}% (2,1)
        \else
            \def\ang{90}\def\col{blue!15}% (2,2)
        \fi\fi
        \ifx\ang\none\else
        \begin{scope}[shift={(\x,\y)},rotate=\ang]
            \filldraw[fill=\col,draw=black]
                (\s,0)   --
                (\L,\h)  --
                (-\L,\h) --
                (-\s,0)  --
                (-\L,-\h)--
                (\L,-\h) --
                cycle;
        \end{scope}
        \fi
    }
}

%----------------------------------------------------
% Grown (1,2) faces and bipartite vertices
%----------------------------------------------------

\foreach \j in {-2,0,2,4}{
    \foreach \i in {-5,-3,...,7}{
        \pgfmathsetmacro{\x}{(\i+0.5*\j)*\dx}
        \pgfmathsetmacro{\y}{-\j*\dy}
        \begin{scope}[shift={(\x,\y)}]
            \filldraw[fill=yellow!15,draw=black]
                (90:\R)   --
                (30:\R)   --
                (-30:\R)  --
                (-90:\R)  --
                (-150:\R) --
                (150:\R)  --
                cycle;

            % Corners of the (1,2) face
            \node[blackvertex] at (90:\R) {};
            \node[blackvertex] at (-30:\R) {};
            \node[blackvertex] at (-150:\R) {};
            \node[whitevertex] at (30:\R) {};
            \node[whitevertex] at (-90:\R) {};
            \node[whitevertex] at (150:\R) {};

            % Trivalent junctions of the collapsed faces
            \node[whitevertex] at (90:{2*\s}) {};
            \node[whitevertex] at (-30:{2*\s}) {};
            \node[whitevertex] at (-150:{2*\s}) {};
            \node[blackvertex] at (30:{2*\s}) {};
            \node[blackvertex] at (-90:{2*\s}) {};
            \node[blackvertex] at (150:{2*\s}) {};
        \end{scope}
    }
}

\end{scope}

% Label on the grown (1,2) face in the unit cell
\node[hexlabel] at ({\dx},0) {$(1,2)$};

%----------------------------------------------------
% Unit cell (same as panel (a))
%----------------------------------------------------

\coordinate (ucBL) at ({\dx},{-2*\s});
\coordinate (ucTL) at (0,{\s});
\coordinate (ucTR) at ({2*\dx},{\s});
\coordinate (ucBR) at ({3*\dx},{-2*\s});

\draw[unitcell]
    (ucBL) -- (ucTL) -- (ucTR) -- (ucBR) -- cycle;

\end{tikzpicture}

\caption{}
\label{fig:brane-tiling-one-node_Z2Z2}
\end{subfigure}
\caption{
Brane tilings for the \(\mathbb{Z}_2\times \mathbb{Z}_2\) orbifold theory.
(a) At the orbifold point. The dashed
parallelogram marks a sample unit cell representing the T-duality torus. Splitting the lattice into strips along each of the three principal directions, we see that each pairing of gauge couplings can be scaled relative to its complement. This allows for three separate two-node decoupling limits of the form demonstrated in 
(b) for the gauge groups $(1,2)$ and $(2,1)$. 
(c) Example of a single-node decoupling limit: the $(1,2)$ face grows to fill the torus, while $(1,1)$, $(2,1)$ and $(2,2)$ collapse onto the three edge directions of a hexagonal network, meeting at trivalent junctions.
\label{fig:brane-tiling-and-decoupling_Z2Z2}}
\end{figure}

 For other decoupling limits, such as the one-node limit of Figure~\ref{Fig:Z2Z2Decoupling}, we must rely on more general constructions,
such as limits of the brane tilings of
\cite{Hanany:2005ve,Franco:2005rj,Feng:2005gw,Kennaway:2007tq} outlined in
\textbf{Part~I}~\cite{Mantegazza:2026rni}. In the tiling, the decoupled D5 face grows to fill the torus while the remaining faces collapse onto a hexagonal network of NS5 branes  as shown in Figure~\ref{fig:brane-tiling-one-node_Z2Z2}.
The collapse is reminiscent of the CHS limit, but no circle decompactifies and no factor of the target space trivialises, so we do not expect a non-critical string here. Since the backreacted geometry of such tilings is not known, we do not attempt a more precise construction in this paper.

\subsection{BPS spectrum in the decoupling limit and its holographic implications}

We have now discussed some possible brane and coset-space string constructions for dual backgrounds of orbifold quiver gauge theories after decoupling limits have been taken. However, we have not actually introduced the large-$N$ stacks of D-branes that generate the $AdS_5$ geometry, which is an important open problem going beyond the scope of this paper. Nevertheless, we may learn some first lessons about the AdS-dual geometry of the remainder theory by analysing the BPS spectrum in the decoupling limit. 

As we already discussed in Section \ref{subsec:Dec_Extra} for the example of the $\mathbb{Z}_4$ orbifold (and similarly for the two-node decoupling of $\mathbb{Z}_2\times \mathbb{Z}_2$) there is an exponentially degenerate tower of extra BPS states appearing for $\kappa\to 0$. This suggests that a tower of string modes, which would naively sit at the string scale, becomes light and remains at the AdS scale $M_{AdS}$, where they form the extra tower of BPS states \cite{Mantegazza:2026spd}. In turn this behaviour is indicative of an intrinsically stringy geometry in at least some part of the dual space. The dual theory should therefore require a description as string sigma model. 

We can furthermore investigate the untwisted spectrum as we did at the orbifold point in \textbf{Part I} \cite{Mantegazza:2026rni}. We may repeat this exercise at the decoupling point and find that only states with towers of $Z$-fields survive the decoupling limit, generating the PE-part of the index \eqref{Eq:IndexZ4Dec}. We list the remaining BPS states in Table \ref{Tab:Decoupled_Untwisted_States}.
\begin{table}
\begin{centering}
\begin{tabular}{c|c}
 Multiplet & Remaining operator \\
\hline
$\bar{\Bm}_{\frac{4p}{3}(0,0)}$ & $\Tr_1 [ Z^{2p}]\,,\,\, p\geq1 $\\
$\hat{\Cm}_{(0,0)}$ & $\Tr_1 [ \mathcal{M}_{b-q} ]  $
\\
$\hat{\Cm}_{(0,0)}$ & $\Tr_1 [ \mathcal{M}_{c-q} ]  $\\

$\bar{\Cm}_{\frac{4p}{3}(0,0)}$ & $\Tr_1 [ \Mm_q Z^{2p}] + \text{perms}\,, \,\, p \geq 0$
\\
$\bar{\Cm}_{\frac{4p}{3}(\frac{1}{2},\frac{1}{2})}$ & $\Tr_1 [ \mathcal{J}_r Z^{2p}] + \dots \,, \,\, p \geq 0$
\end{tabular}
\par\end{centering}
\caption{\label{Tab:Decoupled_Untwisted_States} Superconformal BPS primary operators built from scalar components in the remainder theory of the $\mathbb{Z}_4$ quiver gauge theory after taking the decoupling limit. We can compare this spectrum to the orbifold theory discussed in \textbf{Part I} \cite{Mantegazza:2026rni} and observe that the number of BPS states constructed from scalar components has been reduced to essentially towers of $Z$-fields with decorations by the remaining $\text{U}(1)_q$-current and stress-tensor multiplets. The other two current multiplets descending from $\Mm_{b-q}$ and $\Mm_{c-q}$ are expected from the discussion in Appendix \ref{App:decoupled} and come without $Z$-towers. This spectrum arises from a decomposition of the $\mathcal{N}=2$ BPS spectrum described in \cite{Gadde:2009dj}, where $\mathcal{M}_q$ and $\Jm_r$ descend from the same $\mathcal{N}=2$ stress-tensor multiplet $\hat{\Cm}_{0(0,0)}$.}
\end{table}

The reduction of scalar BPS towers can be attributed to a loss of dimensionality in the compact part of the dual theory. Interpreted as KK-spectrum, the $Z$-towers suggest the appearance of a single $\text{U}(1)$ isometry so a natural Ansatz is an $AdS_5\times S^1\times \mathcal{M}$ background \cite{Klebanov:2004ya}. In fact, the towers in Table \ref{Tab:Decoupled_Untwisted_States} and their supersymmetry descendants can be put in one-to-one correspondence with KK-modes of an effective 6d $\mathcal{N}=(2,0)$ supergravity theory on $AdS_5\times S^1$ which survive an additional orbifold projection. Upon reduction to 5d $\mathcal{N}=2$ supergravity\footnote{5d $\mathcal{N}=2$ theories have eight supercharges, which on the boundary of $AdS_5$ become four regular and four superconformal supercharges as appropriate for a 4d $\mathcal{N}=1$ SCFT.} we may decompose the 6d $\mathcal{N}=(2,0)$ supergravity multiplet into one supergravity, two gravitino and one vector multiplet as well as their respective KK modes \cite{Altendorfer:1999st}, e.g.
\begin{equation}
   \Gm_{6d}^{\mathcal{N}=(2,0)}\big\vert_{p=0}\quad\to\quad \Gm_{5d}^{\mathcal{N}=4} = \Gm_{5d}^{\mathcal{N}=2}\oplus \,\cancel{2\times\Psi_{5d}^{\mathcal{N}=2}}\oplus \Vm_{5d}^{\mathcal{N}=2}\,.
\end{equation}
The orbifold projects out the gravitino multiplets, but the other two precisely correspond to the $\bar{\Cm}_{\frac{4p}{3}(\frac{1}{2},\frac{1}{2})}$ and $\bar{\Cm}_{\frac{4p}{3}(0,0)}$ multiplets in Table \ref{Tab:Decoupled_Untwisted_States}, where $p$ accounts for the KK-level. 
Similarly, the $\bar{\Bm}_{\frac{4p}{3}(0,0)}$ multiplets arise from the decomposition of a 6d $\mathcal{N}=(2,0)$ tensor multiplet, which at the lowest level generates a 5d $\mathcal{N}=2$ hypermultiplet
\begin{equation}
    \Tm_{6d}^{\mathcal{N}=(2,0)}\big\vert_{p=1}\quad\to\quad \Vm_{5d}^{\mathcal{N}=4} = \cancel{\Vm_{5d}^{\mathcal{N}=2}}\oplus \Hm_{5d}^{\mathcal{N}=2}\,.
\end{equation}
The remaining two $\hat{\Cm}_{(0,0)}$ are additional flavour current multiplets which arise as $\mathcal{N}=1$ analogues of $\mathcal{M}_3$ in \cite{Gadde:2009dj}. 

 The geometry of $\mathcal{M}$ in $AdS_5\times S^1\times \mathcal{M}$ remains to be determined from the backreaction of the coset space \eqref{eq: noncrit}, once D3-brane stacks are introduced at the tip of the cigar and flavour D5 branes wrapping the length of the cigar are included. In \cite{Gadde:2009dj}, the same reasoning was applied to $\mathcal{N}=2$ SCQCD as decoupling limit of the $\mathbb{Z}_2$ orbifold theory, where the stringy geometry was captured by the same Kazama--Suzuki coset space without the additional orbifold action. In fact, the scalar BPS spectrum in Table \ref{Tab:Decoupled_Untwisted_States} is just the $\mathcal{N}=1$ orbifold projection of the ``naive'' $\mathcal{N}=2$ spectrum discussed in \cite{Gadde:2009dj,Mantegazza:2026spd}. Furthermore the extra state \eqref{eq:extra} is structurally very similar to the first extra state found for the $\mathcal{N}=2$ $\mathbb{Z}_2$ orbifold in \cite{Mantegazza:2026spd}. The spectrum thus reinforces the proposal that a non-critical string construction arising from the coset \eqref{eq: noncrit} at $k=2$ should indeed be the correct gravity dual. 

 The one-node decoupling limit of the $\mathbb{Z}_2\times\mathbb{Z}_2$ theory
behaves differently. There the full mesonic chiral ring survives, and with it
all six inherited scalar towers, charged under both mesonic $\mathrm{U}(1)$s and
$\mathrm{U}(1)_r$. Read as a Kaluza--Klein spectrum, this points to a background
whose compact part retains the full $\mathrm{U}(1)^3$ isometry, i.e.\ a
ten-dimensional target space with no shrinking compact direction, rather than
the reduced $AdS_5\times S^1\times\mathcal M$ structure of the two-node limit.
The spectrum is nevertheless not that of supergravity on such a background:
half of the spinor towers, which sat in the same multiplets of the parent
theory as the scalar towers, are lifted, and an exponentially degenerate tower
of extra protected states appears. We therefore expect a ten-dimensional
geometry coupled to stringy degrees of freedom that remain at the AdS scale.
Constructing this background is a hard problem that we leave for future work.

\paragraph{String interpretation of the extra states}
\begin{table}[t]
\centering
\small
\renewcommand{\arraystretch}{1.35}
\setlength{\aboverulesep}{0pt}
\setlength{\belowrulesep}{0pt}
\begin{tabular}{@{}>{\centering\arraybackslash}p{0.45\textwidth}|>{\centering\arraybackslash}p{0.45\textwidth}@{}}
\toprule
\textbf{Field theory picture} & \textbf{String picture} \\
\midrule
\multicolumn{2}{@{}c@{}}{\textit{Building blocks}} \\
\cmidrule{1-2}
letters of the interacting node & string bits on the colour branes \\
quarks $Q,\bar Q$ & strings stretched between colour and flavour branes \\
free letters $F_i$ & bits on the flavour branes, with tensionless bonds at $\kappa=0$ \\
segments $M_i=\bar Q(\cdots)Q$ & open strings with both ends on the flavour branes \\
\midrule
\multicolumn{2}{@{}c@{}}{\textit{Operators}} \\
\cmidrule{1-2}
class~I & closed tensionless strings (higher-spin sector) \\
class~II & closed strings of the interacting sector, connecting to the flavour branes only at quark pairs $Q\bar Q$ \\
class~III& open strings glued by free bits with tensionless bonds \\
\bottomrule
\end{tabular}
\caption{Heuristic string interpretation of the $\Nm=2$ decoupling limit in the Hanany--Witten picture. The flavour branes are the branes of the decoupling node, and the strength of the bond between neighbouring bits is set by the coupling of the gauge group of their shared index.}
\label{Tab:string_Extra_dictionary}
\end{table}

Apart from the PE-part of the BPS spectrum we also found an exponentially degenerate tower of extra states. The protection mechanism was outlined in Section \ref{subsec:Dec_Extra} and the string-theory interpretation of these states is summarised in Table \ref{Tab:string_Extra_dictionary}. Since the $\Nm=1$ decoupling behaviour is fairly similar to $\Nm=2$, we can use the slightly simpler notation of the $\Nm=2$ case. Viewing single-trace operators as closed strings whose bits are the letters, the bonds attached to free letters $F_i$ become tensionless at $\check{g}=0$, since their tension is set by the coupling of the decoupling node. A class III operator is then a closed string made of open strings, the segments $M_i$, with both ends on the flavour branes, glued by free bits that transmit no interaction, so that its energy is simply the sum of the energies of its pieces. When each open string is in a BPS state, the simplest being the massless flavour multiplet dual to the moment map $\bar Q Q$, the whole configuration is BPS and its dimension sits exactly at the unitarity bound, where a long multiplet can split into short ones. For $\check{g}\neq0$ the bonds of the free bits acquire tension, the pieces start to interact and the state acquires an anomalous dimension, so that it must belong to a long multiplet. Its partner in this multiplet is obtained with the $\mathcal O(\check{g})$ part of the supercharges, which replaces free bits $F_i$ by short open strings $\bar QQ$, leaving the flavour branes, crossing into the colour region and coming back. As a result, closed strings made only of interacting fields, i.e.\ class~II operators, can sit in the same long multiplet. We therefore find multiplets with both class~II and class~III operators, whose dimensions are locked, and at $\check{g}=0$ neither depends on the coupling of the interacting theory. These closed strings therefore remain at the AdS scale even when the interacting sector is strongly coupled. This provides a natural interpretation for the light string sector proposed in \cite{Gadde:2009dj}.

\section{Conclusion}\label{Sec:Conclusion}

In this paper we have studied special loci on the conformal manifolds of $\mathcal{N}=1$ superconformal quiver gauge theories where the BPS spectrum is enhanced. As tabulated in \eqref{tab:review-special-loci}, we distinguish two types of special loci, partial decoupling limits at infinite distance which feature an exponentially degenerate tower of extra BPS states and symmetry-enhancement points at finite distance with polynomially degenerate towers of additional BPS states. These behaviours are in structural agreement with predictions from the CFT Distance and Emergent String Conjectures \cite{Perlmutter:2020buo,Lee:2019wij}. We have analysed the special loci explicitly for two prototypical examples, the $\mathbb{Z}_4$ and $\mathbb{Z}_2\times \mathbb{Z}_2$ quiver gauge theories:

In both theories we could decouple a maximum of two gauge nodes resulting in the same remainder quiver shown in Figure \ref{Fig:Z4Decoupling}. This limit is similar to the decoupling limit of the $\mathcal{N}=2$ $\mathbb{Z}_2$ quiver to $\mathcal{N}=2$ SCQCD \cite{Gadde:2009dj,Mantegazza:2026spd}
 and indeed we have found strong evidence for a dual description in terms of a non-critical string that descends from the $\mathcal{N}=2$ case by orbifolding. 

 In the $\mathbb{Z}_4$ theory we have found that the submanifold at $h=0$ spanned by only the gauge-coupling deformations exhibits a global $\text{SU}(2)$ enhancement which results in towers of additional BPS states built on top of the associated current multiplet. This additional symmetry is present at the orbifold point and its breakdown for $h>0$ may be interpreted as a loss of isometries in the dual string background, once the five-sphere is deformed \cite{Benvenuti:2005wi,Lunin:2005jy,Butti:2007aq,Bashmakov:2016uqk}.  At large values of $h$ we have found additional $\text{U}(1)$ symmetry-enhancement loci, which indicate that the dual strongly deformed string background displays emergent isometries. This limit is somewhat reminiscent of the fishnet limit of $\mathcal{N}=4$ SYM \cite{Gurdogan:2015csr}, albeit still unitary in nature. It would be interesting to investigate whether the techniques developed in~\cite{Ashmore:2016oug,Ashmore:2021mao} could be employed to construct the corresponding supergravity backgrounds and determine how the additional Abelian symmetries can be matched to isometries thereof. 
 In the $\mathbb{Z}_2\times\mathbb{Z}_2$ theory, the mixed gauge anomaly constraints prevent a similar enhancement of the Abelian flavour symmetry when superpotential couplings vanish at fixed non-zero gauge couplings.

 The $\mathbb{Z}_2\times\mathbb{Z}_2$ theory also has single-node decoupling limits
at infinite distance (see Figure~\ref{Fig:Z2Z2SingleDecoupling}). They again produce an exponentially degenerate tower of extra BPS states, but, unlike the two-node limit, they preserve the full tower of inherited scalar chiral primaries. This suggests a dual description in terms of a ten-dimensional target space coupled to stringy degrees of freedom, rather than a non-critical string. A proper study of these backgrounds is an interesting challenge which we leave for future
research.

 We expect our findings to generalise more broadly to the Abelian $\mathcal{N}=1$ orbifold families discussed in \textbf{Part I} \cite{Mantegazza:2026rni}. The more gauge nodes are available, the more partial decoupling limits may be investigated, most of which will require sophisticated dual descriptions such as the backreacted limits of brane-tiling constructions. However, we expect the spectral dynamics to follow essentially the same patterns observed in our two examples, in particular the way extra towers of BPS states emerge at special loci. The tools introduced in \textbf{Part I} \cite{Mantegazza:2026rni} make such analyses feasible. It would furthermore be interesting to extend our analysis to more complicated SCFTs, such as non-Abelian orbifolds~\cite{Lawrence:1998ja,Fang:2023wxa} and non-Lagrangian theories, including theories of class~$\mathcal{S}$, whose infinite-distance limits have already attracted considerable attention in the context of the CFT Distance Conjecture~\cite{Perlmutter:2020buo,Baume:2020dqd,Fenati:2026hkn,Grimm:2026tiz}. Some of the tools employed here, in particular the superconformal index, remain available even in the absence of a known Lagrangian description~\cite{Gaiotto:2012xa,Beem:2012yn,Gadde:2010te,Gadde:2011ik}, making an investigation of the accompanying BPS spectrum particularly promising.

 Another interesting open question concerns the global geometry of the conformal manifold, which we only studied in the perturbative regime. Although integrability techniques can in principle determine the spectrum of orbifold theories at finite coupling (see \cite{Beisert:2010jr} for a general review and \cite{Skrzypek:2022cgg} for one in the orbifold context), the spectral problem after marginal deformation is currently only accessible at one loop\footnote{with the exception of the three-oop SU(3) scalar subsector \cite{Pomoni:2011jj} as well as the SU(2, 1|2) subsector \cite{Pomoni:2013poa}.} \cite{Pomoni:2019oib,Pomoni:2021pbj,Bozkurt:2024tpz,Bertle:2024djm,Bozkurt:2025exl,Bath:2026yeu,Klabbers:2026pld}. Progress in this direction may allow us one day to probe the strong-coupling regime. A perhaps equally promising approach would be to develop the string-side understanding of marginal deformations further and investigate the strong-coupling regime from that angle. A further avenue worth exploring is whether the $tt^*$ equations of four-dimensional $\mathcal{N}=2$ SCFTs~\cite{Papadodimas:2009eu,Baggio:2014ioa} admit a generalisation to $\mathcal{N}=1$ theories, as discussed in~\cite{Niarchos:2021iax}, which could provide non-perturbative constraints on the geometry of their conformal manifolds. Progress along any of these lines could ultimately bring us closer to proving the remaining implication of the CFT Distance Conjecture, namely that higher-spin symmetry emerges in every infinite-distance limit on a conformal manifold.\footnote{An intriguing puzzle in this regard arises in the context of $3$d $\Nm=2$ $S$-fold SCFTs, whose conformal manifolds were investigated holographically in~\cite{Bobev:2021yya,Bobev:2023bxs}. The authors identified an apparent infinite-distance limit in which the supergravity spectrum shows no evidence of the expected higher-spin enhancement. While this observation alone does not constitute a counterexample to the conjecture, as the corresponding tower of higher-spin states could arise from string or D-brane excitations, it certainly warrants further investigation.}

A long-standing goal, pursued with many different tools, is to understand
$\mathcal{N}=1$ SQCD in the Seiberg conformal window~\cite{Seiberg:1994pq,Intriligator:1995au}.
One of these approaches is holographic: non-critical string duals have been proposed in
terms of $AdS_5\times S^1$ backgrounds of six-dimensional non-critical superstrings
\cite{Polyakov:2004br,Klebanov:2004ya} and in terms of D-branes in
$\mathbb{R}^{1,3}\times\text{SL}(2)_1/\text{U}(1)$
\cite{Fotopoulos:2005cn,Ashok:2005py,Bigazzi:2005md,Murthy:2006xt}. The interacting fixed
points of SQCD are, however, of a qualitatively different nature from the theories studied here: generically they are isolated, strongly coupled SCFTs without exactly marginal couplings,\footnote{For the specific value of $N_f=2N_c$ a quartic superpotential deformation is exactly marginal \cite{Leigh:1995ep}.} and hence without a conformal manifold along which infinite-distance limits could be explored.
In this sense $\mathcal{N}=1$ SQCD belongs to a different universality class. Indeed, as
shown in Appendix~\ref{App:decoupled}, the decoupling limits considered here reach SQCD
only at the free upper edge of the conformal window, $N_f=3N$, and connecting to the
interacting fixed points requires leaving the conformal manifold, for instance by
Higgsing, which can be studied through the residue of the superconformal index at the
baryonic pole~\cite{Gaiotto:2012xa,Rastelli:2016tbz}. The two-node decoupling limits of this paper are instead much closer to the $\mathcal{N}=2$ decoupling limit leading to $\mathcal{N}=2$ SCQCD~\cite{Gadde:2009dj,Mantegazza:2026spd}: the remainder theory displays the same Hagedorn growth of its protected spectrum (Figure~\ref{Fig:Decoupled_Index}), and its proposed non-critical dual descends from that of $\mathcal{N}=2$ SCQCD by an orbifold projection. It would be interesting to understand whether this agreement can be traced back to the same mechanisms underlying the universality classes of tensionless string limits identified in~\cite{Calderon-Infante:2024oed,Calderon-Infante:2026rkj,Baume:2026svx,Calderon-Infante:2026zmd}. The one-node decoupling limits appear to define yet another class, in which a ten-dimensional geometry is coupled to stringy degrees of freedom. Comparing the protected spectra across these classes, and understanding whether and how they are connected, is a direction we plan to pursue in the near future.

Finally, one may ask what survives of this picture once supersymmetry is broken
completely. In non-supersymmetric orbifolds of $\mathcal{N}=4$ SYM the single-trace
beta functions still vanish in the planar limit, but conformality is generically broken
 at the double-trace level: double-trace couplings run and flow to complex fixed
points, signalling an instability that is mirrored holographically by tachyons in the
twisted sectors of the dual string background
\cite{Klebanov:1998yya,Dymarsky:2005uh,Pomoni:2009joh,Skrzypek:2021eue}. This is not a
technical obstacle but a genuine physical one: the conformal vacuum is not the true ground
state, and a meaningful analysis would first have to identify the stable vacuum, follow
the flow there, and only then study the structure of the theory around it. To our
knowledge, the only known exception among such daughters of $\mathcal{N}=4$ SYM is the
orientifold daughter of \cite{Armoni:2004ub}, which was argued not to suffer from double-trace running and to be planar-equivalent to a subsector of $\mathcal{N}=4$ SYM~\cite{Armoni:2007jt,Liendo:2011da}. It would be the natural setting in which to extend the present analysis beyond supersymmetry, using the recombination rules of the conformal algebra
\cite{Minwalla:1997ka,Maldacena:2012sf,Rychkov:2015naa} in place of their superconformal
counterparts.

\paragraph{Acknowledgments} 
We are grateful to Florent Baume, Nikolay P. Bobev, Pieter Bomans, José Calderón Infante, Jonathan J. Heckman, Joseph A. Minahan, Eric Perlmutter, Leonardo Rastelli, Shlomo Razamat and Irene Valenzuela for valuable discussions on this work. EP is supported by ERC-2021-CoG - BrokenSymmetries 101044226. 
TW is supported in part by Deutsche Forschungsgemeinschaft through a German-Israeli Project Cooperation (DIP) grant ``Holography and the Swampland''.
This work is funded in part by Deutsche Forschungsgemeinschaft under Germany’s Excellence Strategy – EXC 2121 Quantum Universe – 390833306 and by Deutsche Forschungsgemeinschaft under SFB 1624 – ``Higher structures, moduli spaces and integrability'' – 506632645. 

\appendix

\section{Shortening and recombination of superconformal multiplets}
\label{App:SCA}

Throughout the paper we repeatedly used the representation theory of the superconformal algebra in four-dimensional $\mathcal{N}=1$ and $\mathcal{N}=2$ theories. We review it following Appendix~A of \textbf{Part~I}~\cite{Mantegazza:2026rni}, from which we reproduce the tables and recombination rules.

\subsection[Representation theory of 4d \texorpdfstring{$\mathcal{N}=1$}{N=1} superconformal algebra]{Representation theory of 4d $\bm{\mathcal{N}=1}$ superconformal algebra}
\label{App:N1Reps}

For $4$d $\mathcal{N}=1$ theories we follow the Dolan--Osborn (DO) conventions of~\cite{Rastelli:2016tbz, Bourton:2020rfo}. Acting with the four Poincar\'e supercharges $\Qm$ and $\tilde \Qm$ generates the descendants of a superconformal primary, which is itself annihilated by all the conformal supercharges $\Sm$ and $\tilde \Sm$. We denote a long multiplet by $\Am^{\Delta}_{r(j_1,j_2)}$, or equivalently by $L\bar{L}[2j_1,2j_2]^{(r)}_{\Delta}$ in the notation of C\'ordova, Dumitrescu and Intriligator (CDI)~\cite{Cordova:2016emh}.

A multiplet shortens when one of its descendants becomes null. This happens, for instance, if a Poincar\'e supercharge $\Qm$ or a linear combination of supercharges annihilates the primary. Since shortening fixes the dimension of the primary in terms of its other quantum numbers, the dimensions of all states in the multiplet are protected whenever recombination is forbidden.

We collect the possible shortenings in Table~\ref{Tab:shortening}, including cases where multiple shortening conditions are satisfied simultaneously. In our notation, $\Xm_{r(j_1, j_2)}$ denotes a multiplet whose primary obeys the shortening condition $\Xm$, carries $\text{U}(1)_r$ charge $r$ and Lorentz spins $(j_1,j_2)$.

\begin{table}
\begin{centering}
\setlength{\tabcolsep}{4pt} 
\renewcommand{\arraystretch}{1.3} 
\resizebox{\textwidth}{!}{
\begin{tabular}{|c|l|l|l|l|}
\hline 
CDI & Null states & \multicolumn{2}{|c|}{Shortening Conditions} & DO \tabularnewline
\hline
\hline 
$B_1 \bar{L}[0,2j_2]^{(r)}_{\Delta}$ & $[1,2j_2]^{(r-1)}_{\Delta + \frac{1}{2}}$ & $j_1=0, r < -\frac{2}{3}(j_2 +1)$ & $\Delta=-\frac{3}{2}r$ & $\Bm_{r(0,j_2)}$\tabularnewline
\hline 
$L \bar{B}_1[2j_1,0]^{(r)}_{\Delta}$ & $[2j_1,1]^{(r+1)}_{\Delta + \frac{1}{2}}$ & $j_2=0, r > \frac{2}{3}(j_1+1)$ & $\Delta=\frac{3}{2}r$ & $\bar{\Bm}_{r(j_1,0)}$\tabularnewline
\hline 
$B_1 \bar{B}_1[0,0]^{(r)}_{\Delta}$ & $[1,0]^{(r-1)}_{\Delta + \frac{1}{2}}, [0,1]^{(r+1)}_{\Delta + \frac{1}{2}}$ & $r=0$, $j_1,j_2=0$ & $\Delta=0$ & $\hat{\Bm}$\tabularnewline
\hline
\hline 
$A_{1} \bar{L}[2j_1,2j_2]^{(r)}_{\Delta}$ & $[2j_1-1,2j_2]^{(r-1)}_{\Delta + \frac{1}{2}}$& $r<\frac{2}{3}(j_1-j_2)$ & $\Delta=2+2j_1-\frac{3}{2}r$ & $\Cm_{r(j_1,j_2)}$\tabularnewline
$A_{2} \bar{L}[0,2j_2]^{(r)}_{\Delta}$ & $[0,2j_2]^{(r-2)}_{\Delta + 1}$& $r<-\frac{2}{3}j_2, j_1=0$ & $\Delta=2-\frac{3}{2}r$ & $\Cm_{r(0,j_2)}$\tabularnewline
\hline 
$L \bar{A}_{1}[2j_1,2j_2]^{(r)}_{\Delta}$ &  $[2j_1, 2j_2-1]^{(r+1)}_{\Delta + \frac{1}{2}}$ & $r>\frac{2}{3}(j_1-j_2)$ & $\Delta=2+2j_2+\frac{3}{2}r$ & $\bar\Cm_{r(j_1,j_2)}$\tabularnewline
$L \bar{A}_{2}[2j_1,0]^{(r)}_{\Delta}$ &  $[2j_1,0]^{(r+2)}_{\Delta + 1}$ & $r>\frac{2}{3}j_1, j_2=0$ & $\Delta=2+\frac{3}{2}r$ & $\bar\Cm_{r(j_1,0)}$\tabularnewline
\hline 
$A_{1} \bar{A}_{1}[2j_1,2j_2]^{(r)}_{\Delta}$ & $[2j_1-1,2j_2]^{(r-1)}_{\Delta + \frac{1}{2}}, [2j_1, 2j_2-1]^{(r+1)}_{\Delta + \frac{1}{2}}$ & $r=\frac{2}{3}(j_1-j_2)$ & $\Delta=2+j_1+j_2$ & $\hat{\Cm}_{(j_1,j_2)}$\tabularnewline
$A_{1} \bar{A}_{2}[2j_1,0]^{(r)}_{\Delta}$ & $[2j_1-1,0]^{(r-1)}_{\Delta + \frac{1}{2}}, [2j_1, 0]^{(r+2)}_{\Delta + 1}$ & $r=\frac{2}{3}j_1 , j_2=0$ & $\Delta=2+j_1$ & $\hat{\Cm}_{(j_1,0)}$\tabularnewline
$A_{2} \bar{A}_{1}[0,2j_2]^{(r)}_{\Delta}$ & $[0,2j_2]^{(r-2)}_{\Delta + 1}, [0, 2j_2-1]^{(r+1)}_{\Delta + \frac{1}{2}}$ & $r=-\frac{2}{3}j_2, j_1=0$ & $\Delta=2+j_2$ & $\hat{\Cm}_{(0,j_2)}$\tabularnewline
$A_{2} \bar{A}_{2}[0,0]^{(r)}_{\Delta}$ & $[0,0]^{(r-2)}_{\Delta + 1}, [0, 0]^{(r+2)}_{\Delta + 1}$ & $r=j_1=j_2=0$ & $\Delta=2$ & $\hat{\Cm}_{(0,0)}$\tabularnewline
\hline 
\hline 
$B_1 \bar{A}_{1}[0,2j_2]^{(r)}_{\Delta}$ & $[1,2j_2]^{(r-1)}_{\Delta + \frac{1}{2}},[0, 2j_2-1]^{(r+1)}_{\Delta + \frac{1}{2}}$ & $r=-\frac{2}{3}(j_2+1)$ & $\Delta=1+j_2$ & $\mathcal{D}_{(0,j_2)}$\tabularnewline
$B_1 \bar{A}_{2}[0,0]^{(r)}_{\Delta}$ & $[1,0]^{(r-1)}_{\Delta + \frac{1}{2}},[0, 0]^{(r+2)}_{\Delta + 1}$ & $r=-\frac{2}{3}$ & $\Delta=1$ & $\mathcal{D}_{(0,0)}$\tabularnewline
\hline 
$A_{1}\bar{B}_1[2j_1,0]^{(r)}_{\Delta}$ & $[2j_1-1,0]^{(r-1)}_{\Delta + \frac{1}{2}},[2j_1,1]^{(r+1)}_{\Delta + \frac{1}{2}}$ & $r=\frac{2}{3}(j_1+1)$ & $\Delta=1+j_1$ & $\bar{\mathcal{D}}_{(j_1,0)}$\tabularnewline
$A_{2}\bar{B}_1[0,0]^{(r)}_{\Delta}$ & $[0,1]^{(r+1)}_{\Delta + \frac{1}{2}},[0,0]^{(r-2)}_{\Delta + 1}$ & $r=\frac{2}{3}$ & $\Delta=1$ & $\bar{\mathcal{D}}_{(0,0)}$\tabularnewline
\hline 
\end{tabular}
}
\par\end{centering}
\caption{\label{Tab:shortening}Short multiplets of the four-dimensional $\Nm=1$ algebra in CDI and DO notation. The middle columns give the null states and the constraints on the primary.}
\end{table}

When a long multiplet reaches a unitarity bound, the descendants that become null give rise to additional short multiplets. The possible decompositions are
\begin{align}
    & \Am^{2 + 2j_1-\frac{3}{2}r}_{r <\frac{2}{3}(j_1-j_2), (j_1,j_2)} \simeq \Cm_{r (j_1,j_2)} \oplus \Cm_{r-1 (j_1-\frac{1}{2}, j_2)}\,,
    \label{Eq:RecN11}\\
    & \Am^{2 + 2j_2+\frac{3}{2}r}_{r >\frac{2}{3}(j_1-j_2), (j_1,j_2)} \simeq \bar{\Cm}_{r (j_1,j_2)} \oplus  \bar{\Cm}_{r+1 (j_1, j_2-\frac{1}{2})} \,,
    \label{Eq:RecN12}\\
    & \Am^{2 + j_1+j_2}_{\frac{2}{3}(j_1-j_2), (j_1,j_2)} \simeq \hat{\Cm}_{(j_1,j_2)} \oplus  \Cm_{\frac{2}{3}(j_1-j_2)-1, (j_1-\frac{1}{2},j_2)} \oplus \bar{\Cm}_{\frac{2}{3}(j_1-j_2)+1, (j_1, j_2-\frac{1}{2})}\, ,
    \label{Eq:RecN13}
\end{align}
where a negative spin label is understood through the identifications
\begin{equation}
    \Cm_{r(-\frac{1}{2},j_2)} \simeq \Bm_{r-1(0,j_2)}\,, \quad \bar{\Cm}_{r(j_1,-\frac{1}{2})} \simeq \bar{\Bm}_{r+1(j_1,0)}\,.
\end{equation}
Setting both spins to zero in the last recombination rule, we see that the flavour current multiplet $\hat{\Cm}_{(0,0)}$ is accompanied by marginal-deformation multiplets $\mathcal{B}_{-2(0,0)}
    \oplus
    \bar{\mathcal{B}}_{2(0,0)}$ as in \eqref{eq:review-C00}. 
For the index~\eqref{Eq:Index_Alpha_T}, the contributions of $\hat{\Cm}_{(0,0)}$ and $\bar{\Bm}_{2(0,0)}$ cancel, while $\Bm_{-2(0,0)}$ does not contribute.

Such cancellations follow from the vanishing of the index of a long multiplet. Furthermore there can be multiple multiplets that contribute with the same amount to the index, which we identify in equivalence classes
\begin{equation}
\begin{split}
   & [\tilde{r},j_1]_+= \{\bar{\Cm}_{r(j_1, \frac{\tilde{r}-r}{2})} | \tilde{r}-r \in 2 \mathbb{Z}_{\geq 0} \} \,  \cup \, \{\hat{\Cm}_{(j_1, \frac{3\tilde{r}-2 j_1}{4})} | 3\tilde{r}-2 j_1 \in 4 \mathbb{Z}_{\geq 0} \}\,, \\
   & [\tilde{r},j_1]_-= \{\bar{\Cm}_{r(j_1, \frac{\tilde{r}-r}{2})} | \tilde{r}-r \in -1+2 \mathbb{Z}_{\geq 0} \} \,  \cup \, \{\hat{\Cm}_{(j_1, \frac{3\tilde{r}-2 j_1}{4})} | 3\tilde{r}-2 j_1 \in 2+4 \mathbb{Z}_{\geq 0} \}\,.
\end{split}
\label{Eq:N1_Equivalence_Classes}
\end{equation}
where the two classes contribute with opposite signs to the index
\begin{equation}
    \Im \left ([\tilde r, j_1]_{\pm} \right ) = \mp (-1)^{2 j_1} \frac{t^{\tilde r +2} \chi_{j_1}(x)}{(1-t x)(1-t x^{-1})} \,,
    \label{Eq:I_class}
\end{equation}
where $\chi_{j_1}(x)$ is the character of $SU(2)_{j_1}$ Lorentz representation.
The index thus determines the net degeneracy $\text{ND}[\tilde{r},j_1]$ given by~\cite{Rastelli:2016tbz}
\begin{equation}
    \text{ND}[\tilde{r},j_1]=\#[\tilde{r},j_1]_+ - \#[\tilde{r},j_1]_-\,.
\end{equation}

\subsection[Representation theory of 4d \texorpdfstring{$\mathcal{N}=2$}{N=2}~superconformal algebra]{Representation theory of 4d $\bm{\mathcal{N}=2}$ superconformal algebra}
\label{App:N2Reps}

We now turn to the $4$d $\mathcal{N}=2$ algebra, following Dolan and Osborn~\cite{Dolan:2002zh}. The eight Poincar\'e supercharges $\Qm$ and $\tilde \Qm$ now form doublets under the non-Abelian R-symmetry, while the primary is again annihilated by all the conformal supercharges $\Sm$ and $\tilde \Sm$. We denote a long multiplet by $\Am^{\Delta}_{R,r(j_1,j_2)}$ in DO notation or $L\bar{L}[2j_1,2j_2]^{(2R;-2r)}_{\Delta}$ in CDI notation~\cite{Cordova:2016emh}.

The additional $\text{SU}(2)_R$ enlarges the set of short multiplets. We summarise the classification of~\cite{Dolan:2002zh,Cordova:2016emh} in Table~\ref{Tab:shorteningN2}. The expression $\Xm_{R,r(j_1, j_2)}$ specifies a multiplet with shortening condition $\Xm$, $\text{SU}(2)_R$ spin $R$, $\text{U}(1)_r$ charge $r$ and Lorentz spins $(j_1,j_2)$ on  its primary.

\begin{table}
\begin{centering}
\setlength{\tabcolsep}{4pt} 
\renewcommand{\arraystretch}{1.3} 
\resizebox{\textwidth}{!}{
\begin{tabular}{|c|l|l|l|l|}
\hline 
CDI & Null states & \multicolumn{2}{|c|}{Shortening Conditions} & DO \tabularnewline
\hline
\hline 
$B_1 \bar L[0, 2j_2]^{(2R>0;-2r)}$ & $[1,2j_2]^{2R+1; -2r-1}_{\Delta+ \frac{1}{2}}$ & $j_1=0, r>j_2+1$ & $\Delta=2R+r$ & $\Bm_{R,r(0,j_2)}$\tabularnewline
\hline 
$L \bar B_1 [2j_1, 0]^{(2R>0;-2r)}$ & $[2j_1,1]^{2R+1; -2r+1}_{\Delta+ \frac{1}{2}}$ & $j_2=0, r<-(j_1+1)$ & $\Delta=2R-r$ & $\bar{\Bm}_{R,r(j_1,0)}$\tabularnewline
\hline 
$B_1 \bar L[0, 2j_2]^{(0;-2r)}$ & $[1,2j_2]^{1; -2r-1}_{\Delta+ \frac{1}{2}}$ & $R=0,r>j_2+1$ & $\Delta=r$ & $\Em_{r(0,j_2)}$\tabularnewline
\hline 
$L \bar B_1 [2j_1, 0]^{(0;-2r)}$ & $[2j_1,1]^{1; -2r+1}_{\Delta+ \frac{1}{2}}$ & $R=0, r<-(j_1+1)$ & $\Delta=-r$ & $\bar \Em_{r(j_1,0)}$\tabularnewline
\hline 
$B_1 \bar B_1 [0, 0]^{(2R;0)}$ & $[1,0]^{2R+1; -1}_{\Delta+ \frac{1}{2}}, [0,1]^{2R+1; 1}_{\Delta+ \frac{1}{2}}$ & $r=0$, $j_1,j_2=0$ & $\Delta=2R$ & $\hat{\Bm}_{R}$\tabularnewline
\hline
\hline 
$A_1 \bar L [2j_1, 2j_2]^{(2R,-2r)}$ & $[2j_1-1,2j_2]^{2R+1; -2r-1}_{\Delta+ \frac{1}{2}}$ & $r> j_2-j_1$ & $\Delta=2+2j_1+2R+r$ & $\Cm_{R,r(j_1,j_2)}$\tabularnewline
 $A_2 \bar L [0, 2j_2]^{(2R,-2r)}$ & $[0,2j_2]^{2R+2; -2r-2}_{\Delta+ 1}$  & $r>j_2$& $\Delta=2+2R+r$ & $\Cm_{R,r(0,j_2)}$\tabularnewline
\hline 
$L \bar A_1 [2j_1, 2j_2]^{(2R,-2r)}$ & $[2j_1,2j_2-1]^{2R+1; -2r+1}_{\Delta+ \frac{1}{2}}$ & $r< j_2 -j_1$& $\Delta=2+2j_2+2R-r$ & $\bar\Cm_{R,r(j_1,j_2)}$\tabularnewline
$L \bar A_2 [2j_1, 0]^{(2R,-2r)}$ & $[2j_1,0]^{2R+2; -2r+2}_{\Delta+ 1}$ & $r<-j_1$ & $\Delta=2+2R-r$ & $\bar\Cm_{R,r(j_1,0)}$\tabularnewline
\hline 
$A_1 \bar A_1 [2j_1, 2j_2]^{(2R,-2r)}$ & $[2j_1-1,2j_2]^{2R+1; -2r-1}_{\Delta+ \frac{1}{2}}, [2j_1,2j_2-1]^{2R+1; -2r+1}_{\Delta+ \frac{1}{2}}$ & $r=j_2-j_1$ & $\Delta=2+2R+j_1+j_2$ & $\hat{\Cm}_{R(j_1,j_2)}$\tabularnewline
$A_1 \bar A_2 [2j_1, 0]^{(2R,-2r)}$ & $[2j_1-1,0]^{2R+1; -2r-1}_{\Delta+ \frac{1}{2}}, [2j_1,0]^{2R+2; -2r+2}_{\Delta+ 1}$ & $r=-j_1$ & $\Delta=2+2R+j_1$ & $\hat{\Cm}_{R(j_1,0)}$\tabularnewline
$A_2 \bar A_1 [0, 2j_2]^{(2R,-2r)}$ & $[0,2j_2]^{2R+2; -2r-2}_{\Delta+ 1}, [0,2j_2-1]^{2R+1; -2r+1}_{\Delta+ \frac{1}{2}}$ & $r=j_2$ & $\Delta=2+2R+j_2$ & $\hat{\Cm}_{R(0,j_2)}$\tabularnewline
$A_2 \bar A_2 [0,0]^{(2R,-2r)}$ & $[0,0]^{2R+2; -2r-2}_{\Delta+ 1}, [0,0]^{2R+2; -2r+2}_{\Delta+ 1}$ & $r=0$ & $\Delta=2+2R$ & $\hat{\Cm}_{R(0,0)}$\tabularnewline
\hline
\hline 
$B_1 \bar A_1[0,2j_2]^{2R,-2r}$ & $[1,2j_2]^{2R+1; -2r-1}_{\Delta+ \frac{1}{2}}, [0,2j_2-1]^{2R+1; -2r+1}_{\Delta+ \frac{1}{2}}$ & $r=j_2+1$ & $\Delta=1+2R+j_2$ & $\mathcal{D}_{R(0,j_2)}$\tabularnewline
$B_1 \bar A_2[0,0]^{2R,-2r}$ & $[1,0]^{2R+1; -2r-1}_{\Delta+ \frac{1}{2}}, [0,0]^{2R+2; -2r+2}_{\Delta+ 1}$ & $r=1$ & $\Delta=1+2R$ & $\mathcal{D}_{R(0,0)}$\tabularnewline
\hline 
$A_1 \bar B_1[2j_1,0]^{2R,-2r}$ & $[2j_1,1]^{2R+1; -2r+1}_{\Delta+ \frac{1}{2}}, [2j_1-1,0]^{2R+1; -2r-1}_{\Delta+ \frac{1}{2}}$ & $-r=j_1+1$ & $\Delta=1+2R+j_1$ & $\bar{\mathcal{D}}_{R(j_1,0)}$\tabularnewline
$A_2 \bar B_1[0,0]^{2R,-2r}$ & $[0,1]^{2R+1; -2r+1}_{\Delta+ \frac{1}{2}}, [0,0]^{2R+2; -2r-2}_{\Delta+ 1}$ & $r=-1$ & $\Delta=1+2R$ & $\bar{\mathcal{D}}_{R(0,0)}$\tabularnewline
\hline 
\end{tabular}
}
\par\end{centering}
\caption{\label{Tab:shorteningN2}Short multiplets of the four-dimensional $\Nm=2$ algebra, with the CDI and DO labels in the first and last columns, respectively. The middle columns give the null states and the constraints on the primary.}
\end{table}

As before, a short multiplet is protected if its quantum numbers preclude recombination. When only one BPS bound is saturated, the long multiplet splits into two short multiplets, while if two BPS bounds are saturated simultaneously, a long multiplet  splits into four short ones, as we see in the following list of recombination rules 
\begin{align}
 & \mathcal{A}^{2R + r +2j_1 +2}_{R,r(j_1,j_2)} \simeq \mathcal{C}_{R,r(j_1,j_2)} \oplus \mathcal{C}_{R+\frac{1}{2},r+\frac{1}{2}(j_1-\frac{1}{2},j_2)}\,,  \label{Eq:Recombination_Rules1} \\
 & \mathcal{A}^{2R - r +2j_2 +2}_{R,r(j_1,j_2)} \simeq \bar{\mathcal{C}}_{R,r(j_1,j_2)} \oplus \bar{\mathcal{C}}_{R+\frac{1}{2},r-\frac{1}{2}(j_1,j_2-\frac{1}{2})} \,,  \label{Eq:Recombination_Rules2}\\
 & \mathcal{A}^{2R + j_1 + j_2 +2}_{R,j_2-j_1(j_1,j_2)} \simeq \hat{\mathcal{C}}_{R(j_1,j_2)} \oplus \hat{\mathcal{C}}_{R+\frac{1}{2}(j_1-\frac{1}{2},j_2)} \oplus \hat{\mathcal{C}}_{R+\frac{1}{2}(j_1,j_2-\frac{1}{2})} \oplus \hat{\mathcal{C}}_{R+1(j_1-\frac{1}{2},j_2-\frac{1}{2})}\,.
 \label{Eq:Recombination_Rules3}
\end{align}
If either of the spins $j_1,j_2$ vanishes, we interpret the $\Cm/\hat{\Cm}$ multiplets with a formal spin label of $-\tfrac{1}{2}$ according to the identifications
\begin{equation}
\begin{split}
& \Cm_{R,r(-\frac{1}{2},j_2)}\simeq\Bm_{R+\frac{1}{2},r+\frac{1}{2}(0,j_2)}\,, \\
& \hat{\Cm}_{R(-\frac{1}{2},j_2)}\simeq \mathcal{D}_{R+\frac{1}{2}(0,j_2)}\,,\qquad\hat{\Cm}_{R(j_1,-\frac{1}{2})}\simeq\bar{\mathcal{D}}_{R+\frac{1}{2}(j_1,0)}\, , \\
&\hat{\Cm}_{R(-\frac{1}{2},-\frac{1}{2})}\simeq \mathcal{D}_{R+\frac{1}{2}(0,-\frac{1}{2})} \simeq
\bar{\mathcal{D}}_{R+\frac{1}{2}(-\frac{1}{2},0)} \simeq \hat{\Bm}_{R+1}\,.
\label{translation}
\end{split}
\end{equation}

\section{Details of the conformal manifolds}
\label{App:Marginal_Def}

In this appendix we collect all the technical computations leading to the results presented in Subsections \ref{sec:Z4} and \ref{sec:Z2Z2}. Following Appendix~B of \cite{Razamat:2020pra}, we will list all the marginal deformations and global symmetries at the free point, recalling that we are working in the large-$N$ limit. We will show that the quotient \eqref{eq:review-conformal-quotient} is not empty by explicit construction of its invariant coordinates. The corresponding exactly marginal operators are associated with transverse directions to the complexified flavour orbits. We start with the analysis of the interpolating theory connecting the $\Zb_4$ orbifold point to the decoupled limit. After this, we briefly repeat the same discussion for the conformal manifold of the $\Zb_2 \times \Zb_2$ orbifold theory and finally analyse the decoupled theory in its own right.

\subsection{Conformal manifold of the \texorpdfstring{$\Zb_4$}{Z4} orbifold theory}
Using the doublet notation introduced in \eqref{Eq:Doublet},
\begin{equation}\label{eq:doublet2}
 \mathfrak{X}_i=\begin{pmatrix}X_{i,i+1}\\ Y_{i,i+1}\end{pmatrix},
\end{equation}
the theory allows for a priori $16$ marginal superpotential couplings which we may collect into four
matrices
\begin{equation}
 W=g_0\sum_{i=1}^{4}\Tr\!\left(\mathfrak{X}_i^{T}\Lambda_i \mathfrak{X}_{i+1} Z_{i+2,i}\right),
 \qquad
 \Lambda_i=
 \begin{pmatrix}
  \lambda^i_{XX}&\lambda^i_{XY}\\
  \lambda^i_{YX}&\lambda^i_{YY}
 \end{pmatrix}.
 \label{Eq:App_Z4-general-W}
\end{equation}
Together with the four gauge-kinetic terms, this gives $20$ marginal couplings.
At the free point ($g_0=0$) the matter kinetic terms have a $20$-dimensional $\text{SU}(2)^4\times \text{U}(1)^8$ flavour
symmetry: each $\text{SU}(2)_i$ rotates the doublet $\mathfrak{X}_i$, while the eight Abelian factors rotate the complex phases of the four $\mathfrak{X}_i$'s and the four $Z$ bifundamentals. The complexification of this symmetry is simply $\text{SL}(2,\mathbb{C})^4 \times (\mathbb{C}^*)^8$.  If we were to consider only superpotential marginal deformations, the starting point would be to look for a non-anomalous assignment of the Abelian charges. Unfortunately, we expect a mixture of gauge and superpotential couplings to span the conformal manifold of our theory, which forces us to consider also anomalous symmetries and possible recombinations.

\paragraph{Unbroken symmetries and invariant coordinates}
Once we turn on the couplings of the theory, we have to analyse which global symmetries remain unbroken by the various terms in the Lagrangian. Considering the complexified phase shifts
\begin{equation}
 \mathfrak{X}_i\longmapsto e^{\alpha_i}\mathfrak{X}_i,
 \qquad Z_{i,i+2}\longmapsto e^{\zeta_i}Z_{i,i+2},
\end{equation}
the superpotential block at position $i$ transforms with a phase
\begin{equation}
 {\cal S}_i=\alpha_i+\alpha_{i+1}+\zeta_{i+2},
 \qquad \Lambda_i\longmapsto e^{-{\cal S}_i}\Lambda_i .
 \label{Eq:Z4-superpotential-weight}
\end{equation}
The mixed anomaly with the $i$-th gauge group is
\begin{equation}
 {\cal A}_i=2\alpha_i+2\alpha_{i-1}+\zeta_i+\zeta_{i+2}.
 \label{Eq:Z4-anomaly}
\end{equation}
Collecting the Abelian fugacities as $p = (\alpha_1,\alpha_2,\alpha_3,\alpha_4, \zeta_1,\zeta_2,\zeta_3,\zeta_4)^{T}$, we can write these relations as ${\cal A}=Ap$ and ${\cal S}=Sp$, with
\begin{equation}
 A=
 \begin{pmatrix}
  2&0&0&2&1&0&1&0\\
  2&2&0&0&0&1&0&1\\
  0&2&2&0&1&0&1&0\\
  0&0&2&2&0&1&0&1
 \end{pmatrix},
 \qquad
 S=
 \begin{pmatrix}
  1&1&0&0&0&0&1&0\\
  0&1&1&0&0&0&0&1\\
  0&0&1&1&1&0&0&0\\
  1&0&0&1&0&1&0&0
 \end{pmatrix}.
 \label{Eq:Z4-AS-matrices}
\end{equation}
The only $\text{U}(1)$ factors that do not generate a mixed anomaly and keep the superpotential invariant belong  to
$\ker A\cap\ker S$. A convenient basis of this kernel intersection  is
\begin{equation}
 p_B=(1,-1,1,-1,0,0,0,0)\,,
 \qquad
 p_M=\frac{1}{2}(1,1,1,1,-2,-2,-2,-2)\,,
 \label{Eq:Z4-charges-vector}
\end{equation}
corresponding to the baryonic and mesonic assignment in Table \ref{Tab:Z4_Abe_fin}.
Turning towards the non-Abelian $\text{SU}(2)^4$ (or rather the complexified version $\text{SL}(2,\mathbb{C})^4$) flavour group, we note that the terms in the superpotential \eqref{Eq:App_Z4-general-W} are bifundamental in adjacent $\text{SU}(2)$ symmetries and thus only invariant under the diagonal Cartan element $\text{U}(1)_H$ of $\text{SU}(2)^4$. 

This suggests that at a generic point of the conformal manifold eleven non-Abelian and six Abelian symmetries are broken. The associated global symmetry current multiplets recombine with marginal-deformation multiplets, thus removing seventeen of the twenty marginal combinations, leaving a three-complex-dimensional conformal manifold,
\begin{equation}
\dim_{\mathbb C}{\cal M}_{\mathbb{Z}_4}=3\,.
 \label{Eq:App_CMZ4-dimension}
\end{equation}

Following \cite{Razamat:2020pra}, these exactly marginal deformations are in one-to-one correspondence with $G_F^{\mathbb{C}}$-invariant combinations of coupling constants. These generate invariant coordinates of the complexified quotient. We will show that this quotient is not empty by explicitly constructing the invariant coordinates. We expect them to be a mixture of gauge and superpotential couplings. This dependence is particularly manifest considering the action of the anomalous symmetries acting on the holomorphic gauge couplings. An anomalous $\text{U}(1)_{\delta} $ symmetry shifting the phase of left-handed Weyl fermions in the chiral superfields produces an anomalous Jacobian in the path-integral measure. This Jacobian is equivalent to a shift in the theta angle \cite{Terning:2003th,Arkani-Hamed:1997qui}. As a consequence, given the holomorphic gauge coupling $\tau_j = \frac{\theta_j}{2 \pi } + i \frac{4 \pi}{g_j^2}$ and its exponentiated version $q_j = e^{2 \pi i \tau_j}$, we find that the latter transforms as $q_j \rightarrow e^{i N \delta} q_j$, where $N$ coincides with the number of chirals. This means that given the anomaly $\mathcal{A}_i$ in  \eqref{Eq:Z4-anomaly}, in the complexified convention, the $q_j$ will transform as\footnote{The opposite sign convention would simply invert the determinant factors below. Note that once we impose anomaly cancellation, this phase shift on the gauge coupling will cancel, as expected from the fact that vector fields are uncharged under non-anomalous global symmetries.}
\begin{equation}
 q_i:= e^{2\pi i\tau_i}\longmapsto e^{N{\cal A}_i}q_i \, .
 \label{Eq:Z4-q-transformation}
\end{equation}
We can construct a baryonic invariant of the bifundamental couplings $\Lambda^i$  by taking the determinant of those matrices, i.e. $w_i = \text{det} g_0 \Lambda^i$. Given the shift for the $\Lambda^i$'s in \eqref{Eq:Z4-superpotential-weight}, their determinant shifts as 
\begin{equation}
w_i\mapsto e^{-2{\cal S}_i}w_i \,.
\end{equation}
From \eqref{Eq:Z4-superpotential-weight} and \eqref{Eq:Z4-anomaly} we can easily check the relations
\begin{equation}
 {\cal A}_1+{\cal A}_3=2({\cal S}_1+{\cal S}_3),
 \qquad
 {\cal A}_2+{\cal A}_4=2({\cal S}_2+{\cal S}_4) \, .
\end{equation}
It follows that the two invariant combinations
\begin{equation}
 I_{13}=q_1q_3(w_1w_3)^N \,,
 \qquad
 I_{24}=q_2q_4(w_2w_4)^N
 \label{Eq:Z4-gauge-invariants}
\end{equation}
are singlets under all the flavour symmetries.
The third invariant is built only from superpotential deformations. Defining the anti-symmetric contraction between the different bifundamental couplings 
\begin{equation}
 \epsilon=\begin{pmatrix}0&1\\-1&0\end{pmatrix},
 \qquad K_i:= g_0\epsilon^{-1}\Lambda_i,
 \qquad H:= K_1K_2K_3 K_4,
\end{equation}
we can construct two $\text{SL}(2,\mathbb{C})^4$ invariant objects, $\text{det} H$ and $\text{Tr}H$. $H$ is not invariant under the Abelian symmetries, but one can construct an invariant combination by taking the ratio
\begin{equation}
 I_W:=\frac{(\Tr H)^2}{\det H}\,,
 \label{Eq:Z4-superpotential-invariant}
\end{equation}
where we chose a patch where $\det H \neq 0$.
$(I_{13},I_{24},I_W)$ provide the three local coordinates on the complexified quotient. 
In the next paragraph we will discuss the associated exactly marginal operators we can insert in the Lagrangian.

\paragraph{An explicit parametrisation}  
We now choose a representative in which $\text{U}(1)_H$ is manifest in the $X,Y$ fields, charging them oppositely
\begin{equation}
     \text{U}(1)_H:\quad X_i\longmapsto e^{\alpha}X_i\,, \quad Y_i\longmapsto e^{-\alpha}Y_i\,, \quad Z_i\longmapsto Z_i\,.
\end{equation}
This is the choice reported in Table \ref{Tab:Z4_Abe_fin}. We first consider deformations around the orbifold point, in order to highlight the three different directions along which we can move away from the orbifold theory. An appropriate choice for the coupling matrices is
\begin{equation}
 \Lambda_i=\kappa_i\epsilon+\frac{h}{2}\sigma_1\,,
 \qquad
 \epsilon=\begin{pmatrix}0&1\\-1&0\end{pmatrix}\,,
 \qquad
 \sigma_1=\begin{pmatrix}0&1\\1&0\end{pmatrix}\,,
 \qquad \kappa_{i+2}=\kappa_i = \frac{g_i}{g_0}\,.
 \label{Eq:Z4-lambda-section}
\end{equation}
We denote by $g_1$ the common value of the gauge couplings on the odd nodes and by $g_2$ the common value on the even nodes. This is a convenient local section of the quotient around the orbifold point: its three parameters map to the three invariant coordinates above.

Defining the following combinations
\begin{align}
 {\cal P}_i&:=
 \Tr\!\left(X_{i,i+1}Y_{i+1,i+2}Z_{i+2,i}\right)\,,&
 {\cal Q}_i&:=
 \Tr\!\left(Y_{i,i+1}X_{i+1,i+2}Z_{i+2,i}\right)\,,\\
 {\cal B}_i&:={\cal P}_i-{\cal Q}_i\,,&
 {\cal L}_i&:={\cal P}_i+{\cal Q}_i\,,
\end{align}
equation~\eqref{Eq:App_Z4-general-W} simplifies to
\begin{equation}
 W=g_1({\cal B}_1+{\cal B}_3)
   +g_2({\cal B}_2+{\cal B}_4)
   +\frac{g_0 h}{2} \sum_{i=1}^{4}{\cal L}_i\,.
 \label{Eq:Z4-W-g1g2h}
\end{equation}
We see that $\epsilon$ produces the orbifold combination $(XY-YX)Z$, whereas $\sigma_1$ produces the uniform Leigh--Strassler combination $(XY+YX)Z$.
The locus $h=0$ is the two-dimensional submanifold spanned by the gauge-coupling deformations. The continuous flavour symmetry enhances there from $\text{U}(1)_H$ to
$\text{SU}(2)_{\rm diag}$. The orbifold locus is identified by the
further restriction $g_1=g_2$ (and equal theta angles in the full complexified coupling space), i.e.
\begin{equation}
 h=0\,,
 \qquad \kappa_1=\kappa_2=1\,.
 \label{Eq:Z4-orbifold-locus}
\end{equation}
The overall coupling remains arbitrary, so the orbifold locus
is a complex line rather than an isolated point. 
Using the previous simplified section of the quotient \eqref{Eq:Z4-lambda-section}, the holomorphic gauge couplings satisfy
\begin{equation}
 \tau_1=\tau_3:=\tau_{\rm o}(g_1),
 \qquad
 \tau_2=\tau_4:=\tau_{\rm e}(g_2),
 \label{Eq:Z4-tau-of-g}
\end{equation}
which for fixed theta angles $\theta_{\rm o}$ and $\theta_{\rm e}$ read
\begin{equation}
 \tau_{\rm o}(g_1)=\frac{\theta_{\rm o}}{2\pi}+\frac{4\pi i}{g_1^2},
 \qquad
 \tau_{\rm e}(g_2)=\frac{\theta_{\rm e}}{2\pi}+\frac{4\pi i}{g_2^2}.
\end{equation}
In this notation, the gauge couplings are real and describe a real slice of the conformal manifold. 
Around a reference point $(g_1,g_2,h=0)$ we may vary
\begin{equation}
 g_1\to g_1+\delta g_1,
 \qquad
 g_2\to g_2+\delta g_2,
 \qquad
 h\to\delta h.
 \label{Eq:Z4-local-physical-coordinates}
\end{equation}
The gauge-coupling deformation is generated by the operators ${\cal G}_i:=\partial{\cal L}_{\rm kin}/\partial\tau_i$ which combine with the appropriate superpotential deformations to the following set of local marginal deformations 
\begin{align}
 {\cal O}_{\rm o}&=
-\frac{8\pi i}{g_1^3}({\cal G}_1+{\cal G}_3)
 +{\cal B}_1+{\cal B}_3,
 \label{Eq:Z4-O_odd}\\
 {\cal O}_{\rm e}&=-\frac{8\pi i}{g_2^3}({\cal G}_2+{\cal G}_4)
 +{\cal B}_2+{\cal B}_4,
 \label{Eq:Z4-O_even}\\
 {\cal O}_{\rm LS}&= \frac{g_0}{2}\sum_{i=1}^{4}{\cal L}_i.
 \label{Eq:Z4-OLS}
\end{align}
The full deformation inserted in the Lagrangian also contains the complex-conjugate operators. We used this parametrisation to show the dependence of the exactly marginal operators on the point of the conformal manifold at which they are inserted. Indeed, the parametrisation \eqref{Eq:Z4-lambda-section} just used  provides local transverse coordinates near the $h=0$ enhancement locus.

For finite $h$ and at a generic point of the conformal manifold, we instead may rely on the parametrisation determined through the perturbative $\beta$-function analysis performed in \textbf{Part I} \cite{Mantegazza:2026rni}. By choosing the anti-diagonal basis for the superpotential couplings inherited from the orbifold point \eqref{Eq:App_Z4-general-W}
\begin{equation}
    \Lambda_i = \begin{pmatrix}
        0 & f_i^+ \\
        -f_{i+1}^- & 0
    \end{pmatrix} \, ,
\end{equation}
we can fix the parametrisation
\begin{equation}
    f_i^- = \sqrt{\kappa_{i+1}^2 - h}, \quad f_i^+ = \sqrt{\kappa_i^2 + h}, \quad \kappa_1=\kappa_3:= \sqrt{2-\kappa^2}, \quad \kappa_2=\kappa_4:= \kappa \, ,
    \label{Eq:Z4_Param}
\end{equation}
where $|h| \leq \min \left(\kappa^2, 2-\kappa^2 \right)$. Recall that the square roots should not be understood as a non-perturbative effect,\footnote{Every term in the superpotential is multiplied by the perturbation parameter $g_0$.} but should be thought of as a Cartesian parametrisation of the $f^\pm$ coupling space which is circular due to the Leigh--Strassler deformation.
Choosing the displacement around the generic reference point $(g_0, \kappa, h)$
\begin{equation}
    g_0 \to g_0+ \delta g_0, \quad \kappa \to \kappa+ \delta \kappa, \quad h \to h+ \delta h, 
\end{equation}
the highest-weight states of the three exactly marginal deformations take the form 
\begin{align}
 {\cal O}_{g_0}=&\sum_{i=1}^4 \left(\frac{1}{g_0}\frac{1}{2 g_i^2}\Tr_i(\lambda^\alpha\lambda_{\alpha})+f^+_i\Tr_{i}(XYZ)-{f^-_i} \Tr_{i}(XZY)\right)\,, \label{Eq:O_g0}\\
 {\cal O}_{\kappa}=&-\sum_{i=1,3} \left(\frac{\kappa}{2-\kappa^2}\frac{1}{2 g_i^2}\Tr_i(\lambda^\alpha\lambda_{\alpha})
 +\frac{g_0\kappa}{f^+_i}\Tr_{i}(XYZ)+\frac{g_0\kappa}{f^-_i} \Tr_{i}(XZY)\right)\nonumber\\
 &+\sum_{i=2,4} \left(\frac{1}{\kappa}\frac{1}{2 g_i^2}\Tr_i(\lambda^\alpha\lambda_{\alpha})
 +\frac{g_0\kappa}{f^+_i}\Tr_{i}(XYZ)+\frac{g_0\kappa}{f^-_i} \Tr_{i}(XZY)\right)\,, \label{Eq:O_kappa} \\
 {\cal O}_{h}=& \frac{g_0}{2}\sum_{i =1}^4\left( \tfrac{1}{{f^+_i}} \Tr_{i}(XYZ)+\tfrac{1}{{f^-_i}}\Tr_{i}(XZY)\right)\,, \label{Eq:O_h}
\end{align}
to be evaluated at the reference point.
The holomorphic-quotient description and the perturbative beta-function description are therefore compatible:
the former constructs the three invariant directions, while the latter chooses a physical representative relating to the gauge and superpotential couplings. In this coordinate patch we find the following one-loop Zamolodchikov metric
\begin{equation}
 g_{ij}=\left(
\begin{array}{ccc}
 \frac{1}{g_0^2} & \frac{1-\kappa ^2}{ g_0 \kappa(2 - \kappa ^2)} & 0 \\
\frac{1-\kappa ^2}{ g_0 \kappa(2 - \kappa ^2)} & \frac{\kappa ^2}{2\left(2-\kappa ^2\right)^2}+\frac{1}{2\kappa^2} & \frac{8 h g_0^2 \kappa  \left(\kappa ^2-1\right)}{F} \\
 0 & \frac{8 h g_0^2 \kappa  \left(\kappa ^2-1\right)}{F} & -\frac{2 g_0^2 \left(h^2-\kappa ^2(2- \kappa ^2)\right)}{F} \\
\end{array}
\right)\,,
\end{equation}
where we abbreviated $ F=\prod_{i=1}^4 f^+_if^-_i$\,.

\paragraph{Recombination with the broken currents}
All other perturbative marginal deformations have to recombine with conserved current multiplets according to the recombination rule \eqref{Eq:RecN13}
\begin{equation}
    \Am^{2}_{0(0,0)} \simeq \hat{\Cm}_{(0,0)} \oplus \Bm_{-2(0,0)} \oplus \bar{\Bm}_{2(0,0)}\, .
\end{equation}
We will demonstrate this explicitly for a particular example current. The relation between flavour-orbit directions and descendants of broken currents follows from the Konishi anomaly \cite{Konishi:1983hf,Konishi:1985tu,
Cachazo:2002ry}. For a complexified transformation of chiral superfields
\begin{equation}
 \delta\Phi_A=\varepsilon\,q_A\Phi_A ,
\end{equation}
we use the convention
\begin{equation}
 -\frac14\bar D^2J_q
 =
 \sum_A q_A\Phi_A\frac{\partial W}{\partial\Phi_A}
 -\frac{N}{2\pi i}\sum_{i=1}^4 a_i{\cal G}_i\,,
 \qquad
 {\cal G}_i:=\frac{\partial{\cal L}_{\rm kin}}{\partial\tau_i}\,.
 \label{Eq:general-Konishi}
\end{equation}
The first term describes the classical breaking of the symmetry by the superpotential, while the second is the quantum Konishi anomaly. Here $\varepsilon$ is the infinitesimal transformation parameter and $a_i$ denotes the mixed gauge anomaly coefficient, such that ${\cal A}_i=\varepsilon a_i$ in the conventions of \eqref{Eq:Z4-anomaly}.

Let us make the above statement explicit with an example using the simplified section \eqref{Eq:Z4-lambda-section}. Consider the simultaneous anomalous transformation
\begin{equation}
 \delta Z_{1,3}=\varepsilon Z_{1,3},
 \qquad
 \delta Z_{3,1}=\varepsilon Z_{3,1},
 \label{Eq:even-Z-rephasing}
\end{equation}
with all other chiral fields fixed. The anomaly coefficients are
\begin{equation}
 {\cal A}_1={\cal A}_3=2\varepsilon,
 \qquad
 {\cal A}_2={\cal A}_4=0.
\end{equation}  
Since ${\cal B}_1$ contains
$Z_{3,1}$ and ${\cal B}_3$ contains $Z_{1,3}$, the classical term in
\eqref{Eq:general-Konishi} is
\begin{equation}
 \sum_A q_A\Phi_A\frac{\partial W}{\partial\Phi_A}
 =
 g_1({\cal B}_1+{\cal B}_3).
 \label{Eq:even-classical-Konishi}
\end{equation}
Combining the classical contribution with the gauge anomaly, we thus obtain
\begin{equation}
 -\frac14\bar D^2J_{\rm broken}^{(1)}
 =
 g_1({\cal B}_1+{\cal B}_3)
 -\frac{N}{\pi i}({\cal G}_1+{\cal G}_3),
 \label{Eq:even-Konishi-identity}
\end{equation}
The right-hand side of this equation admits a simple interpretation in coupling space. Indeed, recalling that $q_i\longmapsto e^{N{\cal A}_i}q_i$ under anomalous transformations, we find
\begin{equation}
 \delta\tau_1=\delta\tau_3
 =\frac{N}{\pi i}\varepsilon, \quad  \delta\tau_2=\delta\tau_4
 =0.
 \label{Eq:even-tau-shift}
\end{equation}
At the same time, the transformation of the superpotential coefficient is
\begin{equation}
 \delta g_1=-\varepsilon g_1 .
\end{equation}
The tangent vector to the corresponding complexified flavour orbit therefore inserts the operator
\begin{equation}
 {\cal D}_1=
 -g_1({\cal B}_1+{\cal B}_3)
 +\frac{N}{\pi i}({\cal G}_1+{\cal G}_3),
 \qquad
 {\cal G}_i:=
 \frac{\partial{\cal L}_{\rm kin}}{\partial\tau_i}.
 \label{Eq:even-orbit-operator}
\end{equation}
With the convention \eqref{Eq:general-Konishi}, the corresponding Konishi identity may thus be written as
\begin{align}
 {\cal D}_1 =
 -g_1({\cal B}_1+{\cal B}_3)
 +\frac{N}{\pi i}({\cal G}_1+{\cal G}_3)
 =\frac14\bar D^2J_{\rm broken}^{(1)}\,,
 \label{Eq:even-explicit-recombination}
\end{align}
where in the second equality we used \eqref{Eq:even-Konishi-identity}. Thus ${\cal D}_1$ is a descendant of the broken current multiplet and does not define an independent chiral primary.
A similar recombination occurs for all other broken/anomalous symmetries.

\subsection{Conformal manifold of the \texorpdfstring{$\Zb_2 \times \Zb_2$}{Z2 x Z2} orbifold theory} \label{app:Z2Z2}
The same analysis carried out for the $\Zb_4$ case can be repeated almost unchanged for the $\Zb_2 \times \Zb_2$ theory. We refrain from reporting all derivations here, and instead list the technical results a reader may need.
\paragraph{Dimension of the conformal manifold}
We label the gauge groups as before with the indices $i\in \{1,2,3,4\}$ and assume a periodic identification $i=i+ 4$. We furthermore indicate the fields $\Phi_{i}= X_{i,j}, Y_{i,j},Z_{i,j}$ only by their first index $i$, where $i,j$ follow the respective ordering of Figure \ref{Fig:Z2Z2Quiver}. 
At the free point ($g_0=0$) the matter kinetic terms have $ \text{U}(1)^{12}$ flavour
symmetry: each factor rotates the phase of one of the twelve bi-fundamentals. The complexification of this symmetry is $(\mathbb{C}^*)^{12}$. The theory allows for a priori $8$ marginal superpotential deformations, forming the generic superpotential
\begin{equation}
 W=g_0\sum_{i=1}^{4}\left(f^+_i\Tr_i\!\left(X Y Z\right)-f^-_i\Tr_i\!\left(X Z Y\right)\right)\,.
 \label{Eq:Z2Z2-general-W}
\end{equation}
Together with the four gauge-kinetic terms, this gives $12$ marginal couplings. Once we turn on the couplings of the theory, we have to analyse which global symmetries remain unbroken by the various terms in the Lagrangian. Making use of the orbifold characters in equation \eqref{Tab:Orb_Char}
we can pick a the basis for the non-anomalous $\text{U}(1)$'s preserved by the superpotential deformations, which is reported in Table \ref{Tab:Z2Z2_Abe_fin}.

This means that at a generic point of the conformal manifold seven Abelian generators are broken removing seven of the twelve marginal combinations, leaving a five-complex-dimensional conformal manifold,
\begin{equation}
\dim_{\mathbb C}{\cal M}_{\mathbb{Z}_2 \times \mathbb{Z}_2}=5.
 \label{Eq:CMZ2Z2-dimension}
\end{equation}
Compared with the $\mathbb Z_4$ theory, the additional relative gauge-coupling directions allow more independent choices of which interactions become weak. We will use this freedom to compare limits in which one or two gauge nodes decouple and determine which deformations remain in each interacting remainder.

\paragraph{The five exactly marginal directions}

The parametrisation for this theory was explicitly reported in \textbf{Appendix B} of \textbf{Part I} \cite{Mantegazza:2026rni},\footnote{Note that there the ordering for the gauge nodes in the $\Zb_k \times \Zb_\ell$ for the quiver is different. We have adapted those results to our ordering.} and consists of the overall gauge coupling $g_0$, three independent gauge-coupling ratios $\kappa_i = \tfrac{g_i}{g_0}$ and one Leigh--Strassler deformation $h$. By defining 
\begin{equation}
    h_j^+ = \sqrt{2 - \kappa_j^2 + h} \, , \quad h_j^- = \sqrt{2 - \kappa_j^2 - h}
\end{equation}
the couplings introduced in \eqref{Eq:Z2Z2-general-W} read
\begin{center}
 \begin{tabular}{c||c|c|c|c}
  $i$ & $1$ & $2$ & $3$ & $4$\\
    \hline
    $\kappa_i$ & $\kappa_1$ & $\kappa_2$ & $\kappa_3$ & $\kappa_4$ \\
    $f^+_i$ & $h^+_2$ & $h^+_1$ & $h^+_4$ & $h^+_3$\\
    $f^-_i$ & $h^-_3$ & $h^-_4$ & $h^-_1$ & $h^-_2$\\
\end{tabular}
\end{center}
Again we stress that the square roots are not due to non-perturbative effects, but to the Cartesian parametrisation of a sphere-like coupling space. As before, choosing a displacement around the generic reference frame $(g_0, \kappa_1, \kappa_2, \kappa_3, h)$
\begin{equation}
    g_0 \rightarrow g_0 + \delta g_0 \, ,\quad \kappa_1 \rightarrow \kappa_1 + \delta \kappa_1  \, , \quad \kappa_2 \rightarrow \kappa_2 + \delta \kappa_2 \, , \quad \kappa_3 \rightarrow \kappa_3 + \delta \kappa_3 \, ,  \quad h \rightarrow h + \delta h \, , 
\end{equation}
the highest-weight states of the five exactly marginal deformations are
\begin{align}
 {\cal O}_{g_0}=&\sum_{i=1}^4 \left(\frac{1}{g_0}\frac{1}{2 g_i^2}\Tr_i(\lambda^\alpha\lambda_{\alpha})+f^+_i\Tr_{i}(XYZ)-{f^-_i} \Tr_{i}(XZY)\right)\,,\label{Eq:Z2Z2-O1}\\
 {\cal O}_{\kappa_1}=&  g_0  \sum_{i=1,4}\left (\frac{(-1)^{i+1}g_1}{2 g_i^4}\Tr_i(\lambda^\alpha\lambda_{\alpha})  \right ) +g_1 \sum_{i=2,3} \left ( \frac{(-1)^{i+1}}{f_i^+} \Tr_i (XYZ) \right )  \,\nonumber\\
 & +g_1 \sum_{i=2,3} \left ( \frac{(-1)^{i+1}}{f_i^-} \Tr_i (XZY) \right ) \,, \label{Eq:Z2Z2-O2}\\
 {\cal O}_{\kappa_2}=&  g_0  \sum_{i=2,4}\left (\frac{(-1)^{\frac{i}{2}+1}g_2}{2 g_i^4}\Tr_i(\lambda^\alpha\lambda_{\alpha})  \right ) +g_2 \sum_{i=1,3} \left ( \frac{(-1)^{\frac{i+1}{2}}}{f_i^+} \Tr_i (XYZ) \right )  \,\nonumber\\
 & +g_2 \sum_{i=2,4} \left ( \frac{(-1)^{\frac{i}{2}}}{f_i^-} \Tr_i (XZY) \right ) \,, \label{Eq:Z2Z2-O3}\\
 {\cal O}_{\kappa_3}=&  g_0  \sum_{i=3,4}\left (\frac{(-1)^{i+1} g_3}{2 g_i^4}\Tr_i(\lambda^\alpha\lambda_{\alpha})  \right ) +g_3 \sum_{i=3,4} \left ( \frac{(-1)^{i+1}}{f_i^+} \Tr_i (XYZ) \right )  \,\nonumber\\
 & +g_3 \sum_{i=1,2} \left ( \frac{(-1)^{i+1}}{f_i^-} \Tr_i (XZY) \right ) \,, \label{Eq:Z2Z2-O4}\\
 {\cal O}_{h}=& \frac{g_0}{2}\sum_{i =1}^4\left( \tfrac{1}{{f^+_i}} \Tr_{i}(XYZ)+\tfrac{1}{{f^-_i}}\Tr_{i}(XZY)\right)\,,
 \label{Eq:Z2Z2-Ops_beta}
\end{align}

where  all expressions are evaluated at the reference point $(g_0,\kappa_1,\kappa_2,\kappa_3,h)$. In the coordinate patch at hand we find the following one-loop Zamolodchikov metric

\begin{equation}
\begin{pmatrix}

\frac{1}{g_0^2}
&
\frac{1-\frac{\kappa_1^2}{\kappa_4^2}}
      {4g_0\kappa_1}
&
\frac{1-\frac{\kappa_2^2}{\kappa_4^2}}
      {4g_0\kappa_2}
&
\frac{1-\frac{\kappa_3^2}{\kappa_4^2}}
      {4g_0\kappa_3}
&
0
\\[1.2em]

\frac{1-\frac{\kappa_1^2}{\kappa_4^2}}
      {4g_0\kappa_1}
&
\frac{1}{4\kappa_1^2}
+\frac{\kappa_1^2}{4\kappa_4^4}
&
\frac{\kappa_1\kappa_2}{4\kappa_4^4}
&
\frac{\kappa_1\kappa_3}{4\kappa_4^4}
&
0
\\[1.2em]
\frac{1-\frac{\kappa_2^2}{\kappa_4^2}}
      {4g_0\kappa_2}
&
\frac{\kappa_1\kappa_2}{4\kappa_4^4}

&
\frac{1}{4\kappa_2^2}
+\frac{\kappa_2^2}{4\kappa_4^4}
&
\frac{\kappa_2\kappa_3}{4\kappa_4^4}

&
0
\\[1.2em]
\frac{1-\frac{\kappa_3^2}{\kappa_4^2}}
      {4g_0\kappa_3}
&
\frac{\kappa_1\kappa_3}{
4\kappa_4^4}

&
\frac{\kappa_2\kappa_3}{4\kappa_4^4}

&
\frac{1}{4\kappa_3^2}
+\frac{\kappa_3^2}{4\kappa_4^4}

&
0
\\[1.2em]
0
&
0
&
0
&
0
&
\frac{g_0^2}{4}
 \sum_{i=1}^4 \left(
\frac{1}{{h_i^-}^2}
+\frac{1}{{h_i^+}^2}\right)
\end{pmatrix}\,.
\end{equation}

\subsection{The orbifold theories and their decoupling limits}\label{app:decouplings}

As discussed before, the $\mathbb{Z}_4$ and $\mathbb{Z}_2 \times \mathbb{Z}_2$ orbifold theories present, respectively, a three- and a five-dimensional conformal manifold. Despite this difference we will now argue that we can find a decoupling limit in each of the conformal manifolds, where the interacting theory sitting at infinite distance is identical. In passing, we explicitly list all the inequivalent decoupling limits that these theories possess. At a decoupling boundary, some deformations change the interacting remainder itself, while others switch on the couplings that reconnect it to the free sector. Only the former are intrinsic exactly marginal deformations of the interacting remainder theory.

\paragraph{$\mathbb{Z}_4$ theory:} 
\begin{itemize}
    \item For this case we can send the ratio $\kappa$ between the two independent gauge couplings to zero, i.e. $g_2 \rightarrow 0$, to decouple half of the quiver and follow the fate of the three exactly marginal deformations. At the endpoint the deformation associated to the decoupled nodes is clearly an over-counting: the decoupling produces a completely decoupled sector composed of vector and chiral multiplets, turning on this deformation again would mean to glue back these sectors. It therefore changes the factorisation of the limiting theory rather than exclusively deforming the interacting factor. This is manifest in the fact that the associated deformation $\Om_\kappa \rightarrow\infty$ as $\kappa \rightarrow 0$. The pure LS deformation $\Om_{h}$ \eqref{Eq:O_h} is not well defined in this limit due to a possible coordinate singularity in $f_{1,3}^-=\sqrt{\kappa^2-h}$. This ambiguity can be resolved by choosing radial coordinates, as explained more generically in \textbf{Part I} \cite{Mantegazza:2026rni}. Introducing $f_{1,3}^-= \sqrt{2}\kappa \cos \phi$, and expanding around $\kappa=0$, we find the following Zamolodchikov metric
    \begin{equation}
        g_{ij}=\left(
    \begin{array}{ccc}
     \frac{1}{g_0^2}& \frac{1}{2 g_0
      \kappa } & 0 \\
    \frac{1}{2 g_0 \kappa } & \frac{1}{2 \kappa ^2} &
     0 \\
     0 & 0 & 4 g_0^2 \kappa^2 \\
    \end{array}
    \right) \,,
    \end{equation}
    with corrections to each entry of relative order $\Om(\kappa^2)$. Recalling that $g_2=g_0\kappa$, we can rewrite the leading-order metric as
\begin{equation}
    ds^2=\frac12(d\log g_0)^2+\frac12(d\log g_2)^2+4g_0^2\kappa^2d\phi^2\,.
\end{equation}
The length of any trajectory is therefore bounded from below by $L\geq|\Delta\log g_2|/\sqrt{2}$. This bound is saturated at fixed $g_0$ and $\phi$ and we see that the Zamolodchikov distance to the decoupling locus diverges logarithmically,
\begin{equation}\label{eq:Z4-distance}
    \mathcal{D}(\kappa,\kappa_*)\simeq\frac{1}{\sqrt2}\left|\log\frac{\kappa}{\kappa_*}\right|\xrightarrow{\kappa\to0}\infty\,,
\end{equation}
as anticipated in Section~\ref{sec:Z4}. Equivalently, the decoupled gauge coupling $g_2=g_0\kappa$ vanishes
    exponentially in the distance, $g_2\propto e^{-\sqrt2\,\mathcal{D}}$.
    We observe that the marginal deformation operator $\mathcal{O}_\phi=2\kappa^2\sin(2\phi)\Om_h$ associated to $\phi$ vanishes in the limit $\kappa \rightarrow 0$ alongside its metric component, implying that the conformal manifold approaches a cusp where the LS deformation submanifold shrinks to a point.\footnote{The boundary value $\phi=\tfrac{\pi}{2}$ is discussed in Section \ref{Sec: large superdeformation}.} This was depicted in Figures \ref{Fig: Banana} and \ref{Fig:Z4ConformalManifold}. We can read off the metric that the only remaining well-defined operator $\Om^{\text{dec}}$ is a linear combination of  $\Om_{g_0}$ \eqref{Eq:O_g0} and $\Om_{\kappa}$ \eqref{Eq:O_kappa}, parametrising the remaining gauge coupling direction:
    \begin{equation}\begin{split}
        \Om^{\text{dec}} &= \lim_{\kappa\to 0} \left(\Om_{g_0}-\frac{\kappa}{g_0}\Om_{\kappa}\right)\\
        &= \sum_{i=1,3}  \left( \frac{1}{4 g_0^3}\Tr_i(\lambda^\alpha\lambda_{\alpha})+\sqrt{2}\Tr_{i}(XYZ)-  \sqrt{2} \Tr_{i+1} (XZY)\right).
        \label{Eq:O_Dec_inherited}
    \end{split}\end{equation} 
    This shows that in the decoupling limit, the one-complex-dimensional conformal manifold of the remainder theory is spanned by a mixture of the remaining gauge coupling $g_1$ and related superpotential deformations.

    Once the two gauge nodes are ungauged, their indices become flavour labels for the interacting remainder. Matter fields with identical quantum numbers under the surviving gauge groups can then rotate into one another, producing the enhanced $\text{SU}(2N)_{13}\times \text{SU}(2N)_{31}$ flavour symmetry. This symmetry determines the flavour-singlet sector whose protected spectrum we study in Section \ref{Sec:Special_Loci}. 
    \item The only other inequivalent decoupling limit consists in sending the overall gauge coupling $g_0 \rightarrow 0$. We can do so either before or after the $\kappa\to 0$ limit with the same result, a completely free theory without interacting sectors. These overall free limits for different amounts of supersymmetry were recently discussed in \cite{Calderon-Infante:2024oed, Calderon-Infante:2026rkj, Baume:2026svx, Calderon-Infante:2026zmd}. We will not comment upon them further.
    \end{itemize}
    \phantom{a}\\

\paragraph{$\mathbb{Z}_2 \times \mathbb{Z}_2$ theory:}
\begin{itemize}
    \item We first consider a decoupling limit in which a single gauge node becomes free. Up to a relabelling of the gauge nodes, we may choose
\begin{equation}
    \kappa_1 \rightarrow 0\,,
    \qquad \text{i.e.} \qquad
    g_1 \rightarrow 0\,.
\end{equation}
We can follow the fate of the five exactly marginal deformations along this limit and identify the directions which remain intrinsic to the theory at the endpoint. The deformation associated with $\kappa_1$ is no longer an intrinsic marginal deformation: at $g_1=0$ the vector multiplet of the first gauge node decouples and $\text{SU}(N)_1$ becomes a global symmetry of the interacting remainder, while switching on $\kappa_1$ gauges this symmetry again. Correspondingly, the operator $\mathcal{O}_{\kappa_1}$ \eqref{Eq:Z2Z2-O2} diverges as $\kappa_1\rightarrow 0$.

As in the $\mathbb{Z}_4$ case, the apparent divergence of $\mathcal{O}_{g_0}$ \eqref{Eq:Z2Z2-O1} is removed by taking the linear combination
\begin{equation}
    \mathcal{O}_{g_0}^{(1)}
    =
    \lim_{\kappa_1\rightarrow 0}
    \left(
        \mathcal{O}_{g_0}
        -
        \frac{\kappa_1}{g_0}\mathcal{O}_{\kappa_1}
    \right).
\end{equation}
Indeed, the singular gauge-kinetic contribution associated with the first node cancels between the two terms. At a generic point of the $\kappa_1=0$ boundary we therefore obtain
\begin{equation}
    \mathcal{O}_{g_0}^{(1)}
    =
    \left.
    \left[
        \sum_{i=2}^{4}
        \frac{1}{2g_0 g_i^2}
        \Tr_i(\lambda^\alpha\lambda_\alpha)
        +
        \sum_{i=1}^{4}
        \left(
            f_i^+\Tr_i(XYZ)
            -
            f_i^-\Tr_i(XZY)
        \right)
    \right]
    \right|_{\kappa_1=0}\,.
\end{equation}

Contrary to the $\Zb_4$ half-quiver decoupling, the superpotential couplings remain generically regular in this limit. In particular,
\begin{equation}
    h_1^\pm\big|_{\kappa_1=0}
    =
    \sqrt{2\pm h}\,,
\end{equation}
so the Leigh--Strassler direction does not shrink to a point.
The remaining inherited marginal operators are consequently
\begin{equation}
    \mathcal{O}_{g_0}^{(1)}\,,\qquad
    \mathcal{O}_{\kappa_2}^{(1)}
    =
    \lim_{\kappa_1\rightarrow0}\mathcal{O}_{\kappa_2}\,,
    \qquad
    \mathcal{O}_{\kappa_3}^{(1)}
    =
    \lim_{\kappa_1\rightarrow0}\mathcal{O}_{\kappa_3}\,,
    \qquad
    \mathcal{O}_{h}^{(1)}
    =
    \lim_{\kappa_1\rightarrow0}\mathcal{O}_{h}\,.
\end{equation}

The inherited Zamolodchikov metric reads

\begin{equation}
\begin{pmatrix}
\frac{3}{4g_0^2}
&
\frac{1-\frac{\kappa_2^2}{\kappa_4^2}}
      {4g_0\kappa_2}
&
\frac{1-\frac{\kappa_3^2}{\kappa_4^2}}
      {4g_0\kappa_3}
&
0
\\[1.2em]
\frac{1-\frac{\kappa_2^2}{\kappa_4^2}}
      {4g_0\kappa_2}
&
\frac{1}{4\kappa_2^2}
+\frac{\kappa_2^2}{4\kappa_4^4}
&
\frac{\kappa_2\kappa_3}{4\kappa_4^4}

&
0
\\[1.2em]
\frac{1-\frac{\kappa_3^2}{\kappa_4^2}}
      {4g_0\kappa_3}
&

\frac{\kappa_2\kappa_3}{4\kappa_4^4}

&
\frac{1}{4\kappa_3^2}
+\frac{\kappa_3^2}{4\kappa_4^4}

&
0
\\[1.2em]
0
&
0
&
0
&
\frac{g_0^2}{4} \left (\frac{1}{2-h} + \frac{1}{2+h}+
 \sum_{i=2}^4 \left(
\frac{1}{{h_i^-}^2}
+\frac{1}{{h_i^+}^2}\right) \right)
\end{pmatrix}\,.
\end{equation}

At the level of the inherited tangent directions, this suggests a four-complex-dimensional conformal manifold at the one-node decoupling locus, spanned by the remaining gauge-coupling deformations together with the Leigh--Strassler deformation. The quiver for this theory is depicted in Figure \ref{Fig:Z2Z2SingleDecoupling}. For this decoupling, apart from the gauge $\text{SU}(N)$ becoming a global symmetry, no further enhancement is expected and we can rely on the same global symmetries as before.

\item We can next decouple two gauge nodes. There are six possible choices of two nodes, corresponding to three distinct partitions of the quiver into complementary pairs. The $S_3$ symmetry of the quiver permutes the three partitions, while the $\hat\Zb_2\times\hat\Zb_2$ translations exchange the two pairs within each partition. Without loss of generality, we therefore choose to decouple nodes $2$ and $4$, in analogy with the $\Zb_4$ case. A convenient parametrisation is
\begin{equation}
\begin{split}
    &\kappa_2=r\cos\theta\,,
    \quad
    \kappa_4=r\sin\theta\,, \quad 
    \kappa_1=\sqrt{2-r^2\sin^2\phi_2}\,,
    \\
    & \kappa_3=\sqrt{2-r^2\cos^2\phi_2}\,, \quad 
    h=\frac{r^2}{2}\cos(2\phi_4)\,.
\end{split}
\end{equation}
The radial coordinate $r$ controls the common scale of the two vanishing gauge couplings, while $\theta$ controls their relative strengths. The remaining angular coordinates describe the correlated superpotential deformations allowed by conformality. Indeed, for sufficiently small but non-zero $r$, reality of the superpotential couplings requires $|h|\leq r^2\min(\sin^2\phi_2,\cos^2\phi_2)$, which translates into the constraint
\begin{equation}
    |\cos(2\phi_2)|+|\cos(2\phi_4)|\leq1\,.
\end{equation}
The symmetric radial trajectory corresponds to
\begin{equation}
    \theta=\phi_2=\phi_4=\frac{\pi}{4}\,,
\end{equation}
for which
\begin{equation}
    \kappa_2=\kappa_4=\frac{r}{\sqrt2}\,,
    \qquad
    \kappa_1=\kappa_3=\sqrt{2-\frac{r^2}{2}}\,,
    \qquad h=0\,.
\end{equation}
Along this trajectory the superpotential couplings are
\begin{equation}
    f_{2,4}^+=f_{1,3}^-=\frac{r}{\sqrt2}\,,
    \qquad
    f_{1,3}^+=f_{2,4}^-=\sqrt{2-\frac{r^2}{2}}\,.
\end{equation}
Hence the decoupling limit is $r\rightarrow0$, with
\begin{equation}
    g_2,g_4\rightarrow0\,,
    \qquad
    f_{2,4}^+,f_{1,3}^-\rightarrow0\,,
    \qquad
    f_{1,3}^+,f_{2,4}^-\rightarrow\sqrt2\,.
\end{equation}

In the coordinates $(g_0,r,\theta,\phi_2,\phi_4)$, the Zamolodchikov metric on the symmetric trajectory near the decoupling locus behaves as
\begin{equation}
    g_{IJ}=
    \begin{pmatrix}
        \frac{1}{g_0^2} & \frac{1}{2g_0r} & 0&0&0\\[2mm]
        \frac{1}{2g_0r} & \frac{1}{2r^2} & 0&0&0\\[2mm]
        0&0&\frac12&0&0\\
        0&0&0&2g_0^2r^2&0\\
        0&0&0&0&2g_0^2r^2
    \end{pmatrix}
    +\ldots\,.
\end{equation}
The $r$ and $\theta$ directions control the gluing of the decoupled nodes, while the two angular superpotential directions $\phi_2$, $\phi_4$ collapse. Restricting to the interacting endpoint therefore leaves the one-dimensional metric
\begin{equation}
    ds_{\rm dec}^2=
   \frac{1}{2g_0^2}
    dg_0\,d\bar g_0\,.
\end{equation}
The corresponding exactly marginal operator is
\begin{equation}
\begin{split}
    \mathcal O_{\rm dec}
   & =
    \lim_{r\to0}
    \left(
        \mathcal O_{g_0}
        -\frac{r}{g_0}\mathcal O_r
    \right), \\
    & = \sum_{i=1,3}  \left( \frac{1}{4 g_0^3}\Tr_i(\lambda^\alpha\lambda_{\alpha})+\sqrt{2}\Tr_{i}(XYZ)-  \sqrt{2} \Tr_{i+1} (XZY)\right) \, ,
    \label{Eq:Odec_2}
\end{split}
\end{equation}
which is the same as \eqref{Eq:O_Dec_inherited}. The remaining interacting gauge group is
\begin{equation}
    \text{SU}(N)_1\times \text{SU}(N)_3\,.
\end{equation}
At the decoupling locus the flavour symmetry is enhanced. In particular it is easy to see that the inherited superpotential deformation preserves two $\text{SU}(2N)$ global symmetries, where the $\mathfrak{X} $ multiplets are defined as in \eqref{Eq:Xfrak}
\begin{equation}
\begin{split}
   & \mathfrak{X}_{1 A} = \begin{pmatrix}
        X_{14} & Y_{12}
    \end{pmatrix} \,, \quad  \mathfrak{X}^{A}_{\phantom{A} 3} = \begin{pmatrix}
        Y_{43} \\ -X_{23}
    \end{pmatrix} \,, \\
    & \mathfrak{X}_{3 \dot A} = \begin{pmatrix}
        X_{32} & Y_{34}
    \end{pmatrix} \,, \quad  \mathfrak{X}^{\dot A}_{\phantom{\alpha} 1} = \begin{pmatrix}
        Y_{21} \\ -X_{41}
    \end{pmatrix} \,,
\end{split}
\end{equation}
and $A, \dot A$ are the two $\text{SU}(2N)$ indices respectively.
The resulting interacting theory coincides with the theory obtained from the $\Zb_4$ orbifold by decoupling half of its quiver. Its conformal manifold is complex one-dimensional and is parametrised by the unique marginal direction $\mathcal{O}_{\rm dec}$ \eqref{Eq:Odec_2}.

\item The final inequivalent limit consists of an overall decoupling in which all fields become free. The same comments as in the $\mathbb{Z}_4$ case apply.

\end{itemize}

\subsection{Conformal manifold of the common remainder theory}\label{App:decoupled}
Complementary to following the flow of the marginal deformations along the decoupling limit, we can also follow the invariant coordinates. In the $\Zb_4$ theory we assumed that the coupling matrices $\Lambda_i$ have non-vanishing determinants in order to construct a non-singular invariant from $H$. At the decoupling point, choosing the representative \eqref{Eq:Z4-lambda-section} with $g_2=h=0$ implies $\Lambda_2=\Lambda_4=0$ and hence $H=0$. This leads to a singular coordinate \eqref{Eq:Z4-superpotential-invariant}. Turning on $h\neq 0$ does not improve the situation, since this non-vanishing value would turn on interactions involving decoupled chiral fields, which do not exist in the decoupled theory. In addition to reaching the boundary of the coordinate patch for $I_W$, the invariant coordinate $I_{24}$ \eqref{Eq:Z4-gauge-invariants} related to the decoupling limit vanishes. A transverse direction to this zero locus would glue back the decoupled sector, so we should discard this direction when considering the remainder theory. These arguments again lead us to expect a one-complex-dimensional conformal manifold. A similar analysis holds also for the  two-node decoupling limit of the $\Zb_2 \times \Zb_2$ theory. We support this intuition by repeating the direct construction of the conformal manifold for the remainder theory.

Using the doublet notation \eqref{eq:doublet2} for representing bifundamentals between the enhanced $\text{SU}(2N)$ flavour symmetries, we can write two families of marginal superpotential couplings as 
\begin{equation}
    W= \mathfrak{X}_1^T \Lambda_A \mathfrak{X}_2 Z_{31} + \mathfrak{X}_3^T \Lambda_B\mathfrak{X}_4 Z_{13},
    \label{Eq:App_W_dec}
\end{equation}
with $2N \times 2N$ coupling matrices $\Lambda_A, \Lambda_B$. We then have $8 N^2$ marginal superpotential deformations and $2$ gauge-coupling deformations, $\tau_1, \tau_3$, for a total of $8N^2 +2$ marginal operators at the free point.
The flavour symmetry group at the free point ($g_0=0$) is
\begin{equation}
    \text{SU}(2N)^4 \times \text{U}(1)^6 \,,
\end{equation}
where the non-Abelian part arises due to an enhancement between the $\text{SU}(2)$ global symmetry of the $\mathfrak{X}_i$ doublets and the decoupled $\text{SU}(N)$ gauge groups. The six Abelian factors rotate the phases of the four $\mathfrak{X}$ fields and the two $Z_i$ bifundamentals.

\paragraph{Abelian transformations and invariant coordinates}
Under the Abelian transformations 
\begin{equation}
 \mathfrak{X}_i\longmapsto e^{x_i}\mathfrak{X}_i\,,
 \qquad Z_{i,i+2}\longmapsto e^{\zeta_i}Z_{i,i+2}\,,
\end{equation}
the superpotential blocks pick up the following phases
\begin{equation}
\begin{split}
& {\cal S}_A=x_1+x_{2}+\zeta_{3}\,,
 \qquad \Lambda_A \longmapsto e^{-{\cal S}_A}\Lambda_A \,,\\
 & {\cal S}_B=x_3+x_{4}+\zeta_{1}\,,
 \qquad \Lambda_B \longmapsto e^{-{\cal S}_B}\Lambda_B \,.
 \label{Eq:dec-superpotential-weight}
 \end{split}
\end{equation}
The mixed anomaly with the $i$-th gauge group is
\begin{equation}
 {\cal A}_i=2x_i+2x_{i-1}+\zeta_i+\zeta_{i+2}\,,
 \label{Eq:dec-anomaly}
\end{equation}
where $i=1,3$.
Collecting the Abelian fugacities as $p = (x_1,x_2,x_3,x_4, \zeta_1,\zeta_3)^{T}$, these relations can be written as ${\cal A}=A_{\text{dec}}\, p$ and ${\cal S}=S_{\text{ dec}}\, p$, with
\begin{equation}
 A_{\text{dec}}=
 \begin{pmatrix}
  2&0&0&2&1&1\\
  0&2&2&0&1&1
 \end{pmatrix}\,,
 \qquad
 S_{\text{dec}}=
 \begin{pmatrix}
  1&1&0&0&0&1\\
  0&0&1&1&1&0\\
 \end{pmatrix}\,.
 \label{Eq:dec-AS-matrices}
\end{equation}
Since $\operatorname{rk}A=2$, $2$ Abelian symmetries are anomalous. The Abelian symmetries preserved by the superpotential belong to $\ker A\cap\ker S$. A convenient basis in the charge space is
\begin{align}
 p_q&=\frac{1}{2}(1,1,1,1,-2,-2)\,,\\
 p_b&=(0,1,0,1,-1,-1)\,,\\
 p_c&=(0,0,1,1,-2,0)\,.
\end{align}
This basis is the one reported in Table \ref{Tab:Dec_Abe_fin}.
As already stated before, the superpotential deformations, charged as bifundamentals under the non-Abelian $\text{SU}(2N)^4$ flavour group, break 
\begin{equation}
 \text{SU}(2N)_{12}\times \text{SU}(2N)_{23}
 \longrightarrow \text{SU}(2N)_{13}\,,
\end{equation}
and similarly
\begin{equation}
 \text{SU}(2N)_{34}\times \text{SU}(2N)_{41}
 \longrightarrow \text{SU}(2N)_{31}\,.
\end{equation}
Thus $
 2((2N)^2-1)$ non-Abelian currents and 3 Abelian currents are broken. They remove $8N^2+1$ marginal combinations, leaving
\begin{equation}
\dim_{\mathbb C}{\cal M}_{\rm dec}=1\,.
 \label{Eq:App_dec-dimension}
\end{equation}

In order to construct the associated invariant coordinate we note that the anomalous $\text{U}(1)$ symmetries act on the exponentiated holomorphic gauge couplings as
\begin{equation}
 q_i:= e^{2\pi i\tau_i}\longmapsto e^{N{\cal A}_i}q_i.
 \label{Eq:dec-q-transformation}
\end{equation}
We can again construct a baryonic invariant of the bifundamentals $\Lambda_{A,B}$  by taking the determinant of those matrices $w_{A,B}:=\det\Lambda_{ A,B}$. Since
$w_{A,B} \mapsto e^{-2 N{\cal S}_{A,B}} w_{A,B}$ and
\begin{equation}
 {\cal A}_1+{\cal A}_3=2({\cal S}_A+{\cal S}_B),
\end{equation}
the unique invariant function is
\begin{equation}
 I_{\text{dec}}=q_1 \,q_3 \,w_A \,w_B\,.
 \label{Eq:dec-invariant}
\end{equation}
Hence $I_{\text{dec}}$ provides one local coordinate on the quotient. We now turn to the associated representative marginal operator we can insert in the Lagrangian, using the field content in Table \ref{Tab:Dec_Abe_fin}.

\paragraph{An explicit parametrisation}
Using the complexified non-Abelian flavour transformations we can recast the coupling matrices $\Lambda_{\Am}, \Lambda_{\Bm}$ in \eqref{Eq:App_W_dec} in the diagonal form

\begin{equation}
 \Lambda_{\cal A}=y_{\cal A}\mathbf 1_{2N},
 \qquad
 \Lambda_{\cal B}=y_{\cal B}\mathbf 1_{2N}.
 \label{Eq:App_dec-representative}
\end{equation}
In this representation, the flavour-singlet operators are simply
\begin{align}
\mathfrak A &:= \delta^{a}{}_{\tilde b}\Tr\!\left(\mathfrak X_{1\,a}\mathfrak X_{2}^{\,\tilde b}Z_{31}\right), 
 \label{Eq:App_dec-A-singlet}\\
 \mathfrak B &:= \delta^{u}{}_{\tilde v}\Tr\!\left(\mathfrak X_{3\,u}\mathfrak X_{4}^{\,\tilde v}Z_{13}\right).
 \label{Eq:App_dec-B-singlet}
\end{align}
Here the Kronecker tensors identify the two flavour spaces within each pair and are invariant under the corresponding diagonal groups $\text{SU}(2N)_{13}$ and $\text{SU}(2N)_{31}$. The superpotential becomes
\begin{equation}
 W_{\rm dec}
 =
 y_{\cal A}\mathfrak{A}+y_{\cal B}\mathfrak{B}\,,
 \label{Eq:App_dec-W-representative}
\end{equation}
while the invariant coordinate reads
\begin{equation}
 I_{\rm dec}
 =
 e^{2 \pi i (\tau_1 + \tau_3)}(y_{\cal A}y_{\cal B})^{2N}.
 \label{Eq:dec-invariant-representative}
\end{equation}
To make contact with the decoupling limit of the interpolating theory, we may choose the symmetric representative on the perturbative real slice, for which the conformality conditions take the simple form
\begin{equation}
 y_{\cal A}=y_{\cal B}=g,
 \qquad
 \tau_1=\tau_3=\tau(g).
 \label{Eq:App_dec-physical-section}
\end{equation} 
Around a reference point $g$ we may vary
\begin{equation}
 g\to g+\delta g.
\end{equation}
Again denoting
 ${\cal G}_a:=
 \tfrac{\partial{\cal L}_{\rm kin}}{\partial\tau_a}$ we can immediately identify the corresponding marginal operator as
\begin{equation}
 {\cal O}_{\rm dec}
 =
-\frac{8\pi i}{g^3}({\cal G}_1+{\cal G}_3)
 +\mathfrak{A}+\mathfrak{B}.
 \label{Eq:App_dec-exactly-marginal}
\end{equation}
This operator changes the invariant coordinate $I_{\rm dec}$ and represents the unique exactly marginal direction.

\paragraph{Absence of an interacting single-node SQCD cusp}
One may wonder why we are not able to decouple all but one gauge node in order to arrive at $\mathcal{N}=1$ SQCD. After the first decoupling $g_2\to0$, the unique invariant coordinate is $I_{\rm dec}$. The relative gauge coupling is not invariant.  Indeed, consider the complexified flavour transformation
\begin{equation}
 x_{1}=\varepsilon\,,
 \qquad
 x_{2}=-\varepsilon\,,
\end{equation}
with all other parameters vanishing.  Since
${\cal S}_{\cal A}={\cal S}_{\cal B}=0$, the superpotential
coefficients are unchanged, while
\begin{equation}
 q_1\longmapsto e^{2N\varepsilon}q_1\,,
 \qquad
 q_3\longmapsto e^{-2N\varepsilon}q_3\,.
 \label{Eq:dec-relative-orbit}
\end{equation}
For any finite non-zero $q_1,q_3$, choosing
\begin{equation}
 \varepsilon
 =
 \frac{1}{4N}\log\frac{q_3}{q_1}
\end{equation}
brings the two couplings to the symmetric representative
\begin{equation}
 q_1'=q_3'=\sqrt{q_1 q_3}.
\end{equation}
Therefore $q_1/q_3$ only parametrises a complexified flavour orbit, whereas $q_1 q_3$, dressed by the superpotential couplings as in \eqref{Eq:dec-invariant}, is the physical coordinate.  The infinitesimal relative deformation is therefore a current descendant,
\begin{equation}
 \frac{N}{\pi i}
 \left({\cal G}_1-{\cal G}_3\right)
 =
 \frac14\bar D^2J_-.
 \label{Eq:dec-relative-descendant}
\end{equation}
The same fact can be checked directly from the perturbative beta functions. Setting
\begin{equation}
 g_3=g_1+\delta g,
 \qquad |\delta g|\ll g_1,
\end{equation}
using the perturbative beta functions derived in \textbf{Part I}~\cite{Mantegazza:2026rni} and taking the limit $g_2=g_4=0$, we find to linear order in $\delta g$ and at leading order in perturbation theory
\begin{equation}
    \mu\frac{d}{d\mu}\delta g
    =\beta_{g_3}-\beta_{g_1}
    =\frac{N^2g_1^4}{32\pi^4}\,\delta g+\cdots\,.
    \label{Eq:relative-gauge-flow}
\end{equation}
Treating $g_1$ as constant at this order gives
\begin{equation}
    \delta g(\mu)=\delta g(\mu_0)
    \left(\frac{\mu}{\mu_0}\right)^{\frac{N^2g_1^4}{32\pi^4}}\,.
\end{equation}
Hence $\delta g(\mu)\to0$ towards the infrared.  The asymmetric variation is therefore not an exactly marginal deformation: the RG flow returns to the symmetric conformal locus. This is just a manifestation of the known fact that non-exactly marginal operators become irrelevant in $\mathcal{N}=1$ supersymmetric theories \cite{Green:2010da}.

One may nevertheless ask what happens at the singular boundary
$q_3\to0$.  The transformation required to bring this configuration to the symmetric representative requires 
$\varepsilon\to-\infty$, so this is not a regular change of
coordinates but a boundary of the complexified orbit.  To obtain ordinary single-node SQCD, the cubic superpotential interactions must also be removed,
\begin{equation}
 y_{\cal A}=y_{\cal B}=0.
\end{equation}
The remaining $\text{SU}(N)_1$ gauge theory then has
\begin{equation}
 N_f=2N+N=3N
\end{equation}
flavours: the $\mathfrak X_{1},\mathfrak X_{4}$ multiplets provide $2N$ fundamental--antifundamental pairs, while $Z_{13}$ and $Z_{31}$ provide additional $N$ pairs after $\text{SU}(N)_3$ has become a flavour symmetry.
Studying the NSVZ beta function of this theory one can easily conclude that we can only make contact with $\mathcal{N}=1$ SQCD at its free conformal fixed point with $N_f=3N$ \cite{Seiberg:1994pq, Intriligator:1995au}. Consequently, no regular reparametrisation of the original conformal manifold can turn the relative gauge coupling into an additional exactly marginal coordinate. We have to depart from the conformal manifold (e.g. by Higgsing) in order to connect to interacting $\mathcal{N}=1$ SQCD.

\bibliography{biblio.bib}

@article{Calderon-Infante:2026zmd,
    author = "Calder{\'o}n-Infante, Jos{\'e} and Uranga, Angel M. and Valenzuela, Irene",
    title = "{The hitchhiker's guide to tensionless string limits in 4d SCFTs}",
    eprint = "2607.12019",
    archivePrefix = "arXiv",
    primaryClass = "hep-th",
    reportNumber = "CALT-TH 2026-029, IFT-UAM/CSIC-26-82, CERN-TH-2026-167",
    doi = "10.1007/JHEP11(2026)116",
    journal = "JHEP",
    volume = "11",
    pages = "116",
    year = "2026"
}

@article{Pomoni:2019oib,
    author = "Pomoni, Elli",
    title = "{4D $\mathcal{N}=2$ SCFTs and spin chains}",
    eprint = "1912.00870",
    archivePrefix = "arXiv",
    primaryClass = "hep-th",
    reportNumber = "DESY-19-212",
    doi = "10.1088/1751-8121/ab7f66",
    journal = "J. Phys. A",
    volume = "53",
    number = "28",
    pages = "283005",
    year = "2020"
}

@article{Pomoni:2013poa,
    author = "Pomoni, Elli",
    title = "{Integrability in N=2 superconformal gauge theories}",
    eprint = "1310.5709",
    archivePrefix = "arXiv",
    primaryClass = "hep-th",
    reportNumber = "DESY-13-175",
    doi = "10.1016/j.nuclphysb.2015.01.006",
    journal = "Nucl. Phys. B",
    volume = "893",
    pages = "21--53",
    year = "2015"
}

@article{Pomoni:2011jj,
    author = "Pomoni, Elli and Sieg, Christoph",
    title = "{From N=4 gauge theory to N=2 conformal QCD: three-loop mixing of scalar composite operators}",
    eprint = "1105.3487",
    archivePrefix = "arXiv",
    primaryClass = "hep-th",
    month = "5",
    year = "2011"
}

@article{Palti:2019pca,
    author = "Palti, Eran",
    title = "{The Swampland: Introduction and Review}",
    eprint = "1903.06239",
    archivePrefix = "arXiv",
    primaryClass = "hep-th",
    reportNumber = "MPP-2019-53",
    doi = "10.1002/prop.201900037",
    journal = "Fortsch. Phys.",
    volume = "67",
    number = "6",
    pages = "1900037",
    year = "2019"
}

@article{Gaiotto:2012xa,
    author = "Gaiotto, Davide and Rastelli, Leonardo and Razamat, Shlomo S.",
    title = "{Bootstrapping the superconformal index with surface defects}",
    eprint = "1207.3577",
    archivePrefix = "arXiv",
    primaryClass = "hep-th",
    doi = "10.1007/JHEP01(2013)022",
    journal = "JHEP",
    volume = "01",
    pages = "022",
    year = "2013"
}

@article{Intriligator:1995au,
    author = "Intriligator, Kenneth A. and Seiberg, N.",
    editor = "Zichichi, A.",
    title = "{Lectures on supersymmetric gauge theories and electric-magnetic duality}",
    eprint = "hep-th/9509066",
    archivePrefix = "arXiv",
    reportNumber = "RU-95-48, IASSNS-HEP-95-70",
    doi = "10.1016/0920-5632(95)00626-5",
    journal = "Nucl. Phys. B Proc. Suppl.",
    volume = "45BC",
    pages = "1--28",
    year = "1996"
}

@article{Seiberg:1994pq,
    author = "Seiberg, N.",
    title = "{Electric - magnetic duality in supersymmetric nonAbelian gauge theories}",
    eprint = "hep-th/9411149",
    archivePrefix = "arXiv",
    reportNumber = "RU-94-82, IASSNS-HEP-94-98",
    doi = "10.1016/0550-3213(94)00023-8",
    journal = "Nucl. Phys. B",
    volume = "435",
    pages = "129--146",
    year = "1995"
}

@article{Calderon-Infante:2024oed,
    author = "Calder{\'o}n-Infante, Jos{\'e} and Valenzuela, Irene",
    title = "{Tensionless string limits in 4d conformal manifolds}",
    eprint = "2410.07309",
    archivePrefix = "arXiv",
    primaryClass = "hep-th",
    reportNumber = "CERN-TH-2024-165, IFT-UAM/CSIC-24-141",
    doi = "10.1007/JHEP08(2025)165",
    journal = "JHEP",
    volume = "08",
    pages = "165",
    year = "2025"
}

@article{Cordova:2016xhm,
    author = "Cordova, Clay and Dumitrescu, Thomas T. and Intriligator, Kenneth",
    title = "{Deformations of Superconformal Theories}",
    eprint = "1602.01217",
    archivePrefix = "arXiv",
    primaryClass = "hep-th",
    doi = "10.1007/JHEP11(2016)135",
    journal = "JHEP",
    volume = "11",
    pages = "135",
    year = "2016"
}

@article{Aharony:2003sx,
    author = "Aharony, Ofer and Marsano, Joseph and Minwalla, Shiraz and Papadodimas, Kyriakos and Van Raamsdonk, Mark",
    editor = "Doebner, H. D. and Dobrev, V. K.",
    title = "{The Hagedorn - deconfinement phase transition in weakly coupled large N gauge theories}",
    eprint = "hep-th/0310285",
    archivePrefix = "arXiv",
    reportNumber = "WIS-29-03-DPP",
    doi = "10.4310/ATMP.2004.v8.n4.a1",
    journal = "Adv. Theor. Math. Phys.",
    volume = "8",
    pages = "603--696",
    year = "2004"
}

@article{Sundborg:1999ue,
    author = "Sundborg, Bo",
    title = "{The Hagedorn transition, deconfinement and N=4 SYM theory}",
    eprint = "hep-th/9908001",
    archivePrefix = "arXiv",
    reportNumber = "USITP-99-06",
    doi = "10.1016/S0550-3213(00)00044-4",
    journal = "Nucl. Phys. B",
    volume = "573",
    pages = "349--363",
    year = "2000"
}

@article{Gadde:2011uv,
    author = "Gadde, Abhijit and Rastelli, Leonardo and Razamat, Shlomo S. and Yan, Wenbin",
    title = "{Gauge Theories and Macdonald Polynomials}",
    eprint = "1110.3740",
    archivePrefix = "arXiv",
    primaryClass = "hep-th",
    reportNumber = "YITP-SB-11-30",
    doi = "10.1007/s00220-012-1607-8",
    journal = "Commun. Math. Phys.",
    volume = "319",
    pages = "147--193",
    year = "2013"
}

@article{Baume:2026svx,
    author = "Baume, Florent and Mantegazza, Fabio",
    title = "{Group Theory and the CFT Distance Conjecture: $\mathcal{N}=2$ Tensionless Strings Have No (Co)Weight}",
    eprint = "2607.12014",
    archivePrefix = "arXiv",
    primaryClass = "hep-th",
    reportNumber = "ZMP-HH/26-12, DESY-26-077",
    month = "7",
    year = "2026"
}

@article{Romelsberger:2005eg,
    author = "Romelsberger, Christian",
    title = "{Counting chiral primaries in N = 1, d=4 superconformal field theories}",
    eprint = "hep-th/0510060",
    archivePrefix = "arXiv",
    doi = "10.1016/j.nuclphysb.2006.03.037",
    journal = "Nucl. Phys. B",
    volume = "747",
    pages = "329--353",
    year = "2006"
}

@article{Kim:2019yrz,
    author = "Kim, Joonho and Kim, Seok and Song, Jaewon",
    title = "{A 4d $ \mathcal{N} $ = 1 Cardy Formula}",
    eprint = "1904.03455",
    archivePrefix = "arXiv",
    primaryClass = "hep-th",
    reportNumber = "KIAS-P19015, SNUTP19-002",
    doi = "10.1007/JHEP01(2021)025",
    journal = "JHEP",
    volume = "01",
    pages = "025",
    year = "2021"
}

@article{DiPietro:2014bca,
    author = "Di Pietro, Lorenzo and Komargodski, Zohar",
    title = "{Cardy formulae for SUSY theories in $d =$ 4 and $d =$ 6}",
    eprint = "1407.6061",
    archivePrefix = "arXiv",
    primaryClass = "hep-th",
    doi = "10.1007/JHEP12(2014)031",
    journal = "JHEP",
    volume = "12",
    pages = "031",
    year = "2014"
}

@article{Cachazo:2002ry,
    author = "Cachazo, Freddy and Douglas, Michael R. and Seiberg, Nathan and Witten, Edward",
    title = "{Chiral rings and anomalies in supersymmetric gauge theory}",
    eprint = "hep-th/0211170",
    archivePrefix = "arXiv",
    reportNumber = "RUNHETC-2002-45",
    doi = "10.1088/1126-6708/2002/12/071",
    journal = "JHEP",
    volume = "12",
    pages = "071",
    year = "2002"
}

@article{Konishi:1985tu,
    author = "Konishi, Ken-ichi and Shizuya, Ken-ichi",
    title = "{Functional Integral Approach to Chiral Anomalies in Supersymmetric Gauge Theories}",
    reportNumber = "IFUP-TH-5-85",
    doi = "10.1007/BF02724227",
    journal = "Nuovo Cim. A",
    volume = "90",
    pages = "111",
    year = "1985"
}

@article{Konishi:1983hf,
    author = "Konishi, K.",
    title = "{Anomalous Supersymmetry Transformation of Some Composite Operators in SQCD}",
    reportNumber = "CERN-TH-3732",
    doi = "10.1016/0370-2693(84)90311-3",
    journal = "Phys. Lett. B",
    volume = "135",
    pages = "439--444",
    year = "1984"
}

@inproceedings{Terning:2003th,
    author = "Terning, John",
    title = "{TASI 2002 lectures: Nonperturbative supersymmetry}",
    booktitle = "{Theoretical Advanced Study Institute in Elementary Particle Physics (TASI 2002): Particle Physics and Cosmology: The Quest for Physics Beyond the Standard Model(s)}",
    eprint = "hep-th/0306119",
    archivePrefix = "arXiv",
    pages = "343--443",
    month = "6",
    year = "2003"
}

@article{Razamat:2020pra,
    author = "Razamat, Shlomo S. and Sabag, Evyatar and Zafrir, Gabi",
    title = "{Weakly coupled conformal manifolds in 4d}",
    eprint = "2004.07097",
    archivePrefix = "arXiv",
    primaryClass = "hep-th",
    doi = "10.1007/JHEP06(2020)179",
    journal = "JHEP",
    volume = "06",
    pages = "179",
    year = "2020"
}

@article{Green:2010da,
    author = "Green, Daniel and Komargodski, Zohar and Seiberg, Nathan and Tachikawa, Yuji and Wecht, Brian",
    title = "{Exactly Marginal Deformations and Global Symmetries}",
    eprint = "1005.3546",
    archivePrefix = "arXiv",
    primaryClass = "hep-th",
    doi = "10.1007/JHEP06(2010)106",
    journal = "JHEP",
    volume = "06",
    pages = "106",
    year = "2010"
}

@article{Mantegazza:2026spd,
    author = "Mantegazza, Fabio and Marchetto, Enrico and Pomoni, Elli and Skrzypek, Torben and Weigand, Timo",
    title = "{Multiplet recombination and the CFT Distance Conjecture}",
    eprint = "2603.02304",
    archivePrefix = "arXiv",
    primaryClass = "hep-th",
    reportNumber = "DESY-26-026 , ZMP-HH/26-2",
    doi = "10.1007/JHEP06(2026)204",
    journal = "JHEP",
    volume = "06",
    pages = "204",
    year = "2026"
}

@article{Cordova:2016emh,
    author = "Cordova, Clay and Dumitrescu, Thomas T. and Intriligator, Kenneth",
    title = "{Multiplets of Superconformal Symmetry in Diverse Dimensions}",
    eprint = "1612.00809",
    archivePrefix = "arXiv",
    primaryClass = "hep-th",
    doi = "10.1007/JHEP03(2019)163",
    journal = "JHEP",
    volume = "03",
    pages = "163",
    year = "2019"
}

@article{Rastelli:2016tbz,
    author = "Rastelli, Leonardo and Razamat, Shlomo S.",
    title = "{The supersymmetric index in four dimensions}",
    eprint = "1608.02965",
    archivePrefix = "arXiv",
    primaryClass = "hep-th",
    doi = "10.1088/1751-8121/aa76a6",
    journal = "J. Phys. A",
    volume = "50",
    number = "44",
    pages = "443013",
    year = "2017"
}

@article{Ooguri:2006in,
    author = "Ooguri, Hirosi and Vafa, Cumrun",
    title = "{On the Geometry of the String Landscape and the Swampland}",
    eprint = "hep-th/0605264",
    archivePrefix = "arXiv",
    reportNumber = "CALT-68-2600, HUTP-06-A017",
    doi = "10.1016/j.nuclphysb.2006.10.033",
    journal = "Nucl. Phys. B",
    volume = "766",
    pages = "21--33",
    year = "2007"
}

@article{Nakayama:2005mf,
    author = "Nakayama, Yu",
    title = "{Index for orbifold quiver gauge theories}",
    eprint = "hep-th/0512280",
    archivePrefix = "arXiv",
    reportNumber = "UT-05-22",
    doi = "10.1016/j.physletb.2006.03.045",
    journal = "Phys. Lett. B",
    volume = "636",
    pages = "132--136",
    year = "2006"
}

@article{Bourton:2020rfo,
    author = "Bourton, Thomas and Pini, Alessandro and Pomoni, Elli",
    title = "{The Coulomb and Higgs branches of $ \mathcal{N} $ = 1 theories of Class $ {\mathcal{S}}_k $}",
    eprint = "2011.01587",
    archivePrefix = "arXiv",
    primaryClass = "hep-th",
    doi = "10.1007/JHEP02(2021)137",
    journal = "JHEP",
    volume = "02",
    pages = "137",
    year = "2021"
}

@article{Calderon-Infante:2026rkj,
    author = "Calder{\'o}n-Infante, Jos{\'e} and Mohseni, Amineh",
    title = "{The CFT distance conjecture and tensionless string limits in $ \mathcal{N} $ = 2 quiver gauge theories}",
    eprint = "2601.08909",
    archivePrefix = "arXiv",
    primaryClass = "hep-th",
    doi = "10.1007/JHEP04(2026)105",
    journal = "JHEP",
    volume = "04",
    pages = "105",
    year = "2026"
}

@article{Lee:2019wij,
	title        = {{Emergent strings from infinite distance limits}},
	author       = {Lee, Seung-Joo and Lerche, Wolfgang and Weigand, Timo},
	year         = 2022,
	journal      = {JHEP},
	volume       = {02},
	pages        = 190,
	doi          = {10.1007/JHEP02(2022)190},
	eprint       = {1910.01135},
	archiveprefix = {arXiv},
	primaryclass = {hep-th},
	reportnumber = {CERN-TH-2019-159}
}

@article{Perlmutter:2020buo,
	title        = {{A CFT distance conjecture}},
	author       = {Perlmutter, Eric and Rastelli, Leonardo and Vafa, Cumrun and Valenzuela, Irene},
	year         = 2021,
	journal      = {JHEP},
	volume       = 10,
	pages        = {070},
	doi          = {10.1007/JHEP10(2021)070},
	eprint       = {2011.10040},
	archiveprefix = {arXiv},
	primaryclass = {hep-th}
}

@article{Kim:2018lfo,
    author = "Kim, Hee-Cheol and Razamat, Shlomo S. and Vafa, Cumrun and Zafrir, Gabi",
    title = "{Compactifications of ADE conformal matter on a torus}",
    eprint = "1806.07620",
    archivePrefix = "arXiv",
    primaryClass = "hep-th",
    doi = "10.1007/JHEP09(2018)110",
    journal = "JHEP",
    volume = "09",
    pages = "110",
    year = "2018"
}

@article{Beem:2012yn,
    author = "Beem, Christopher and Gadde, Abhijit",
    title = "{The $N=1$ superconformal index for class $S$ fixed points}",
    eprint = "1212.1467",
    archivePrefix = "arXiv",
    primaryClass = "hep-th",
    doi = "10.1007/JHEP04(2014)036",
    journal = "JHEP",
    volume = "04",
    pages = "036",
    year = "2014"
}

@article{Bobev:2021yya,
    author = "Bobev, Nikolay and Gautason, Fridrik Freyr and van Muiden, Jesse",
    title = "{The holographic conformal manifold of 3d $ \mathcal{N} $ = 2 S-fold SCFTs}",
    eprint = "2104.00977",
    archivePrefix = "arXiv",
    primaryClass = "hep-th",
    doi = "10.1007/JHEP07(2021)221",
    journal = "JHEP",
    volume = "07",
    number = "221",
    pages = "221",
    year = "2021"
}

@article{Bobev:2023bxs,
    author = "Bobev, Nikolay and Gautason, Fridrik Freyr and van Muiden, Jesse",
    title = "{The conformal manifold of S-folds in string theory}",
    eprint = "2312.13370",
    archivePrefix = "arXiv",
    primaryClass = "hep-th",
    doi = "10.1007/JHEP03(2024)167",
    journal = "JHEP",
    volume = "03",
    pages = "167",
    year = "2024"
}

@article{Ooguri:2024ofs,
    author = "Ooguri, Hirosi and Wang, Yifan",
    title = "{Universal bounds on CFT Distance Conjecture}",
    eprint = "2405.00674",
    archivePrefix = "arXiv",
    primaryClass = "hep-th",
    reportNumber = "CALT-TH 2024-015, IPMU 24-0011",
    doi = "10.1007/JHEP12(2024)154",
    journal = "JHEP",
    volume = "12",
    pages = "154",
    year = "2024"
}

@article{Baume:2020dqd,
	title        = {{Tackling the SDC in AdS with CFTs}},
	author       = {Baume, Florent and Calder\'on Infante, Jos\'e},
	year         = 2021,
	journal      = {JHEP},
	volume       = {08},
	pages        = {057},
	doi          = {10.1007/JHEP08(2021)057},
	eprint       = {2011.03583},
	archiveprefix = {arXiv},
	primaryclass = {hep-th},
	reportnumber = {IFT-UAM/CSIC-20-142}
}

@article{Gadde:2009dj,
	title        = {{The Veneziano Limit of N = 2 Superconformal QCD: Towards the String Dual of N = 2 SU(N(c)) SYM with N(f) = 2 N(c)}},
	author       = {Gadde, Abhijit and Pomoni, Elli and Rastelli, Leonardo},
	year         = 2009,
	month        = 12,
	eprint       = {0912.4918},
	archiveprefix = {arXiv},
	primaryclass = {hep-th},
	reportnumber = {YITP-SB-09-48}
}

@article{Dei:2024frl,
	title        = {{On Supergravity and Noncritical Strings}},
	author       = {Dei, Andrea and Ferrero, Pietro and Rastelli, Leonardo},
	year         = 2024,
	month        = 9,
	journal      = {JHEP},
	volume       = {01},
	pages        = 117,
	doi          = {10.1007/JHEP01(2025)117},
	eprint       = {2409.13806},
	archiveprefix = {arXiv},
	primaryclass = {hep-th}
}

@article{Liendo:2011xb,
    author = "Liendo, Pedro and Pomoni, Elli and Rastelli, Leonardo",
    title = "{The Complete One-Loop Dilation Operator of N=2 SuperConformal QCD}",
    eprint = "1105.3972",
    archivePrefix = "arXiv",
    primaryClass = "hep-th",
    reportNumber = "YITP-SB-11-16, HU-MATHEMATIK:-2011-9, HU-EP-11-23",
    doi = "10.1007/JHEP07(2012)003",
    journal = "JHEP",
    volume = "07",
    pages = "003",
    year = "2012"
}

@article{Tong:2002rq,
	title        = {{NS5-branes, T duality and world sheet instantons}},
	author       = {Tong, David},
	year         = 2002,
	journal      = {JHEP},
	volume       = {07},
	pages        = {013},
	doi          = {10.1088/1126-6708/2002/07/013},
	eprint       = {hep-th/0204186},
	archiveprefix = {arXiv},
	reportnumber = {MIT-CTP-3266}
}

@article{Callan:1991dj,
    author = "Callan, Jr., Curtis G. and Harvey, Jeffrey A. and Strominger, Andrew",
    title = "{World sheet approach to heterotic instantons and solitons}",
    reportNumber = "PUPT-1233, EFI-91-03, UCSB-TH-91-74",
    doi = "10.1016/0550-3213(91)90074-8",
    journal = "Nucl. Phys. B",
    volume = "359",
    pages = "611--634",
    year = "1991"
}

@article{Papadodimas:2009eu,
    author = "Papadodimas, Kyriakos",
    title = "{Topological Anti-Topological Fusion in Four-Dimensional Superconformal Field Theories}",
    eprint = "0910.4963",
    archivePrefix = "arXiv",
    primaryClass = "hep-th",
    doi = "10.1007/JHEP08(2010)118",
    journal = "JHEP",
    volume = "08",
    pages = "118",
    year = "2010"
}

@article{Baggio:2014ioa,
    author = "Baggio, Marco and Niarchos, Vasilis and Papadodimas, Kyriakos",
    title = "{tt$^{*}$ equations, localization and exact chiral rings in 4d $ \mathcal{N} $ =2 SCFTs}",
    eprint = "1409.4212",
    archivePrefix = "arXiv",
    primaryClass = "hep-th",
    reportNumber = "CCQCN-2014-38, CCTP-2014-15, CERN-PH-TH-2014-173",
    doi = "10.1007/JHEP02(2015)122",
    journal = "JHEP",
    volume = "02",
    pages = "122",
    year = "2015"
}

@article{Niarchos:2021iax,
    author = "Niarchos, Vasilis and Papadodimas, Kyriakos",
    title = {{On the K{\"a}hler-Hodge structure of superconformal manifolds}},
    eprint = "2112.11425",
    archivePrefix = "arXiv",
    primaryClass = "hep-th",
    doi = "10.1007/JHEP09(2022)104",
    journal = "JHEP",
    volume = "09",
    pages = "104",
    year = "2022"
}

@article{Dolan:2002zh,
    author = "Dolan, F. A. and Osborn, H.",
    title = "{On short and semi-short representations for four-dimensional superconformal symmetry}",
    eprint = "hep-th/0209056",
    archivePrefix = "arXiv",
    reportNumber = "DAMTP-02-114",
    doi = "10.1016/S0003-4916(03)00074-5",
    journal = "Annals Phys.",
    volume = "307",
    pages = "41--89",
    year = "2003"
}

@article{Kazama:1988qp,
    author = "Kazama, Yoichi and Suzuki, Hisao",
    title = "{New N=2 Superconformal Field Theories and Superstring Compactification}",
    reportNumber = "UT-KOMABA-88-8",
    doi = "10.1016/0550-3213(89)90250-2",
    journal = "Nucl. Phys. B",
    volume = "321",
    pages = "232--268",
    year = "1989"
}

@article{Gukov:1998kk,
    author = "Gukov, Sergei",
    title = "{Comments on N=2 AdS orbifolds}",
    eprint = "hep-th/9806180",
    archivePrefix = "arXiv",
    reportNumber = "PUPT-1800, ITEP-TH-33-98, LANDAU-98-TMP-2",
    doi = "10.1016/S0370-2693(98)01005-3",
    journal = "Phys. Lett. B",
    volume = "439",
    pages = "23--28",
    year = "1998"
}

@article{Gadde:2010zi,
    author = "Gadde, Abhijit and Pomoni, Elli and Rastelli, Leonardo",
    title = "{Spin Chains in $\mathcal{N}$=2 Superconformal Theories: From the $\mathbb{Z}_{2}$ Quiver to Superconformal QCD}",
    eprint = "1006.0015",
    archivePrefix = "arXiv",
    primaryClass = "hep-th",
    reportNumber = "YITP-SB-10-20",
    doi = "10.1007/JHEP06(2012)107",
    journal = "JHEP",
    volume = "06",
    pages = "107",
    year = "2012"
}

@article{Feng:2007ur,
    author = "Feng, Bo and Hanany, Amihay and He, Yang-Hui",
    title = "{Counting gauge invariants: The Plethystic program}",
    eprint = "hep-th/0701063",
    archivePrefix = "arXiv",
    doi = "10.1088/1126-6708/2007/03/090",
    journal = "JHEP",
    volume = "03",
    pages = "090",
    year = "2007"
}

@article{Kim:1985ez,
    author = "Kim, H. J. and Romans, L. J. and van Nieuwenhuizen, P.",
    title = "{The Mass Spectrum of Chiral N=2 D=10 Supergravity on S**5}",
    reportNumber = "ITP-SB-84-87",
    doi = "10.1103/PhysRevD.32.389",
    journal = "Phys. Rev. D",
    volume = "32",
    pages = "389",
    year = "1985"
}

@article{Kachru:1998ys,
    author = "Kachru, Shamit and Silverstein, Eva",
    title = "{4-D conformal theories and strings on orbifolds}",
    eprint = "hep-th/9802183",
    archivePrefix = "arXiv",
    reportNumber = "SLAC-PUB-7756, LBL-41440, LBNL-41440, UCB-PTH-98-12",
    doi = "10.1103/PhysRevLett.80.4855",
    journal = "Phys. Rev. Lett.",
    volume = "80",
    pages = "4855--4858",
    year = "1998"
}

@article{Skrzypek:2022cgg,
    author = "Skrzypek, Torben",
    title = "{Integrability treatment of AdS/CFT orbifolds}",
    eprint = "2211.03806",
    archivePrefix = "arXiv",
    primaryClass = "hep-th",
    doi = "10.1088/1751-8121/ace947",
    journal = "J. Phys. A",
    volume = "56",
    number = "34",
    pages = "345401",
    year = "2023"
}

@article{Bozkurt:2024tpz,
    author = "Bozkurt, Deniz N. and Nieto Garc{\'\i}a, Juan Miguel and Pomoni, Elli",
    title = "{Long-range to the rescue of Yang-Baxter}",
    eprint = "2408.03365",
    archivePrefix = "arXiv",
    primaryClass = "hep-th",
    reportNumber = "DESY-24-113, ZMP-HH/24-16",
    doi = "10.1016/j.nuclphysb.2026.117598",
    journal = "Nucl. Phys. B",
    volume = "1030",
    pages = "117598",
    year = "2026"
}

@article{Bozkurt:2025exl,
    author = "Bozkurt, Deniz N. and Nieto Garc{\'\i}a, Juan Miguel and Kong, Ziwen and Pomoni, Elli",
    title = "{Long-range to the rescue of Yang-Baxter II}",
    eprint = "2507.08934",
    archivePrefix = "arXiv",
    primaryClass = "hep-th",
    reportNumber = "DESY 25-083, ZMP-HH/25-10",
    doi = "10.1016/j.nuclphysb.2026.117659",
    journal = "Nucl. Phys. B",
    volume = "1031",
    pages = "117659",
    year = "2026"
}

@article{Pomoni:2021pbj,
    author = "Pomoni, Elli and Rabe, Randle and Zoubos, Konstantinos",
    title = "{Dynamical spin chains in 4D $ \mathcal{N} $ = 2 SCFTs}",
    eprint = "2106.08449",
    archivePrefix = "arXiv",
    primaryClass = "hep-th",
    reportNumber = "DESY-21-082, DESY 21-082",
    doi = "10.1007/JHEP08(2021)127",
    journal = "JHEP",
    volume = "08",
    pages = "127",
    year = "2021"
}

@article{Bertle:2024djm,
    author = "Bertle, Hanno and Pomoni, Elli and Zhang, Xinyu and Zoubos, Konstantinos",
    title = "{Hidden symmetries of 4D $ \mathcal{N} $ = 2 gauge theories}",
    eprint = "2411.11612",
    archivePrefix = "arXiv",
    primaryClass = "hep-th",
    reportNumber = "DESY-24-172",
    doi = "10.1007/JHEP02(2025)205",
    journal = "JHEP",
    volume = "02",
    pages = "205",
    year = "2025"
}

@article{Skrzypek:2021eue,
    author = "Skrzypek, Torben and Tseytlin, Arkady A.",
    title = "{On type 0 string theory in solvable RR backgrounds}",
    eprint = "2110.14683",
    archivePrefix = "arXiv",
    primaryClass = "hep-th",
    reportNumber = "Imperial-TP-AT-2021-05",
    doi = "10.1007/JHEP03(2022)173",
    journal = "JHEP",
    volume = "03",
    pages = "173",
    year = "2022"
}

@article{Dymarsky:2005uh,
    author = "Dymarsky, A. and Klebanov, I. R. and Roiban, R.",
    title = "{Perturbative search for fixed lines in large N gauge theories}",
    eprint = "hep-th/0505099",
    archivePrefix = "arXiv",
    reportNumber = "PUPT-2160",
    doi = "10.1088/1126-6708/2005/08/011",
    journal = "JHEP",
    volume = "08",
    pages = "011",
    year = "2005"
}

@article{Beisert:2003jj,
    author = "Beisert, Niklas",
    title = "{The complete one loop dilatation operator of N=4 superYang-Mills theory}",
    eprint = "hep-th/0307015",
    archivePrefix = "arXiv",
    reportNumber = "AEI-2003-056",
    doi = "10.1016/j.nuclphysb.2003.10.019",
    journal = "Nucl. Phys. B",
    volume = "676",
    pages = "3--42",
    year = "2004"
}

@article{Pomoni:2009joh,
    author = "Pomoni, Elli and Rastelli, Leonardo",
    title = "{Large N Field Theory and AdS Tachyons}",
    eprint = "0805.2261",
    archivePrefix = "arXiv",
    primaryClass = "hep-th",
    reportNumber = "YITP-SB-08-20",
    doi = "10.1088/1126-6708/2009/04/020",
    journal = "JHEP",
    volume = "04",
    pages = "020",
    year = "2009"
}

@article{Gukov:1998kn,
    author = "Gukov, Sergei and Rangamani, Mukund and Witten, Edward",
    title = "{Dibaryons, strings and branes in AdS orbifold models}",
    eprint = "hep-th/9811048",
    archivePrefix = "arXiv",
    reportNumber = "PUPT-1820, IASSNS-HEP-98-93, ITEP-TH-30-98",
    doi = "10.1088/1126-6708/1998/12/025",
    journal = "JHEP",
    volume = "12",
    pages = "025",
    year = "1998"
}

@article{Benvenuti:2006qr,
    author = "Benvenuti, Sergio and Feng, Bo and Hanany, Amihay and He, Yang-Hui",
    title = "{Counting BPS Operators in Gauge Theories: Quivers, Syzygies and Plethystics}",
    eprint = "hep-th/0608050",
    archivePrefix = "arXiv",
    doi = "10.1088/1126-6708/2007/11/050",
    journal = "JHEP",
    volume = "11",
    pages = "050",
    year = "2007"
}

@article{Benjamin:2023qsc,
    author = "Benjamin, Nathan and Lee, Jaeha and Ooguri, Hirosi and Simmons-Duffin, David",
    title = "{Universal asymptotics for high energy CFT data}",
    eprint = "2306.08031",
    archivePrefix = "arXiv",
    primaryClass = "hep-th",
    reportNumber = "CALT-TH 2023-014, IPMU 23-0020",
    doi = "10.1007/JHEP03(2024)115",
    journal = "JHEP",
    volume = "03",
    pages = "115",
    year = "2024"
}

@article{Polyakov:2004br,
    author = "Polyakov, A. M.",
    editor = "Shifman, M. and Vainshtein, A. and Wheater, J.",
    title = "{Conformal fixed points of unidentified gauge theories}",
    eprint = "hep-th/0405106",
    archivePrefix = "arXiv",
    reportNumber = "PUPT-2118",
    doi = "10.1142/S0217732304015129",
    journal = "Mod. Phys. Lett. A",
    volume = "19",
    pages = "1649--1660",
    year = "2004"
}

@article{Armoni:2004ub,
    author = "Armoni, A. and Shifman, M. and Veneziano, G.",
    title = "{Refining the proof of planar equivalence}",
    eprint = "hep-th/0412203",
    archivePrefix = "arXiv",
    reportNumber = "CERN-PH-TH-2004-248, SWAT-421, FTPI-MINN-04-33, UMN-TH-2320-04",
    doi = "10.1103/PhysRevD.71.045015",
    journal = "Phys. Rev. D",
    volume = "71",
    pages = "045015",
    year = "2005"
}

@article{Benvenuti:2005wi,
    author = "Benvenuti, Sergio and Hanany, Amihay",
    title = "{Conformal manifolds for the conifold and other toric field theories}",
    eprint = "hep-th/0502043",
    archivePrefix = "arXiv",
    reportNumber = "MIT-CTP-3597",
    doi = "10.1088/1126-6708/2005/08/024",
    journal = "JHEP",
    volume = "08",
    pages = "024",
    year = "2005"
}

@article{Butti:2007aq,
    author = "Butti, Agostino and Forcella, Davide and Martucci, Luca and Minasian, Ruben and Petrini, Michela and Zaffaroni, Alberto",
    title = "{On the geometry and the moduli space of beta-deformed quiver gauge theories}",
    eprint = "0712.1215",
    archivePrefix = "arXiv",
    primaryClass = "hep-th",
    reportNumber = "CERN-PH-TH-2007-235, BICOCCA-FT-07-16, SISSA-87-2007-EP, LMU-ASC-69-07",
    doi = "10.1088/1126-6708/2008/07/053",
    journal = "JHEP",
    volume = "07",
    pages = "053",
    year = "2008"
}

@article{Bashmakov:2016uqk,
    author = "Bashmakov, Vladimir and Bertolini, Matteo and Raj, Himanshu",
    title = "{Broken current anomalous dimensions, conformal manifolds, and renormalization group flows}",
    eprint = "1609.09820",
    archivePrefix = "arXiv",
    primaryClass = "hep-th",
    doi = "10.1103/PhysRevD.95.066011",
    journal = "Phys. Rev. D",
    volume = "95",
    number = "6",
    pages = "066011",
    year = "2017"
}

@article{Fang:2023wxa,
    author = "Fang, Yuanyuan and Feng, Jing and Xie, Dan",
    title = "{Three dimensional quotient singularity and 4d $ \mathcal{N} $ = 1 AdS/CFT correspondence}",
    eprint = "2310.15792",
    archivePrefix = "arXiv",
    primaryClass = "hep-th",
    doi = "10.1007/JHEP04(2026)214",
    journal = "JHEP",
    volume = "04",
    pages = "214",
    year = "2026"
}

@article{Gadde:2010te,
    author = "Gadde, Abhijit and Rastelli, Leonardo and Razamat, Shlomo S. and Yan, Wenbin",
    title = "{The Superconformal Index of the $E_{6}$ SCFT}",
    eprint = "1003.4244",
    archivePrefix = "arXiv",
    primaryClass = "hep-th",
    reportNumber = "YITP-SB-10-7",
    doi = "10.1007/JHEP08(2010)107",
    journal = "JHEP",
    volume = "08",
    pages = "107",
    year = "2010"
}

@article{Gadde:2011ik,
    author = "Gadde, Abhijit and Rastelli, Leonardo and Razamat, Shlomo S. and Yan, Wenbin",
    title = "{The 4d Superconformal Index from q-deformed 2d Yang-Mills}",
    eprint = "1104.3850",
    archivePrefix = "arXiv",
    primaryClass = "hep-th",
    reportNumber = "YITP-SB-11-13",
    doi = "10.1103/PhysRevLett.106.241602",
    journal = "Phys. Rev. Lett.",
    volume = "106",
    pages = "241602",
    year = "2011"
}

@article{Ashmore:2016oug,
    author = "Ashmore, Anthony and Gabella, Maxime and Gra{\~n}a, Mariana and Petrini, Michela and Waldram, Daniel",
    title = "{Exactly marginal deformations from exceptional generalised geometry}",
    eprint = "1605.05730",
    archivePrefix = "arXiv",
    primaryClass = "hep-th",
    reportNumber = "IMPERIAL-TP-16-DW-03, IPHT-T16-035",
    doi = "10.1007/JHEP01(2017)124",
    journal = "JHEP",
    volume = "01",
    pages = "124",
    year = "2017"
}

@article{Ashmore:2021mao,
    author = "Ashmore, Anthony and Petrini, Michela and Tasker, Edward L{\o}d{\o}en and Waldram, Daniel",
    title = "{Exactly Marginal Deformations and Their Supergravity Duals}",
    eprint = "2112.08375",
    archivePrefix = "arXiv",
    primaryClass = "hep-th",
    reportNumber = "Imperial/TP/21/ET/1",
    doi = "10.1103/PhysRevLett.128.191601",
    journal = "Phys. Rev. Lett.",
    volume = "128",
    number = "19",
    pages = "191601",
    year = "2022"
}

@article{Liendo:2011da,
    author = "Liendo, Pedro",
    title = "{Orientifold daughter of N=4 SYM and double-trace running}",
    eprint = "1107.3125",
    archivePrefix = "arXiv",
    primaryClass = "hep-th",
    reportNumber = "YITP-SB-11-22",
    doi = "10.1103/PhysRevD.86.105032",
    journal = "Phys. Rev. D",
    volume = "86",
    pages = "105032",
    year = "2012"
}

@article{Armoni:2007jt,
    author = "Armoni, Adi",
    title = "{Non-perturbative planar equivalence and the absence of closed string tachyons}",
    eprint = "hep-th/0703229",
    archivePrefix = "arXiv",
    doi = "10.1088/1126-6708/2007/04/046",
    journal = "JHEP",
    volume = "04",
    pages = "046",
    year = "2007"
}

@article{Bigazzi:2005md,
    author = "Bigazzi, F. and Casero, Roberto and Cotrone, A. L. and Kiritsis, E. and Paredes, Angel",
    title = "{Non-critical holography and four-dimensional CFT's with fundamentals}",
    eprint = "hep-th/0505140",
    archivePrefix = "arXiv",
    reportNumber = "CPHT-RR-019-0305, UB-ECM-PF-05-08, LPTHE-05-12",
    doi = "10.1088/1126-6708/2005/10/012",
    journal = "JHEP",
    volume = "10",
    pages = "012",
    year = "2005"
}

@article{Murthy:2006xt,
    author = "Murthy, Sameer and Troost, Jan",
    title = "{D-branes in non-critical superstrings and duality in N=1 gauge theories with flavor}",
    eprint = "hep-th/0606203",
    archivePrefix = "arXiv",
    reportNumber = "IC-2006-041, LPTENS-06-23",
    doi = "10.1088/1126-6708/2006/10/019",
    journal = "JHEP",
    volume = "10",
    pages = "019",
    year = "2006"
}

@article{Metsaev:2003cu,
    author = "Metsaev, R. R.",
    title = "{Massive totally symmetric fields in AdS(d)}",
    eprint = "hep-th/0312297",
    archivePrefix = "arXiv",
    reportNumber = "FIAN-TD-19-03",
    doi = "10.1016/j.physletb.2004.03.057",
    journal = "Phys. Lett. B",
    volume = "590",
    pages = "95--104",
    year = "2004"
}

@article{Baume:2023msm,
    author = "Baume, Florent and Calder{\'o}n-Infante, Jos{\'e}",
    title = "{On higher-spin points and infinite distances in conformal manifolds}",
    eprint = "2305.05693",
    archivePrefix = "arXiv",
    primaryClass = "hep-th",
    reportNumber = "CERN-TH-2023-067, ZMP-HH/23-6",
    doi = "10.1007/JHEP12(2023)163",
    journal = "JHEP",
    volume = "12",
    pages = "163",
    year = "2023"
}

@article{Lawrence:1998ja,
	title        = {{On conformal field theories in four-dimensions}},
	author       = {Lawrence, Albion E. and Nekrasov, Nikita and Vafa, Cumrun},
	year         = 1998,
	journal      = {Nucl. Phys. B},
	volume       = 533,
	pages        = {199--209},
	doi          = {10.1016/S0550-3213(98)00495-7},
	eprint       = {hep-th/9803015},
	archiveprefix = {arXiv},
	reportnumber = {HUTP-98-A015, ITEP-TH-15-98}
}

@article{Kinney:2005ej,
    author = "Kinney, Justin and Maldacena, Juan Martin and Minwalla, Shiraz and Raju, Suvrat",
    title = "{An Index for 4 dimensional super conformal theories}",
    eprint = "hep-th/0510251",
    archivePrefix = "arXiv",
    doi = "10.1007/s00220-007-0258-7",
    journal = "Commun. Math. Phys.",
    volume = "275",
    pages = "209--254",
    year = "2007"
}

@article{Callan:1991at,
    author = "Callan, Jr., Curtis G. and Harvey, Jeffrey A. and Strominger, Andrew",
    title = "{Supersymmetric string solitons}",
    eprint = "hep-th/9112030",
    archivePrefix = "arXiv",
    reportNumber = "EFI-91-66",
    month = "11",
    year = "1991"
}

@article{Dei:2025ilx,
    author = "Dei, Andrea and Martinec, Emil J.",
    title = "{On the string theory of a single NS5-brane}",
    eprint = "2506.22300",
    archivePrefix = "arXiv",
    primaryClass = "hep-th",
    doi = "10.1007/JHEP10(2025)059",
    journal = "JHEP",
    volume = "10",
    pages = "059",
    year = "2025"
}

@article{Aharony:2002tp,
    author = "Aharony, Ofer and Razamat, Shlomo S.",
    title = "{Exactly marginal deformations of N=4 SYM and of its supersymmetric orbifold descendants}",
    eprint = "hep-th/0204045",
    archivePrefix = "arXiv",
    doi = "10.1088/1126-6708/2002/05/029",
    journal = "JHEP",
    volume = "05",
    pages = "029",
    year = "2002"
}

@article{Bath:2026yeu,
    author = "Bath, Jarryd and Zoubos, Konstantinos",
    title = "{Spin chains for ADE quiver theories}",
    doi = "10.21468/scipostphys.21.4.091",
    journal = "SciPost Phys.",
    eprint = "2602.22065",
    archivePrefix = "arXiv",
    primaryClass = "hep-th",
    volume = "21",
    number = "4",
    pages = "091",
    year = "2026"
}

@article{Beisert:2010jr,
    author = "Beisert, Niklas and others",
    title = "{Review of AdS/CFT Integrability: An Overview}",
    eprint = "1012.3982",
    archivePrefix = "arXiv",
    primaryClass = "hep-th",
    reportNumber = "AEI-2010-175, CERN-PH-TH-2010-306, HU-EP-10-87, HU-MATH-2010-22, KCL-MTH-10-10, UMTG-270, UUITP-41-10",
    doi = "10.1007/s11005-011-0529-2",
    journal = "Lett. Math. Phys.",
    volume = "99",
    pages = "3--32",
    year = "2012"
}

@article{Lunin:2005jy,
    author = "Lunin, Oleg and Maldacena, Juan Martin",
    title = "{Deforming field theories with U(1) x U(1) global symmetry and their gravity duals}",
    eprint = "hep-th/0502086",
    archivePrefix = "arXiv",
    doi = "10.1088/1126-6708/2005/05/033",
    journal = "JHEP",
    volume = "05",
    pages = "033",
    year = "2005"
}

@article{Leigh:1995ep,
    author = "Leigh, Robert G. and Strassler, Matthew J.",
    title = "{Exactly marginal operators and duality in four-dimensional N=1 supersymmetric gauge theory}",
    eprint = "hep-th/9503121",
    archivePrefix = "arXiv",
    reportNumber = "RU-95-2",
    doi = "10.1016/0550-3213(95)00261-P",
    journal = "Nucl. Phys. B",
    volume = "447",
    pages = "95--136",
    year = "1995"
}

@article{Arkani-Hamed:1997qui,
    author = "Arkani-Hamed, Nima and Murayama, Hitoshi",
    title = "{Holomorphy, rescaling anomalies and exact beta functions in supersymmetric gauge theories}",
    eprint = "hep-th/9707133",
    archivePrefix = "arXiv",
    reportNumber = "LBL-40460, LBNL-40460, UCB-PTH-97-38",
    doi = "10.1088/1126-6708/2000/06/030",
    journal = "JHEP",
    volume = "06",
    pages = "030",
    year = "2000"
}

@article{Witten:1997sc,
    author = "Witten, Edward",
    title = "{Solutions of four-dimensional field theories via M-theory}",
    eprint = "hep-th/9703166",
    archivePrefix = "arXiv",
    reportNumber = "IASSNS-HEP-97-19",
    doi = "10.1016/S0550-3213(97)00416-1",
    journal = "Nucl. Phys. B",
    volume = "500",
    pages = "3--42",
    year = "1997"
}

@article{Franco:2005rj,
    author = "Franco, Sebastian and Hanany, Amihay and Kennaway, Kristian D. and Vegh, David and Wecht, Brian",
    title = "{Brane dimers and quiver gauge theories}",
    eprint = "hep-th/0504110",
    archivePrefix = "arXiv",
    reportNumber = "MIT-CTP-3619",
    doi = "10.1088/1126-6708/2006/01/096",
    journal = "JHEP",
    volume = "01",
    pages = "096",
    year = "2006"
}

@article{Feng:2005gw,
    author = "Feng, Bo and He, Yang-Hui and Kennaway, Kristian D. and Vafa, Cumrun",
    title = "{Dimer models from mirror symmetry and quivering amoebae}",
    eprint = "hep-th/0511287",
    archivePrefix = "arXiv",
    reportNumber = "HUTP-05-A0049",
    doi = "10.4310/ATMP.2008.v12.n3.a2",
    journal = "Adv. Theor. Math. Phys.",
    volume = "12",
    number = "3",
    pages = "489--545",
    year = "2008"
}

@article{Gregory:1997te,
    author = "Gregory, Ruth and Harvey, Jeffrey A. and Moore, Gregory W.",
    title = "{Unwinding strings and t duality of Kaluza-Klein and h monopoles}",
    eprint = "hep-th/9708086",
    archivePrefix = "arXiv",
    reportNumber = "DTP-97-31, EFI-97-26, YCTP-P15-97",
    doi = "10.4310/ATMP.1997.v1.n2.a6",
    journal = "Adv. Theor. Math. Phys.",
    volume = "1",
    pages = "283--297",
    year = "1997"
}

@article{Ooguri:1995wj,
    author = "Ooguri, Hirosi and Vafa, Cumrun",
    title = "{Two-dimensional black hole and singularities of CY manifolds}",
    eprint = "hep-th/9511164",
    archivePrefix = "arXiv",
    reportNumber = "HUTP-95-A045, LBL-37996, UCB-PTH-95-41",
    doi = "10.1016/0550-3213(96)00008-9",
    journal = "Nucl. Phys. B",
    volume = "463",
    pages = "55--72",
    year = "1996"
}

@article{Fotopoulos:2005cn,
    author = "Fotopoulos, Angelos and Niarchos, Vasilis and Prezas, Nikolaos",
    title = "{D-branes and SQCD in non-critical superstring theory}",
    eprint = "hep-th/0504010",
    archivePrefix = "arXiv",
    reportNumber = "CPHT-RR021-0305, CRE-TH-05-06, NEIP-05-04",
    doi = "10.1088/1126-6708/2005/10/081",
    journal = "JHEP",
    volume = "10",
    pages = "081",
    year = "2005"
}

@article{Klebanov:2004ya,
    author = "Klebanov, Igor R. and Maldacena, Juan Martin",
    title = "{Superconformal gauge theories and non-critical superstrings}",
    eprint = "hep-th/0409133",
    archivePrefix = "arXiv",
    reportNumber = "PUPT-2135",
    doi = "10.1142/S0217751X04020865",
    journal = "Int. J. Mod. Phys. A",
    volume = "19",
    pages = "5003--5016",
    year = "2004"
}

@article{Dorey:2002pq,
    author = "Dorey, Nick and Hollowood, Timothy J. and Kumar, S. Prem",
    title = "{S duality of the Leigh-Strassler deformation via matrix models}",
    eprint = "hep-th/0210239",
    archivePrefix = "arXiv",
    reportNumber = "SWAT-356",
    doi = "10.1088/1126-6708/2002/12/003",
    journal = "JHEP",
    volume = "12",
    pages = "003",
    year = "2002"
}

@article{Aharony:2002hx,
    author = "Aharony, Ofer and Kol, Barak and Yankielowicz, Shimon",
    title = "{On exactly marginal deformations of N=4 SYM and type IIB supergravity on AdS(5) x S**5}",
    eprint = "hep-th/0205090",
    archivePrefix = "arXiv",
    reportNumber = "WIS-17-02-DPP, TAUP-2703-02",
    doi = "10.1088/1126-6708/2002/06/039",
    journal = "JHEP",
    volume = "06",
    pages = "039",
    year = "2002"
}

@article{Minwalla:1997ka,
    author = "Minwalla, Shiraz",
    title = "{Restrictions imposed by superconformal invariance on quantum field theories}",
    eprint = "hep-th/9712074",
    archivePrefix = "arXiv",
    reportNumber = "PUPT-1748",
    doi = "10.4310/ATMP.1998.v2.n4.a4",
    journal = "Adv. Theor. Math. Phys.",
    volume = "2",
    pages = "783--851",
    year = "1998"
}

@article{Rychkov:2015naa,
    author = "Rychkov, Slava and Tan, Zhong Ming",
    title = "{The $\epsilon$-expansion from conformal field theory}",
    eprint = "1505.00963",
    archivePrefix = "arXiv",
    primaryClass = "hep-th",
    reportNumber = "CERN-PH-TH-2015-104",
    doi = "10.1088/1751-8113/48/29/29FT01",
    journal = "J. Phys. A",
    volume = "48",
    number = "29",
    pages = "29FT01",
    year = "2015"
}

@article{Maldacena:2012sf,
    author = "Maldacena, Juan and Zhiboedov, Alexander",
    title = "{Constraining conformal field theories with a slightly broken higher spin symmetry}",
    eprint = "1204.3882",
    archivePrefix = "arXiv",
    primaryClass = "hep-th",
    reportNumber = "PUPT-2410",
    doi = "10.1088/0264-9381/30/10/104003",
    journal = "Class. Quant. Grav.",
    volume = "30",
    pages = "104003",
    year = "2013"
}

@article{Gurdogan:2015csr,
    author = {G{\"u}rdo{\u{g}}an, {\"O}mer and Kazakov, Vladimir},
    title = "{New Integrable 4D Quantum Field Theories from Strongly Deformed Planar $\mathcal N = $ 4 Supersymmetric Yang-Mills Theory}",
    eprint = "1512.06704",
    archivePrefix = "arXiv",
    primaryClass = "hep-th",
    doi = "10.1103/PhysRevLett.117.201602",
    journal = "Phys. Rev. Lett.",
    volume = "117",
    number = "20",
    pages = "201602",
    year = "2016",
    note = "[Addendum: Phys.Rev.Lett. 117, 259903 (2016)]"
}

@article{Berenstein:2000ux,
    author = "Berenstein, David and Jejjala, Vishnu and Leigh, Robert G.",
    title = "{Marginal and relevant deformations of N=4 field theories and noncommutative moduli spaces of vacua}",
    eprint = "hep-th/0005087",
    archivePrefix = "arXiv",
    reportNumber = "ILL-TH-00-04",
    doi = "10.1016/S0550-3213(00)00394-1",
    journal = "Nucl. Phys. B",
    volume = "589",
    pages = "196--248",
    year = "2000"
}

@article{Ashok:2005py,
    author = "Ashok, Sujay K. and Murthy, Sameer and Troost, Jan",
    title = "{D-branes in non-critical superstrings and minimal super Yang-Mills in various dimensions}",
    eprint = "hep-th/0504079",
    archivePrefix = "arXiv",
    doi = "10.1016/j.nuclphysb.2006.05.011",
    journal = "Nucl. Phys. B",
    volume = "749",
    pages = "172--205",
    year = "2006"
}

@article{Giveon:1999tq,
    author = "Giveon, Amit and Kutasov, David",
    title = "{Comments on double scaled little string theory}",
    eprint = "hep-th/9911039",
    archivePrefix = "arXiv",
    reportNumber = "NSF-ITP-99-123, RI-10-99, EFI-99-45",
    doi = "10.1088/1126-6708/2000/01/023",
    journal = "JHEP",
    volume = "01",
    pages = "023",
    year = "2000"
}

@article{Kennaway:2007tq,
    author = "Kennaway, Kristian D.",
    title = "{Brane Tilings}",
    eprint = "0706.1660",
    archivePrefix = "arXiv",
    primaryClass = "hep-th",
    doi = "10.1142/S0217751X07036877",
    journal = "Int. J. Mod. Phys. A",
    volume = "22",
    pages = "2977--3038",
    year = "2007"
}

@article{Hanany:2005ve,
    author = "Hanany, Amihay and Kennaway, Kristian D.",
    title = "{Dimer models and toric diagrams}",
    eprint = "hep-th/0503149",
    archivePrefix = "arXiv",
    reportNumber = "MIT-CTP-3613",
    month = "3",
    year = "2005"
}

@article{Lykken:1997gy,
    author = "Lykken, Joseph D. and Poppitz, Erich and Trivedi, Sandip P.",
    title = "{Chiral gauge theories from D-branes}",
    eprint = "hep-th/9708134",
    archivePrefix = "arXiv",
    reportNumber = "EFI-97-35, FERMILAB-PUB-97-295-T, UCSD-PTH-97-21",
    doi = "10.1016/S0370-2693(97)01220-3",
    journal = "Phys. Lett. B",
    volume = "416",
    pages = "286--294",
    year = "1998"
}

@article{Imamura:2007dc,
    author = "Imamura, Yosuke and Isono, Hiroshi and Kimura, Keisuke and Yamazaki, Masahito",
    title = "{Exactly marginal deformations of quiver gauge theories as seen from brane tilings}",
    eprint = "hep-th/0702049",
    archivePrefix = "arXiv",
    reportNumber = "UT-07-01",
    doi = "10.1143/PTP.117.923",
    journal = "Prog. Theor. Phys.",
    volume = "117",
    pages = "923--955",
    year = "2007"
}

@article{Altendorfer:1999st,
    author = "Altendorfer, Richard",
    title = "{Partial supersymmetry breaking from five-dimensions}",
    eprint = "hep-th/9912080",
    archivePrefix = "arXiv",
    reportNumber = "JHU-TIPAC-99011",
    doi = "10.1016/S0370-2693(00)00113-1",
    journal = "Phys. Lett. B",
    volume = "476",
    pages = "172--181",
    year = "2000",
    note = "[Erratum: Phys.Lett.B 482, 441--442 (2000)]"
}

@article{Hanany:1998it,
    author = "Hanany, Amihay and Uranga, Angel M.",
    title = "{Brane boxes and branes on singularities}",
    eprint = "hep-th/9805139",
    archivePrefix = "arXiv",
    reportNumber = "IASSNS-HEP-98-45",
    doi = "10.1088/1126-6708/1998/05/013",
    journal = "JHEP",
    volume = "05",
    pages = "013",
    year = "1998"
}

@article{Hanany:1997tb,
    author = "Hanany, Amihay and Zaffaroni, Alberto",
    title = "{On the realization of chiral four-dimensional gauge theories using branes}",
    eprint = "hep-th/9801134",
    archivePrefix = "arXiv",
    reportNumber = "CERN-TH-97-377, IASSNS-HEP-98-6",
    doi = "10.1088/1126-6708/1998/05/001",
    journal = "JHEP",
    volume = "05",
    pages = "001",
    year = "1998"
}

@article{Hanany:1996ie,
    author = "Hanany, Amihay and Witten, Edward",
    title = "{Type IIB superstrings, BPS monopoles, and three-dimensional gauge dynamics}",
    eprint = "hep-th/9611230",
    archivePrefix = "arXiv",
    reportNumber = "IASSNS-HEP-96-121",
    doi = "10.1016/S0550-3213(97)00157-0",
    journal = "Nucl. Phys. B",
    volume = "492",
    pages = "152--190",
    year = "1997"
}

@article{Aharony:1998ub,
    author = "Aharony, Ofer and Berkooz, Micha and Kutasov, David and Seiberg, Nathan",
    title = "{Linear dilatons, NS five-branes and holography}",
    eprint = "hep-th/9808149",
    archivePrefix = "arXiv",
    reportNumber = "EFI-98-39, RU-98-38, IASSNS-HEP-98-75",
    doi = "10.1088/1126-6708/1998/10/004",
    journal = "JHEP",
    volume = "10",
    pages = "004",
    year = "1998"
}

@article{Hanany:1998ru,
    author = "Hanany, Amihay and Strassler, Matthew J. and Uranga, Angel M.",
    title = "{Finite theories and marginal operators on the brane}",
    eprint = "hep-th/9803086",
    archivePrefix = "arXiv",
    reportNumber = "IASSNS-HEP-98-23",
    doi = "10.1088/1126-6708/1998/06/011",
    journal = "JHEP",
    volume = "06",
    pages = "011",
    year = "1998"
}

@article{Kutasov:1990ua,
    author = "Kutasov, David and Seiberg, Nathan",
    title = "{Noncritical superstrings}",
    reportNumber = "RU-90-41, PUPT-1193",
    doi = "10.1016/0370-2693(90)90233-V",
    journal = "Phys. Lett. B",
    volume = "251",
    pages = "67--72",
    year = "1990"
}

@article{Beem:2013sza,
    author = "Beem, Christopher and Lemos, Madalena and Liendo, Pedro and Peelaers, Wolfger and Rastelli, Leonardo and van Rees, Balt C.",
    title = "{Infinite Chiral Symmetry in Four Dimensions}",
    eprint = "1312.5344",
    archivePrefix = "arXiv",
    primaryClass = "hep-th",
    reportNumber = "YITP-SB-13-45, CERN-PH-TH-2013-311, HU-EP-13-78",
    doi = "10.1007/s00220-014-2272-x",
    journal = "Commun. Math. Phys.",
    volume = "336",
    number = "3",
    pages = "1359--1433",
    year = "2015"
}

@article{Giveon:1999zm,
    author = "Giveon, Amit and Kutasov, David and Pelc, Oskar",
    title = "{Holography for noncritical superstrings}",
    eprint = "hep-th/9907178",
    archivePrefix = "arXiv",
    reportNumber = "RI-4-99, EFI-99-31",
    doi = "10.1088/1126-6708/1999/10/035",
    journal = "JHEP",
    volume = "10",
    pages = "035",
    year = "1999"
}

@article{Giveon:1999px,
    author = "Giveon, Amit and Kutasov, David",
    title = "{Little string theory in a double scaling limit}",
    eprint = "hep-th/9909110",
    archivePrefix = "arXiv",
    reportNumber = "NSF-ITP-99-104, RI-8-99, EFI-99-41",
    doi = "10.1088/1126-6708/1999/10/034",
    journal = "JHEP",
    volume = "10",
    pages = "034",
    year = "1999"
}

@article{Mantegazza:2026rni,
    author = "Mantegazza, Fabio and Pomoni, Elli and Skrzypek, Torben",
    title = "{Conformal manifolds of $\mathcal{N}=1$ orbifold theories - Part I: Marginal deformations and the one-loop spectrum}",
    eprint = "2611.25021",
    archivePrefix = "arXiv",
    primaryClass = "hep-th",
    reportNumber = "DESY-26-155",
    month = "11",
    year = "2026"
}

@article{Fenati:2026hkn,
    author = "Fenati, Gabriel and Montero, Miguel and Valenzuela, Irene",
    title = "{Stress-Testing Swampland Bounds with Class S Theories}",
    eprint = "2608.28333",
    archivePrefix = "arXiv",
    primaryClass = "hep-th",
    reportNumber = "IFT-26-119, CERN-TH-2026-201",
    month = "8",
    year = "2026"
}

@article{Grimm:2026tiz,
    author = "Grimm, Thomas W. and Mohseni, Amineh",
    title = "{Asymptotic limits in class-$\mathcal{S}$ theories and non-Abelian Hodge theory}",
    eprint = "2609.26883",
    archivePrefix = "arXiv",
    primaryClass = "hep-th",
    month = "9",
    year = "2026"
}

@article{Klebanov:1998yya,
    author = "Klebanov, Igor R. and Tseytlin, Arkady A.",
    title = "{D-branes and dual gauge theories in type 0 strings}",
    eprint = "hep-th/9811035",
    archivePrefix = "arXiv",
    reportNumber = "PUPT-1819, IMPERIAL-TP-98-99-07",
    doi = "10.1016/S0550-3213(99)00041-3",
    journal = "Nucl. Phys. B",
    volume = "546",
    pages = "155--181",
    year = "1999"
}

@article{Klabbers:2026pld,
    author = "Klabbers, Rob and Pomoni, Elli and Retore, Ana L. and Ryan, Paul and Zoubos, Konstantinos",
    title = "{Dynamical Temperley-Lieb algebras from Quiver CFTs}",
    eprint = "2611.26285",
    archivePrefix = "arXiv",
    primaryClass = "hep-th",
    month = "11",
    year = "2026"
}
\bibliographystyle{JHEP}

\end{document}